\documentclass{article}
\usepackage[utf8]{inputenc}
\usepackage{amsmath,amssymb,amsfonts,stmaryrd}
\usepackage{physics}
\usepackage{dsfont}
\usepackage{graphicx}
\usepackage{xcolor}
\usepackage{cancel}
\usepackage{hyperref}
\hypersetup{
    colorlinks=true,
    linkcolor=black,
    filecolor=red,
    urlcolor=blue,
    citecolor=red
    }
\usepackage{bm}
\usepackage{booktabs}
\usepackage{environ}
\usepackage{amsthm}
\usepackage{url}
\usepackage[margin=0.75in]{geometry}
\usepackage[mathscr]{euscript}
\usepackage[scr=boondox]{mathalpha}

\newcommand{\Dcr}{\tilde{\cal D}_g^{\text{stack}}}

\newcommand{\aut}{\mathrm{Aut}}

\newtheorem{theorem}{Theorem}[section]
\newtheorem{lemma}[theorem]{Lemma}

\newtheorem{proposition}[theorem]{Proposition}
\newtheorem{corollary}[theorem]{Corollary}

\newcommand{\Cb}{{\cal C}_\partial}

\def\ie{\begin{equation}\begin{aligned}}
\def\fe{\end{aligned}\end{equation}}

\NewEnviron{eqs}{%
\begin{align}\begin{split}
    \BODY
\end{split}\end{align}
}

\title{
Anyonic Non-Invertible Subsystem Symmetries and Their Anomalies
}
\author{
Pranay Gorantla$^{1,2}$,
Po-Shen Hsin$^{3}$
}

\date{}

\begin{document}

\maketitle

\begin{center}

${}^1$Perimeter Institute for Theoretical Physics, Waterloo, Ontario N2L 2Y5, Canada\\
${}^2$Leinweber Institute for Theoretical Physics \& Enrico Fermi Institute, University of Chicago, Chicago, Illinois 60637, USA\\
${}^3$Department of Mathematics, King’s College London, Strand, London WC2R 2LS, UK
 \end{center}

\bigskip\bigskip
\begin{abstract}
We introduce anyonic non-invertible subsystem symmetries in 2+1 dimensions, which arise from anyon permutation symmetries. Their symmetry TFT is a stack of anyon theories in 3+1 dimensions with a diagonal anyon condensation that the permutation leaves invariant. Describing its gapped boundaries by anyon theories on the boundary and gapped junctions with the layers, we derive conditions under which such a symmetry forbids symmetric gapped phases, including those with topological order, so that any system with the symmetry is gapless or breaks it spontaneously. Examples include an order-four permutation of two toric codes, which is not a Kramers-Wannier duality, and a permutation in the twisted $\mathbb Z_{12}$ gauge theory, for which the invertible symmetry is anomalous and not on-site. For both, we construct explicit lattice models and confirm the predictions numerically: the 1+1d chains underlying the coupled-wire constructions of these models have gapless regimes in which the non-invertible symmetry is unbroken, and gapped phases in which it is spontaneously broken, with degenerate vacua permuted by it. Combining the permutation with lattice isometries can remove the obstruction. With the $90^\circ$ rotation of the square lattice, the order-four symmetry admits a gapped phase that preserves the lattice translations and the non-invertible crystalline symmetry, and we realize it in a 2+1d lattice model.

\medskip
\noindent
\end{abstract}

\bigskip \bigskip \bigskip

\bigskip

\eject

\tableofcontents

\unitlength = .8mm

\setcounter{tocdepth}{3}

\bigskip

 \section{Introduction}

Symmetries are known to constrain the dynamics of quantum systems. For example, the chiral anomaly of the continuous symmetry of the 1+1d compact scalar (i.e., the Luttinger liquid) implies that the system must be gapless (e.g. \cite{Hsin:2025jot}). The $SU(N)$ gauge theory in 3+1d has a mixed anomaly between the 1-form symmetry and the $\theta$-angle, which indicates that the theory cannot be trivially gapped at all values of $\theta$ \cite{Cordova:2019uob}. On the lattice, the Lieb-Schultz-Mattis (LSM) theorems imply that certain systems cannot have a unique gapped ground state \cite{LSM,HastingsLSM,OshikawaLSM}.

In this work, we discuss a new class of symmetries and their dynamical consequences. We call these symmetries \emph{anyonic non-invertible subsystem symmetries}. These symmetries are inspired by the non-invertible subsystem Kramers-Wannier duality symmetry in the 2+1d plaquette Ising model discussed in e.g. \cite{Cao:2023doz,ParayilMana:2024txy,Spieler:2024fby,Jia:2025eff}.

The anyonic non-invertible subsystem symmetry can be conveniently described by the symmetry TFT \cite{Ji:2019jhk,Gaiotto:2020iye,Apte:2022xtu,Freed:2022qnc,Kaidi:2022cpf},
which is an auxiliary gapped system in one higher dimension; the original system is recovered by sandwiching it between a physical boundary and a topological (gapped) boundary.
The symmetry on the boundary corresponds to a bulk symmetry domain wall that ends on the boundary. In our case, the bulk theory is a stack of anyon theories with certain diagonal 1-form symmetry gauged to implement the global relation for the subsystem symmetry. The bulk symmetry domain walls are anyon permutation symmetries of the stack. Symmetry TFTs of this foliated type for invertible subsystem symmetries, and their gapped and gapless boundaries, were studied in \cite{Cao:2023rrb,Jia:2025eff,Apruzzi:2025exotic}. The new ingredient here is the anyon permutation symmetry of the stack, which gives rise to non-invertible subsystem symmetries on the boundary. The reason is the same as for the Kramers-Wannier duality of the Ising chain, which comes from the electromagnetic duality of the toric code. In the bulk, the domain wall of a permutation $g$ is invertible. When it ends on the topological boundary, which is specified by a Lagrangian algebra ${\cal L}_0$ of the layer theory, it relates ${\cal L}_0$ to $g({\cal L}_0)$. If these differ, the operator on the boundary is not invertible: its product with its conjugate is a sum of the symmetry lines of the anyons that condense on $g({\cal L}_0)$ but not on ${\cal L}_0$ (Section~\ref{sec:fusion}).

Furthermore, using the symmetry TFT, we derive dynamical consequences of the anyonic non-invertible subsystem symmetries. Specifically, we identify the conditions for which the anyonic non-invertible subsystem symmetries imply the systems with such symmetries must be gapless, provided the symmetries are not spontaneously broken. Throughout, by an anomaly of a (possibly non-invertible) symmetry we mean an obstruction to symmetric gapped phases, i.e., the absence of a symmetric gapped boundary of the symmetry TFT. This is stronger than the obstruction to a unique symmetric gapped ground state, which only excludes symmetric boundaries that host an invertible phase: our criterion also excludes symmetric gapped phases with topological order. For non-invertible symmetries, the two notions differ in general \cite{Choi:2023xjw}. The no-go statements rest on three assumptions, which we state in Sections~\ref{sec:anyonsymmetry} and~\ref{sec:dynwolatticesymmetry}: gapped phases correspond to gapped boundaries of the symmetry TFT, every gapped boundary is built from anyon theories on the boundary and gapped junctions with the bulk layers, and the symmetry does not permute the anyons of these boundary theories. The last one restricts the symmetries that we consider throughout the paper: the symmetry acts on a gapped boundary through the permutation of the anyons of the bulk layers, and a lattice isometry moves the boundary anyons in space without otherwise permuting them. Gapped phases with topological order whose anyons are permuted by the symmetry are outside the scope of our statements.

\begin{figure}[t]
    \centering
    \includegraphics[width=0.62\linewidth]{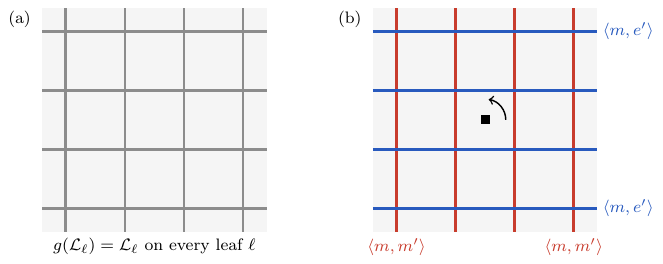}
    \caption{The main example, viewed from the bulk: each line is the intersection of a leaf with the 2+1d boundary and carries a gapped junction ${\cal L}_\ell$ of the physical boundary. (a) As an internal symmetry, the order-four permutation $g$ of two toric codes maps every leaf to itself, and no $g$-invariant junction exists. (b) Combined with the $90^\circ$ rotation, $g$ only has to relate the junctions of the two foliations, and it exchanges the Lagrangian subgroups $\langle m,m'\rangle$ and $\langle m,e'\rangle$. This is a symmetric gapped phase that preserves all lattice translations; see Fig.~\ref{fig:order4-crystalline} for the other crystalline extensions.}
    \label{fig:intro-order4}
\end{figure}

Our main example is an order-four permutation $g$ of two copies of the toric code, eq.~\eqref{eq:g-order4}, which fixes the boson $m$ that is condensed in the stack. As an internal symmetry it forbids symmetric gapped phases: $g$ maps every leaf of the foliation to itself, so the gapped junction on every leaf would have to be $g$-invariant, and no such junction exists for any boundary anyon theory (Fig.~\ref{fig:intro-order4}(a)). This obstruction is inherited from the electromagnetic duality of the toric code, which underlies the anomaly of the non-invertible subsystem Kramers-Wannier duality symmetry discussed in \cite{Cao:2023doz,ParayilMana:2024txy,Spieler:2024fby,Jia:2025eff},\footnote{The non-invertible subsystem Kramers-Wannier duality symmetry itself does not fit into our construction. Nevertheless, we review its symmetry TFT, fusion rules and lattice models in Appendix~\ref{app:KW}.} but the symmetry is not a Kramers-Wannier duality: on the boundary, only its fourth power is a translation times projectors.

Since subsystem symmetries are tied to the lattice, it is natural to combine them with lattice isometries, and this changes the obstruction. A crystalline symmetry maps a leaf to another leaf, and it only requires the junction on the image leaf to be the image, under the permutation, of the junction on the original leaf. An obstruction to symmetric gapped phases can therefore only come from symmetry elements that map a leaf of the foliation to itself (Section~\ref{sec:fulllatticesymmetry}). If such an element is internal, the condition on its junction is the one above. If it is a lattice isometry, such as a $180^\circ$ rotation about a point of the leaf, it also moves the boundary anyon theories on the two sides of the leaf, for instance by exchanging them (Table~\ref{tab:leaf-fixing}), and we derive the corresponding condition for the rotation and Abelian boundary theories (Lemma~\ref{lem:rotation}); rotations of higher order constrain a leaf only through their powers that are $180^\circ$ rotations (Corollary~\ref{cor:rotations}). An isometry that reverses the orientation of a layer of the symmetry TFT, as the $180^\circ$ rotation does, also requires ${\cal C}$ to be equivalent to its mirror image (Section~\ref{sec:fulllatticesymmetry}).

We work this out for the crystalline extensions of $g$ in Section~\ref{sec:crystalline-example} (Table~\ref{tab:order4-crystalline} and Fig.~\ref{fig:order4-crystalline}). For one foliation, every crystalline extension of the permutation leaves at least its square acting within each leaf, and the symmetric gapped phases that we find are not invariant under the translation by one leaf. For two foliations, the $180^\circ$ rotation about a vertex maps the leaves through the vertex to themselves, and the obstruction remains for every Abelian boundary theory. Combining the permutation with the $90^\circ$ rotation, which exchanges the two foliations, instead allows a gapped phase that is symmetric under the non-invertible crystalline symmetry and invariant under all lattice translations: the two Lagrangian subgroups exchanged by the permutation sit on the vertical and on the horizontal leaves, respectively (Fig.~\ref{fig:intro-order4}(b)). Both describe the physical boundary, and both contain $m$, so the subsystem symmetry generated by the lines of $m$ is unbroken in this phase. In Section~\ref{sec:order4-crystalline-lattice}, we construct a lattice model that realizes it; there, the invertible subsystem symmetry generated by the lines of $e'$ is spontaneously broken on the leaves of one of the two foliations.

The obstruction for internal symmetries is not special to this permutation. For an Abelian ${\cal C}$, it follows from a criterion that only involves the braiding of ${\cal C}$ (Lemma~\ref{lem:abelian-criterion}): there is no invariant junction, for any boundary anyon theory, if some anyon that is not a boson braids trivially with every anyon $a$ whose braiding with itself equals its braiding with $g(a)$. This criterion applies to other permutations. In particular, anyon permutations in the twisted $\mathbb{Z}_{8m+4}$ gauge theories forbid symmetric gapped phases whenever $2m+1$ is not a perfect square, and so does the electromagnetic duality of one of two copies of the $\mathbb Z_N$ toric code whenever $N$ is not a perfect square; in both cases a symmetric gapped boundary exists otherwise. The examples, and whether each admits a symmetric gapped phase, are summarized in Table~\ref{tab:examples}.

We present systematic lattice constructions
for the anyonic non-invertible subsystem symmetries using coupled-wire constructions \cite{2020EPJST.229..527M}, and illustrate the lattice construction with two examples: the order-four permutation, and the permutation in the twisted $\mathbb Z_{12}$ gauge theory.
In each case, the building block is a 1+1d chain whose Hamiltonian is not a sum of commuting projectors, and stacking the chains and gauging the diagonal symmetry gives the 2+1d model with the subsystem symmetry. The second example is a deliberate contrast to the first. In the order-four chain, the invertible symmetry acts on-site, and the anyon theory does not factorize into a part on which the permutation acts and a part that contains the gauged line. In the $\mathbb Z_{12}$ chain the invertible symmetry is anomalous, and the symmetry data do factorize: a $\mathbb Z_3$ clock chain carries the non-invertible symmetry, and a $\mathbb Z_4$ clock chain with a non-on-site symmetry\footnote{While the $\mathbb Z_4$ is non-on-site, it has an on-site $\mathbb Z_2$ subgroup, and when we construct the 2+1d subsystem version of this model via coupled-wire construction, it is the diagonal product of this non-anomalous $\mathbb Z_2$ that we gauge.} carries the line that is gauged, while the Hamiltonian can still couple the two chains. We test the predicted dynamics on both chains with exact diagonalization and infinite DMRG. No symmetric gapped phase appears, and both alternatives allowed by the symmetry occur. In the gapped phases the symmetry is spontaneously broken, and the sharper test is its action on the vacua: vacua obtained from different initial states are degenerate, and their order parameters are related as the symmetry operator dictates (Tables~\ref{tab:order4-vacua} and~\ref{tab:Z12-vacua}). For the $\mathbb Z_{12}$ chain, we also confirm the number and the charges of the ground states predicted by the symmetry TFT. Both chains also have gapless regimes in which the non-invertible symmetry is unbroken: the order-four chain with a central charge close to $c=1$, and the $\mathbb Z_{12}$ chain with $c=\frac45$ and $c=1$.

\begin{table}[t]
\centering
\small
\renewcommand{\arraystretch}{1.25}
\setlength{\tabcolsep}{5pt}
\begin{tabular}{@{}lllcc@{}}
\toprule
Layer theory $\mathcal C$ & Permutation $g$ & Condition & \begin{tabular}[c]{@{}c@{}}Symmetric\\gapped phase?\end{tabular} & Section \\
\midrule

$(\mathbb{Z}_N\text{ toric code})^2$ & EM duality for second copy & $N$ not a perfect square & No & \ref{sec:Z2xZ2emp}
 \\
$U(1)_{12}\times U(1)_{-12}$ & $(Q_1,Q_2)\mapsto(5Q_1,Q_2)$ & --- & No & \ref{sec:example-Z12} \\
$U(1)_{8m+4}\times U(1)_{-8m-4}$ & $(Q_1,Q_2)\mapsto((4m+1)Q_1,Q_2)$ & $2m+1$ not a perfect square & No & \ref{sec:example-Z8m4} \\
$(\mathbb Z_2\text{ toric code})^2$ & SWAP & --- & Yes & \ref{sec:example-swap} \\
$(\mathbb Z_2\text{ toric code})^2$ & order-four $g$, eq.~\eqref{eq:g-order4} & --- & No & \ref{sec:example-TC2-order4} \\
\bottomrule
\end{tabular}
\caption{Summary of the internal anyonic non-invertible subsystem symmetries studied in Section~\ref{sec:anomalyinternal}. In the penultimate column, ``No'' means that, under the assumptions of Section~\ref{sec:dynwolatticesymmetry}, any system with the symmetry must either spontaneously break it or be gapless, whereas ``Yes'' means that an explicit symmetric gapped boundary of the symmetry TFT is constructed. The conditions in the first and third rows are sharp: when they fail, a symmetric gapped boundary exists. Lattice models for the second and the last rows are constructed in Sections~\ref{sec:U1_12example} and~\ref{sec:order4-chain}, respectively.
}
\label{tab:examples}
\end{table}

This work is organized as follows. In Section~\ref{sec:anyonsymmetry}, we discuss anyonic non-invertible subsystem symmetries and their properties. In Section~\ref{sec:anomalyinternal}, we discuss sufficient conditions for internal anyonic non-invertible subsystem symmetries to forbid symmetric gapped phases, i.e., conditions under which any quantum system with such a symmetry that is not spontaneously broken must be gapless.
In Section~\ref{sec:dynwithlatticesymmetry}, we discuss the corresponding conditions for crystalline anyonic non-invertible subsystem symmetries, which come from the symmetry elements that map a leaf to itself, and show with an explicit example how a lattice rotation that exchanges the two foliations allows a symmetric gapped phase that preserves all lattice translations. In Section~\ref{sec:lattice}, we construct lattice models with these symmetries and test the predictions numerically for two examples. The first is the order-four permutation of two copies of the toric code: a chain, its subsystem version and the deformation of the latter by the electric term of the gauge field, and a 2+1d model with the crystalline symmetry of Section~\ref{sec:crystalline-example}, which realizes its translation-invariant symmetric gapped phase. The second is the permutation in the twisted $\mathbb Z_{12}$ gauge theory. Finally, we summarize and discuss several future directions in Section~\ref{sec:outlook}. In Appendix~\ref{app:KW}, we review the Kramers-Wannier subsystem duality of the plaquette Ising model. It also contains the explicit lattice construction of the symmetry TFT for stacks of toric codes (Appendix~\ref{sec:ex-symtft-em-TC}).

\section{Anyonic Non-Invertible Subsystem Symmetry in 2+1d: Construction and Symmetry TFT}
\label{sec:anyonsymmetry}
In this section, we describe the general features of a class of non-invertible subsystem symmetries in 2+1d related to anyon theories.

\subsection{Input data of the symmetry}

The input data are the following:
\begin{itemize}
    \item[1.] An anyon theory ${\cal C}$ that admits at least one gapped boundary. We choose a reference gapped boundary ${\cal L}_0$.

    \item[2.] A permutation symmetry $g \in \aut(\mathcal C)$ in the anyon theory ${\cal C}$.

    \item[3.] A set of Abelian bosons in ${\cal C}$, denoted ${\cal A}$.

    \item[4.] A set of foliations in 2+1d --- could be one, two, three, etc., but for three or more foliations, the foliation vectors, i.e., the normals to the foliations, are not linearly independent.

    \item[5.] A lattice isometry in 2+1d. We will restrict ourselves to lattice isometries that do not involve lattice translation. An isometry can reverse the orientation of some of the layers of the symmetry TFT, and it is then combined with an equivalence between ${\cal C}$ and its mirror image (Section~\ref{sec:fulllatticesymmetry}). Lattice translations combined with internal symmetries can carry Lieb-Schultz-Mattis-type anomalies and become non-invertible after gauging \cite{Oishi:2026lsm,Oishi:2026typeiv}; we leave their combination with anyon permutations to future work.
\end{itemize}
The anyonic non-invertible subsystem symmetry corresponds to the anyon permutation symmetry in the bulk symmetry TFT with the reference gapped boundary ${\cal L}_0$. As we will show below, not every anyon permutation symmetry of ${\cal C}$ gives a consistent anyonic non-invertible subsystem symmetry.

\paragraph{Standing assumption: the symmetry does not permute the boundary anyons.} The dynamical consequences in Sections~\ref{sec:anomalyinternal} and~\ref{sec:dynwithlatticesymmetry} are derived from the gapped boundaries of the symmetry TFT, which consist of an anyon theory $\Cb$ on the 2+1d boundary and gapped junctions with the layers (Section~\ref{sec:gappedboundarysymtft}). Throughout the paper, we consider symmetries that do not permute the anyons of $\Cb$. An internal symmetry acts on a gapped boundary only through the permutation $g$ of the anyons of ${\cal C}$. A lattice isometry in addition moves the boundary anyons in space, for instance from one side of a leaf to the other, but it does not otherwise permute them. A gapped boundary that is invariant only when $g$ is combined with a nontrivial permutation of the anyons of $\Cb$ is symmetric under a different symmetry, which we do not consider, and our no-go statements do not exclude such boundaries. An example of such a boundary is described in footnote~\ref{fn:ising-junction}.

\subsection{Symmetry TFT: enriched by anyon permutation symmetry}\label{sec:symtft}

\begin{figure}[t]
    \centering
    \includegraphics[width=0.4\linewidth]{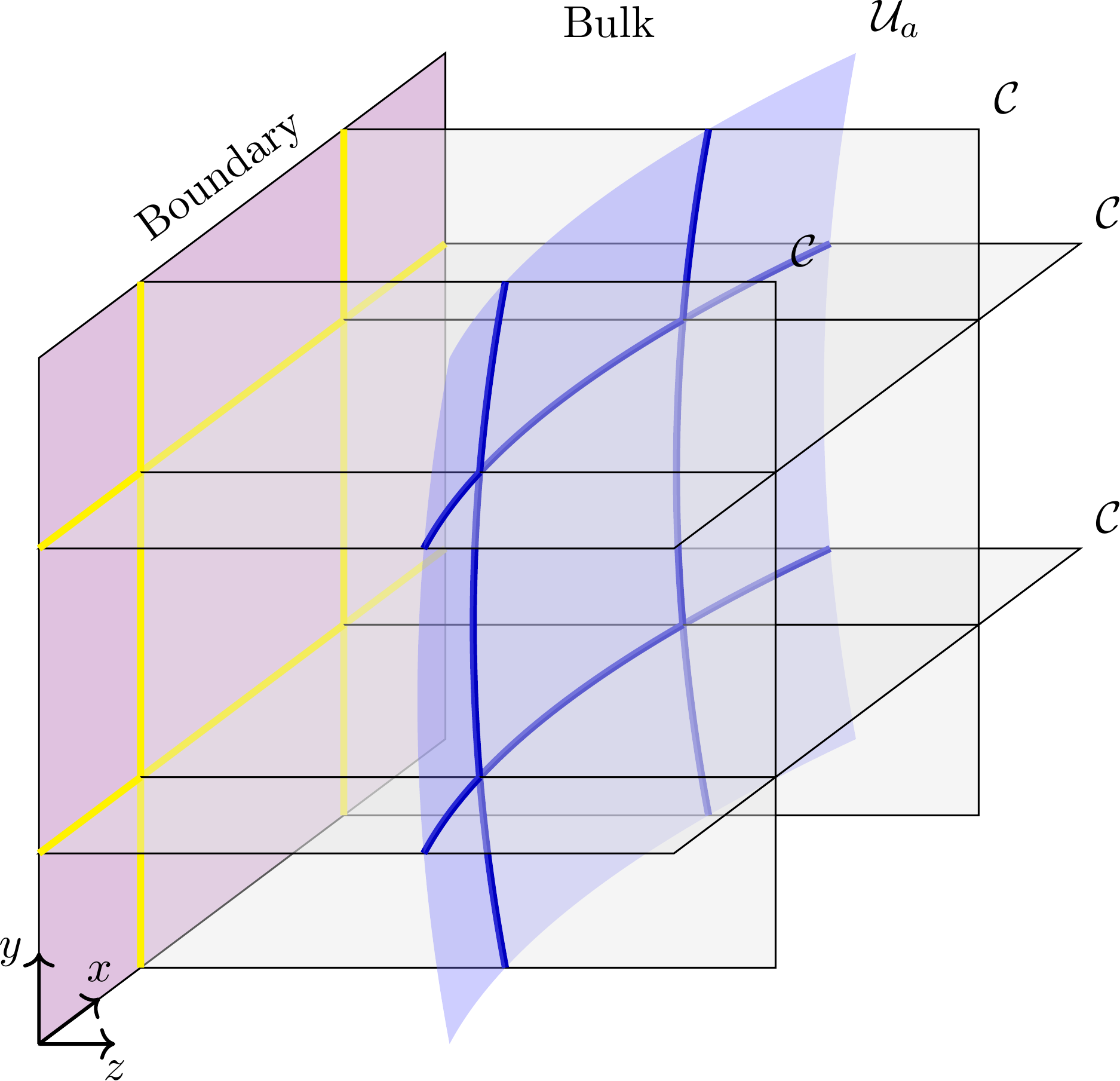}
    \caption{The foliations (yellow lines) on the 2+1d boundary (pink) are extended to the 3+1d bulk (grey layers) along the $z$ direction. In this illustration, there are two boundary foliations in the $x$ and $y$ directions. Each layer hosts the anyon theory $\mathcal C$. The ``diagonal'' 1-form symmetry in the bulk is generated by the surface operator $\mathcal U_a$ (blue) given by inserting the string operators of the Abelian boson $a\in \mathcal A$ on all the intersections (blue curves) of the surface with the layers.}
    \label{fig:2fol+1formsym}
\end{figure}

The symmetry TFT for the subsystem symmetry is constructed as follows. Consider a stack of the anyon theory ${\cal C}$ on the layers obtained by extending the foliations on the 2+1d boundary to the 3+1d bulk along the $z$ direction as shown in Fig.~\ref{fig:2fol+1formsym}. In this stack theory, consider the surface operator $\mathcal U_a$ obtained by placing the string operator of an Abelian boson $a\in\mathcal A$ on all the intersections of the surface with the layers as shown in Fig.~\ref{fig:2fol+1formsym}. These surface operators generate a ``diagonal'' 1-form symmetry in the stack, where we say ``1-form'' with respect to the 3+1d bulk. The symmetry TFT is obtained by gauging this 1-form symmetry.

Let us make the above description more explicit. Since ${\cal A}=\prod_i \mathbb{Z}_{N_i}$, without loss of generality, we can focus on a $\mathbb{Z}_N$ factor.
The anyon theory ${\cal C}$ can be written as \cite{Cordova:2017vab}
\begin{equation}
    {\cal C}\quad \longleftrightarrow\quad \frac{{\cal C}\times (\mathbb{Z}_N)_0 }{\mathbb{Z}_N}~.
\end{equation}
In this presentation, on the right hand side, the $\mathbb{Z}_N$ 1-form symmetry ${\cal A}$ is generated by the $\mathbb{Z}_N$ magnetic line, denoted as $S$ henceforth. Moreover, due to the $\mathbb{Z}_N$ quotient, the anyon in ${\cal C}$ of 1-form charge $q$ is paired up with the $\mathbb{Z}_N$ Wilson (electric) line of charge $-q$.

Now, we take a stack of ${\cal C}$ for each foliation $e^k=dx^k$  and gauge the ``diagonal'' $\mathbb{Z}_N$ 1-form symmetry. The relevant part of the Lagrangian can be written as
\ie\label{stack-bf-lag}
\sum_k\left(    \frac{N}{2\pi}A^kd\hat A^ke^k+\frac{N}{2\pi}\hat A^k e^k b\right)+\frac{N}{2\pi}adb~,
\fe
where $b$ is $U(1)$ 2-form gauge field in the bulk associated with the diagonal $\mathbb Z_N$ 1-form symmetry that we want to gauge, $a$ is 1-form gauge field in the bulk that turns $b$ into a $\mathbb Z_N$ 2-form gauge field, and $A^k,\hat A^k$ are 1-form gauge fields on the layers for the $(\mathbb{Z}_N)_0$ (i.e., the 2+1d untwisted $\mathbb Z_N$ gauge theory). The summation is over the foliations: if there is a single foliation then there is no sum, while for two foliations we are summing over the two foliations $k=x,y$.
The gauge transformations are
\ie
\text{layers:} \quad &A^k\rightarrow A^k+\alpha^k+d\lambda^k-\lambda~,\quad
    \hat A^k\rightarrow \hat A^k+ \hat\alpha^k+d\hat \lambda^k~,
    \\
\text{bulk:} \quad &b\rightarrow b+d\lambda,\quad
    a\rightarrow a+d\lambda'-\sum_k\hat\lambda^k e^k~,
\fe
where $\alpha^k e^k=\hat \alpha^ke^k=0$.

The features of the symmetry TFT---e.g., the set of (extended) operators---are qualitatively different in the cases of one foliation and two (or more) foliations, so we discuss them separately.

\subsubsection{One foliation}\label{sec:1-fol-symtft}

\begin{figure}[t]
    \centering
    \includegraphics[width=0.5\linewidth]{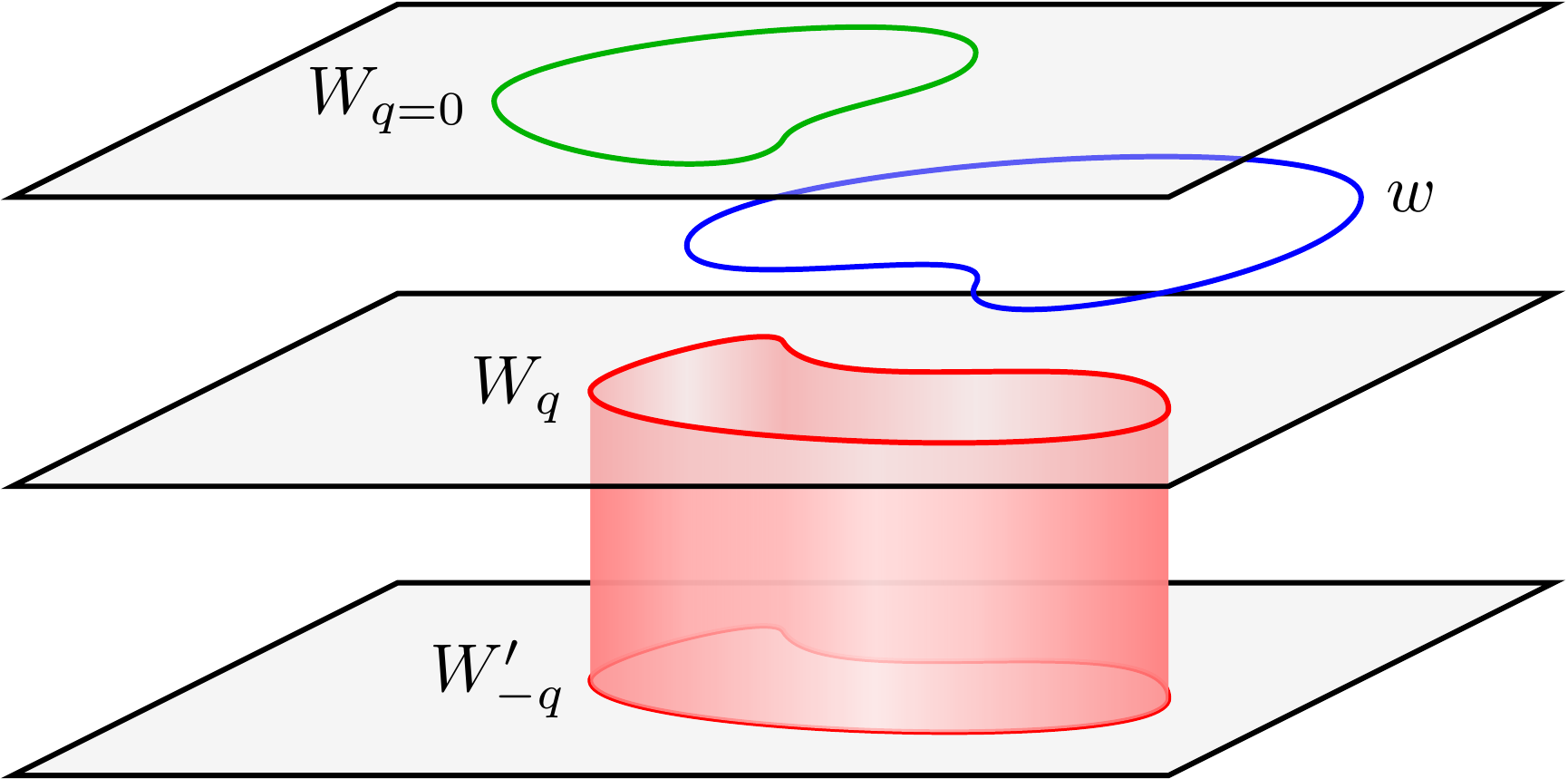}
    \caption{Various kinds of operators in the case of one foliation. The green one is a genuine line operator $W_{q=0}$ on the layers. The red one is the strip operator $W_{q\ne0} \cdots W'_{-q}$, where an open surface operator of $b$ connects two string operators $W$ and $W'$ of opposite 1-form charges from adjacent layers. The blue one is the bulk line operator $w$ between the layers.}
    \label{fig:1-fol-ops}
\end{figure}

For one foliation, say $k=x$, there are only planons. The corresponding operators are as follows. For the rest of this subsubsection, we drop the foliation index $k$ for brevity. The various kinds of operators are illustrated in Fig.~\ref{fig:1-fol-ops}.

\begin{enumerate}
\item The surface operator
\begin{equation}
    W_q(\gamma) e^{-iq\int_\gamma A} e^{-iq\int_\Sigma b}~,
\end{equation}
where $\Sigma$ is a surface in the bulk with boundary $\partial\Sigma=\gamma$ on the layers, and $W_q(\gamma)$ is the anyon string operator of 1-form charge $q$.\footnote{Note that the anyon $W$ can be different on different components of $\gamma$ as long as they all have the same 1-form charge $q$.}
\begin{itemize}
\item In particular, when $q=0$, the surface of $b$ is not needed, and the above line operator is a genuine line operator on the layers describing a planon:
\begin{equation}
    W_{q=0}(\gamma)~.
\end{equation}

\item
On the other hand, when $q\ne 0$, the surface of $b$ is nontrivial (but the dependence on $\Sigma$ is only topological). We will be particularly interested in the case where $\Sigma$ is a strip with two boundaries $\gamma$ and $\gamma'$ on adjacent layers:
\ie
W_q(\gamma) e^{-iq\int_\gamma A} \cdot e^{-iq\int_\Sigma b} \cdot W'_{-q}(\gamma') e^{iq\int_{\gamma'} A}~,
\fe
where $W'$ is another anyon string operator in $\mathcal C$. We refer to this as the strip operator, and we will denote it as $W_q \cdots W'_{-q}$ whenever there is no confusion.
\end{itemize}

\item The bulk line operator
\ie
w(\gamma) = e^{i\int_\gamma a}~,
\fe
where $\gamma$ is in the bulk between adjacent layers. Due to the equation of motion of $b$ in \eqref{stack-bf-lag}, the operator
\begin{equation}
    e^{i\int_\gamma a} e^{i\int_\Sigma \hat A e^x}~,
\end{equation}
where $\partial\Sigma = \gamma$, is trivial.\footnote{This is also known as the ``$p$-string operator'', and its triviality corresponds to ``$p$-string condensation'' \cite{Ma:2017aog,vijay2017,Prem:2018jsn}.}
This fact can be used to move $w$ across layers while leaving behind string operators of $S := e^{i\int \hat A}$ on the layers that are crossed. In particular, the genuine line operator $S(\gamma) = e^{i\int_\gamma \hat A}$ is equivalent to $w(\gamma^+) \cdot w(\gamma^-)^{-1}$, where $\gamma$ is a closed loop on a layer, and $\gamma^\pm$ are obtained by shifting $\gamma$ slightly above and below the layer into the bulk (``slightly'' to avoid crossing adjacent layers). It follows that the line operators $S$ on the layers generate a subsystem symmetry on the boundary due to the global relation $\mathcal U_S = 1$, where $\mathcal U_S$ was the surface operator associated with $S$ that generated the ``diagonal'' 1-form symmetry in the stack (i.e., before gauging).

\end{enumerate}

Now that we know all the operators in the symmetry TFT after the condensation, let us consider the fate of anyon permutation symmetries. In particular, consider a permutation $g\in\aut(\mathcal C)$ of the anyons in $\mathcal C$. Its fate depends crucially on how it acts on the set $\mathcal A$. First, we consider the case where $\mathcal A$ is preserved by the permutation $g$.

\begin{theorem}\label{thm:1-fol-sym-preserve}
For one foliation, if the anyon permutation $g$ preserves the set of Abelian bosons to be condensed, i.e., $g(\mathcal A) = \mathcal A$, then the anyon permutation yields an invertible symmetry in the symmetry TFT.
\end{theorem}

\begin{proof}
    Note that $g(S) = S^p$ for some integer $p$ such that $\gcd(N,p) = 1$. Let $p'$ be the inverse of $p$ modulo $N$, i.e., $pp'=1 \mod N$. If $W$ has 1-form charge $q$, then $g(W)$ has 1-form charge $p'q$. Therefore, after condensation, we can construct a new symmetry, also denoted as $g$, that acts on the operators in the symmetry TFT as follows:
\begin{itemize}
\item $g(w) = w^p$ for the bulk line operator,
\item $g(W_{0}) = g(W)_{0}$ for the genuine line operators on the layers, and
\item $g(W_q\cdots W'_{-q}) = g(W)_{p'q}\cdots g(W')_{-p'q}$ for the strip operators with $q\ne 0$.
\end{itemize}
It is easy to verify that this map preserves all the correlations (i.e., self and mutual statistics of the planons). For the genuine lines and the strips this follows from the fact that $g$ preserves the spins and braiding of ${\cal C}$, together with the charge rescaling $q\mapsto p'q$ of the attached Wilson lines. For the bulk line, $w$ braids with a strip of charge $q$ through the phase $e^{2\pi i q/N}$, and after the map $w^p$ braids with the strip of charge $p'q$ through $e^{2\pi i pp'q/N}=e^{2\pi i q/N}$.
\end{proof}

\begin{figure}[t]
    \centering
    \includegraphics[width=0.95\linewidth]{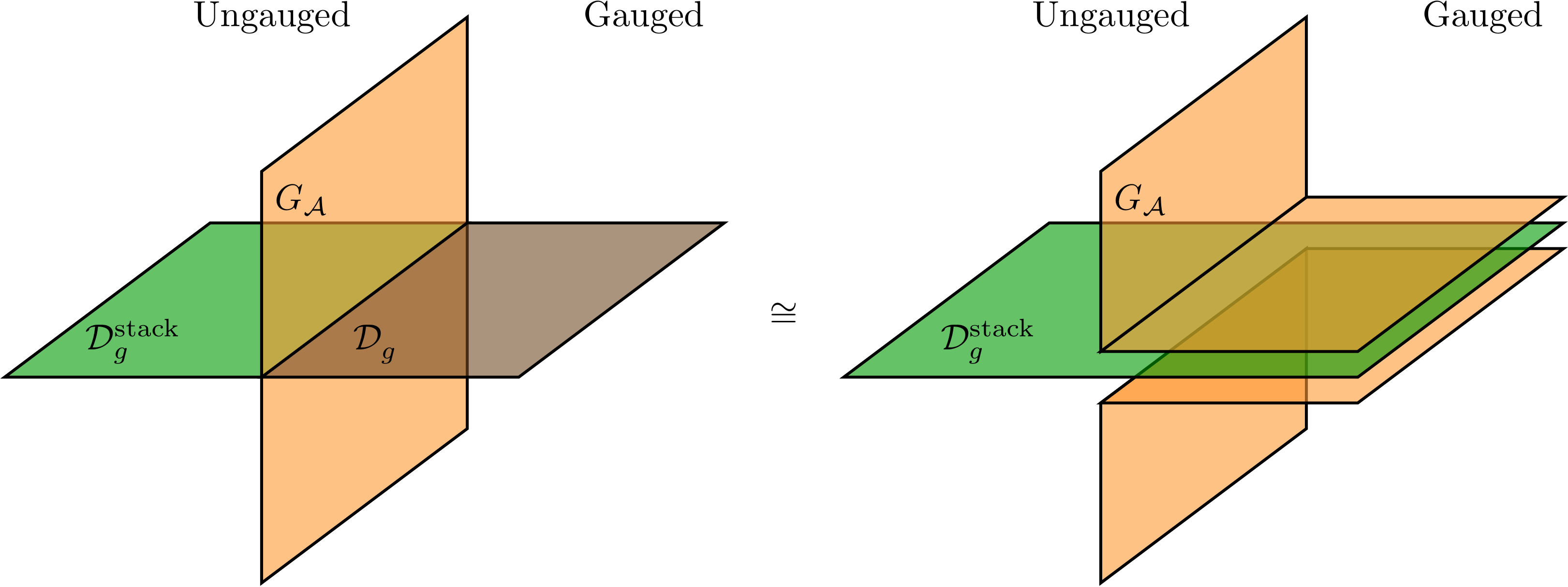}
    \caption{Left: the anyon permutation symmetry of the stack (the green domain wall $\mathcal D^\text{stack}_g$) passes through the gauging interface (the orange interface $G_{\mathcal A}$) and becomes the symmetry after gauging (the brown domain wall $\mathcal D_g$). Right: equivalently, $\mathcal D_g$ is obtained by sandwiching $\mathcal D^\text{stack}_g$ between $G_{\mathcal A}$ and its dual \cite{Hsin:2024aqb,Hsin:2025ria}.}
    \label{fig:symmetrygauging}
\end{figure}

In other words, the new symmetry after gauging, denoted as $\mathcal D_g$, is obtained by sandwiching the anyon permutation symmetry of the stack, denoted as $\mathcal D^\text{stack}_g$, between the gauging interface $G_{\mathcal A}$ and its dual à la \cite{Hsin:2024aqb,Hsin:2025ria}. It follows that the anyon permutation symmetry of the stack can pass through the gauging interface to become the new symmetry of the symmetry TFT. This is illustrated in Fig.~\ref{fig:symmetrygauging}.

One can easily generate examples that fall under this case. In the three examples below, we take $\mathcal C$ to be two copies of the toric code. Let us label the anyons in the two copies as $\{1,e,m,f = em\}$ and $\{1,e',m',f' = e'm'\}$.

\paragraph{Example 1:} Consider the electromagnetic duality symmetry that exchanges $e'$ with $m'$. We choose the set of Abelian bosons to be $\mathcal A = \{1,m\}$, which is preserved by the electromagnetic duality symmetry of the second copy. So, after condensing the diagonal product of $m$ anyons, we still have an invertible symmetry of the symmetry TFT. In fact, since there is no gapped boundary that preserves the electromagnetic duality of the toric code, the same is true for this symmetry TFT (see Section~\ref{sec:Z2xZ2emp}, which also covers the $\mathbb Z_N$ toric code for every $N$ that is not a perfect square).

We can generalize this example as follows. Let $\mathcal C = \mathcal C_1 \otimes \mathcal C_2$, where $\mathcal C_{1,2}$ are both independent anyon theories. Any Abelian boson of $\mathcal C_1$ is trivially invariant under an anyon permutation symmetry of $\mathcal C_2$. So if we stack $\mathcal C$ along foliations and gauge the diagonal Abelian boson from $\mathcal C_1$, we get a new invertible symmetry of the symmetry TFT from the anyon permutation of $\mathcal C_2$ as explained above. We give some concrete examples that fall into this class in Sections~\ref{sec:Z2xZ2emp}, \ref{sec:example-Z12}, and \ref{sec:example-Z8m4}, where we also analyze their dynamical consequences.

In this class of examples the subsystem symmetry, generated by the remaining Abelian bosons, does not interact with the permutation symmetry. In the next two examples it does.

\paragraph{Example 2:} Consider the SWAP symmetry that exchanges $e$ with $e'$ and $m$ with $m'$. The set of Abelian bosons to be condensed is $\mathcal A = \{1,mm'\}$, which is preserved by the SWAP symmetry. So, after condensing the diagonal product of $mm'$ anyons, we still have an invertible symmetry of the symmetry TFT. Moreover, we cannot factorize $\mathcal C$ into two independent anyon theories such that one factor contains $mm'$ and the SWAP acts trivially on that factor. However, as we will discuss in Section~\ref{sec:example-swap}, the symmetry TFT has a gapped boundary that is symmetric under the SWAP symmetry.

This can be generalized to SWAP symmetry in ${\cal C}={\cal C}_0\otimes {\cal C}_0$ where ${\cal C}_0$ has a gapped boundary associated with a Lagrangian algebra $\mathcal L_0$. Let $\{a_0\}$ be the generators for a set of mutually local Abelian bosons in $\mathcal C_0$. We can condense the Abelian bosons generated by $\{a_0\otimes a_0\}\subset {\cal C}_0\otimes {\cal C}_0$, which is preserved by the SWAP symmetry. Moreover, we cannot factorize $\mathcal C$ into two independent anyon theories with one factor containing the set of Abelian bosons, while the SWAP acts trivially on that factor. However, this symmetry TFT has a SWAP-symmetric gapped boundary $\mathcal L_0 \otimes \mathcal L_0$.

\paragraph{Example 3:} Consider the anyon permutation
\ie\label{eq:g-order4}
g : \begin{cases}
e \mapsto e e'~,\\
m \mapsto m~,\\
e' \mapsto m m'~,\\
m' \mapsto e'~.
\end{cases}
\fe
It preserves the spins and braiding, has order four, and fixes only the anyons $1$ and $m$, so we can take the set of Abelian bosons to be condensed as $\mathcal A = \{1,m\}$. After condensing the diagonal product of $m$ anyons, we still have an invertible symmetry $g$ of the symmetry TFT. Moreover, we cannot factorize $\mathcal C$ into two independent anyon theories such that one factor contains $m$ and the permutation $g$ acts trivially on that factor. Interestingly, as we will discuss in Section~\ref{sec:example-TC2-order4}, this symmetry TFT does not have a gapped boundary that is preserved by $g$. We construct an explicit 1+1d boundary Hamiltonian, together with its subsystem version, in Section~\ref{sec:order4-chain}, and find numerically that it is either gapless or spontaneously breaks the symmetry.

So far, we considered the case where $\mathcal A$ is preserved by the anyon permutation symmetry $g$. In the more general scenario where the set of condensed anyons $\mathcal A$ is not preserved, whether the permutation $g$ still remains an invertible symmetry depends on the orbits of the permutation and their 1-form charges. Moreover, the sandwich construction depicted in Fig.~\ref{fig:symmetrygauging} does not work in this case. We leave the general treatment to future studies, but we discuss two concrete examples --- the electromagnetic duality in the toric code and the SWAP of two copies of the toric code, both with $m$ condensed --- in Appendix~\ref{app:KW-residual}.

\subsubsection{Two or more foliations}\label{sec:2-fol-symtft}

For two foliations, with $k=x,y$, there are generally both lineons (in the $z$ direction, i.e., the bulk direction) and planons. The well-defined operators are listed below.
\begin{enumerate}
\item The surface operator \begin{equation}
    \prod_{k=x,y} \left(W^k_q(\gamma^k) e^{-iq\int_{\gamma^k} A^k}\right) e^{-iq\int_\Sigma b}~,
\end{equation}
where $\Sigma$ is a surface with boundary $\partial \Sigma = \bigcup_k\gamma^k$ on the layers and $W^k_{q}(\gamma^k)$ is an anyon string operator of 1-form charge $q$ along the curve $\gamma^k$ in a layer of the $k$-th foliation.
\begin{itemize}
    \item When $q=0$, the above operator is a genuine line operator in a layer in the $k$-th foliation, and it describes a planon in that layer:
    \ie\label{2-fol-genuine-line}
    W^k_{q=0}(\gamma^k)~.
    \fe
    \item When $q\ne 0$, the surface of $b$ is nontrivial (but the dependence on $\Sigma$ is only topological). There are a couple of interesting cases: \begin{itemize}
        \item When $\gamma^x=\gamma^y = \gamma$, i.e., they are both at the intersection of two orthogonal layers, then the surface is trivial:
        \ie\label{2-fol-lineon}
        W^x_q(\gamma)e^{-iq\int_{\gamma} (A^x-A^y)} \tilde W^y_{-q}(\gamma)~,
        \fe
        where $\tilde W$ is another anyon string operator. This composite line operator, therefore, describes a lineon along the $z$ direction.
        \item On the other hand, when $\Sigma$ is a strip with boundaries on two adjacent parallel layers, say $\gamma^k$ and $\gamma'^k$, we get a planon along the plane parallel to those layers:
        \ie
        W^k_q(\gamma^k) e^{-iq\int_{\gamma^k} A^k} \cdot e^{-iq\int_\Sigma b} \cdot W'^k_{-q}(\gamma'^k) e^{iq\int_{\gamma'^k} A^k}~.
        \fe
        As before, we refer to this as the strip operator.
        \item Sometimes, two lineons on adjacent layers can combine into a planon described by the strip operator. For instance, if $\tilde W$ in \eqref{2-fol-lineon} is Abelian, then
        \ie
        & W^x_q(\gamma)e^{-iq\int_{\gamma} (A^x-A^y)} \tilde W^y_{-q}(\gamma) \times W'^x_{-q}(\gamma')e^{iq\int_{\gamma'} (A^x-A^y)} \tilde W^y_q(\gamma')\\
        & \cong W^x_q(\gamma) e^{-iq\int_{\gamma} A^x} \cdot e^{-iq\int_\Sigma b} \cdot W'^x_{-q}(\gamma') e^{iq\int_{\gamma'} A^x}~,
        \fe
        where $\gamma$ and $\gamma'$ are on adjacent $x$ layers and $\Sigma$ is a strip in the $y$ layer with boundary $\gamma \cup \bar\gamma'$.
    \end{itemize}
\end{itemize}
\item The bulk line operator
\ie
w(\gamma) = e^{i\int_\gamma a}~,
\fe
where $\gamma$ is in the bulk and does not cross any layers. In other words, it describes a lineon along the $z$ direction. Due to the equation of motion of $b$ in \eqref{stack-bf-lag}, the operator
\begin{equation}
    e^{i\int_\gamma a} \prod_{k=x,y} e^{i\int_\Sigma \hat A^k e^k}~,
\end{equation}
where $\partial\Sigma = \gamma$, is trivial.\footnote{This is also known as the ``$p$-string operator'', and its triviality corresponds to ``$p$-string condensation'' \cite{Ma:2017aog,vijay2017,Prem:2018jsn}.}
This fact can be used to move $w$ across layers while leaving behind string operators of $S^k := e^{i\int \hat A^k}$ on the layers that are crossed. Relatedly, the string operator $S^k$ in a layer in the $k$-th foliation can be decomposed into two parallel bulk line operators of $w$ on the two sides of that layer.\footnote{If, say, $S^x$ crosses some layers in the $y$-foliation, then one has to ``join'' the two bulk line operators of $w$ with open string operators of $S^y$ from those orthogonal layers.} It follows that the line operators $S$ on the layers generate a subsystem symmetry on the boundary due to the global relation $\mathcal U_S = 1$, where $\mathcal U_S$ was the surface operator  associated with $S$ that generated the ``diagonal'' 1-form symmetry in the stack (i.e., before gauging).
\end{enumerate}

Now that we know all the operators in the symmetry TFT after the condensation, let us consider the fate of anyon permutation symmetries. In particular, consider a permutation $g\in\aut(\mathcal C)$ of the anyons in $\mathcal C$. First, we consider the case where the set $\mathcal A$ is preserved by the permutation $g$.

\begin{theorem}\label{thm:2-fol-sym-preserve}
For two foliations, if the anyon permutation $g$ preserves the set of Abelian bosons to be condensed, i.e., $g(\mathcal A) = \mathcal A$, then the anyon permutation yields an invertible symmetry in the symmetry TFT.
\end{theorem}

We omit the proof since it is very similar to the one for Theorem~\ref{thm:1-fol-sym-preserve} in the case of one foliation. The examples given there also extend to the two-foliation case with appropriate changes to the operator content.

In the more general scenario where the set $\mathcal A$ is not preserved, whether the permutation $g$ still remains an invertible symmetry depends on the orbits of the permutation and their 1-form charges. We consider two subcases: the anyon $S$ that generates $\mathcal A$ is mapped to (i) an anyon $S' \notin \mathcal A$ that is uncharged under $\mathcal A$, i.e., $S$ braids trivially with $S'$, and (ii) an anyon $W_q$ with charge $q\ne0$.

In the first case, we have the following general result.

    \begin{theorem}\label{thm:2-fol-no-go}
    For two foliations, if the anyon permutation $g$ maps the anyon $S$ that generates $\mathcal A$ to another anyon $S'$ outside $\mathcal A$ that braids trivially with $S$ (i.e., $S'$ is uncharged under the 1-form symmetry $\mathcal A$), then $g$ does not yield an invertible symmetry in the symmetry TFT.
\end{theorem}
    \begin{proof}
    First, the mobility of the particles must be preserved by the symmetry, so $w$, which corresponds to a lineon, must map to another lineon. We already showed that $S$ on a layer is equivalent to the product of $w$ and $\bar w$ in the bulk on the two sides of that layer. There are two possibilities for $w$ to map into:
    \begin{itemize}
    \item If $w$ is mapped to $w^k$, then $S$ is mapped to $S^k$ too, which lies in $\mathcal A$.
    \item If $w$ is mapped to a composite lineon of the form $W_q^x\cdots \tilde W_{-q}^y$ (where $q$ may or may not be $0$ and the dots denote dressing with Wilson lines of the layer gauge fields $A^x,A^y$ that we omit for brevity), then $S$ is mapped to a product of a pair of those lineons. Note that $w^N = 1$, so $W_q$ and $\tilde W_{-q}$ must be Abelian anyons whose $N$-th powers are trivial. But then, the product of lineons would be the strip operator $W^x_q \cdots \bar W^x_{-q}$ which cannot be the genuine line operator $S'$ on a layer.
    \end{itemize}
In either case, $S$ is not mapped to $S'$ on the layers, so there is no invertible symmetry consistent with the original anyon permutation $g$.
    \end{proof}

We leave the general treatment of the second case to the future, but we discuss the example of electromagnetic duality in the toric code in Appendix~\ref{app:KW-residual} for one foliation and Appendix~\ref{sec:plaquette-ising} for two foliations.

\subsubsection{Three (or more) foliations}

Finally, we discuss the case of three (or more) foliations. We stress that the three foliations here are not linearly independent. Recall that the foliations are determined by the boundary, which are then extended orthogonally into the bulk. But the boundary is 2+1d, so it can have at most two linearly independent foliations. In other words, any additional foliation must be linearly dependent, and the same is true in the bulk of the symmetry TFT.

Since there is no foliation with normal in the $z$ direction, increasing the number of foliations beyond two does not result in particles with new kinds of mobility (i.e., fractons). The set of operators is similar to that in the case of two foliations: (i) genuine line operators (planons) on the layers, (ii) composite line operators (lineons) at the intersection of layers, (iii) strip operators (planons) between adjacent layers, and (iv) bulk line operators (lineons). Moreover, the general statements for two foliations --- whether the anyon permutation symmetry of the stack yields an invertible symmetry of the symmetry TFT --- continue to hold even when there are three (or more) foliations.

\subsection{Fusion rules}\label{sec:fusion}

The fusion rules of anyonic non-invertible subsystem symmetry can be inferred from the fusion rules of non-invertible symmetry in 1+1d related to anyon permutation in 2+1d bulk, as discussed in e.g. \cite{Zhang:2023wlu,Cordova:2023bja}. We proceed in two steps: we first recall how the fusion rules of a non-invertible symmetry in 1+1d follow from an anyon permutation in the 2+1d symmetry TFT, and then derive from them the fusion rules of the anyonic non-invertible subsystem symmetry.

For the first step, while the surfaces generating anyon permutation symmetry obey group-like invertible fusion when the supports are closed surfaces, when the surfaces have boundaries the fusions become non-invertible \cite{Barkeshli:2014cna,Kaidi:2022cpf}:
\begin{equation}
    \mathcal D_g(M)\times \overline{\mathcal D_g(M)}=\sum_{a} W_a(\partial M)=:{\cal W}(\partial M)~,
\end{equation}
where $M$ is the support of the anyon permutation symmetry, and the sum runs over the anyon lines $W_a$ that can be absorbed by the boundary of $\mathcal D_g(M)$, supported on $\partial M$. (In the above equation, we omitted an overall normalization factor.)
Then, when the surface in 2+1d ends on a 1+1d boundary, it gives a symmetry whose fusion rule depends on the boundary condition. For boundaries where some symmetry lines ${\cal A}'$ condense, ${\cal W}$ is reduced by $x\sim  x\cdot a'$ for $x\in {\cal W},\,a'\in {\cal A}'$ (the prime is to distinguish it from ${\cal A}$ defined earlier).

For the second step, since the symmetry TFT for the anyonic non-invertible subsystem symmetry is related to a stack of anyon theories by condensing ${\cal A}$, the two bulk theories are related by a gapped interface as in Fig.~\ref{fig:symtftboundary}. Thus, we can discuss the fusion rules using the stack of anyon theories and then gauging the symmetry ${\cal A}$. Concretely, the fusion rule of the stack is the product of the 1+1d fusion rules of the individual layers, and gauging ${\cal A}$ imposes the global relation among the symmetry lines of ${\cal A}$ on the layers, which identifies some of the projectors in that product. We carry this out for the Kramers-Wannier duality in Appendix~\ref{app:KW-fusion}, eq.~\eqref{eq:KW-sub-fusion}. The 1+1d fusion rules of the order-four example are given in eq.~\eqref{eq:order4-fusion}.

\subsection{Example: lattice model for the symmetry TFT from an order-four permutation of two toric codes}
\label{sec:order4-symtft}

Let us illustrate the symmetry TFT construction using the example of a stack of two copies of 2d toric code with condensation of diagonal $m$ anyons from one of the copies. Recall that this is Example~3 of Section~\ref{sec:1-fol-symtft}.

We use the labels $\{1,e,m,f\}$ and $\{1,e',m',f'\}$ for the anyons of the two copies, the permutation $g$ of \eqref{eq:g-order4}, and ${\cal A}=\{1,m\}$, which is preserved by $g$. Similarly, we use primes for the Pauli operators of the qubits of the second copy of the toric code on each layer. In this example, we condense the diagonal product of $m$ from all the layers. Since this does not involve the second (primed) copy of toric code on the layers, they go along for the ride. So we can focus on the first (unprimed) copy on each layer.

The resulting Hamiltonian of the first copy is derived in Appendix~\ref{sec:ex-symtft-em-TC}: (i) one foliation gives a stack of toric codes on the dual layers, and (ii) two orthogonal foliations give the 3+1d anisotropic lineon model of \cite{Shirley:2018nhn} (Fig.~\ref{fig:anisotropic}). This is the gauging of the 1-form symmetry of the 3+1d bulk. It should be distinguished from the gauging in the coupled-wire construction of Section~\ref{sec:lattice}, where the diagonal symmetry of the 2+1d stack of chains is a 0-form symmetry.

\subsection{Gapped boundaries of the symmetry TFT}
\label{sec:gappedboundarysymtft}

\begin{figure}[t]
    \centering
    \includegraphics[width=0.5\linewidth]{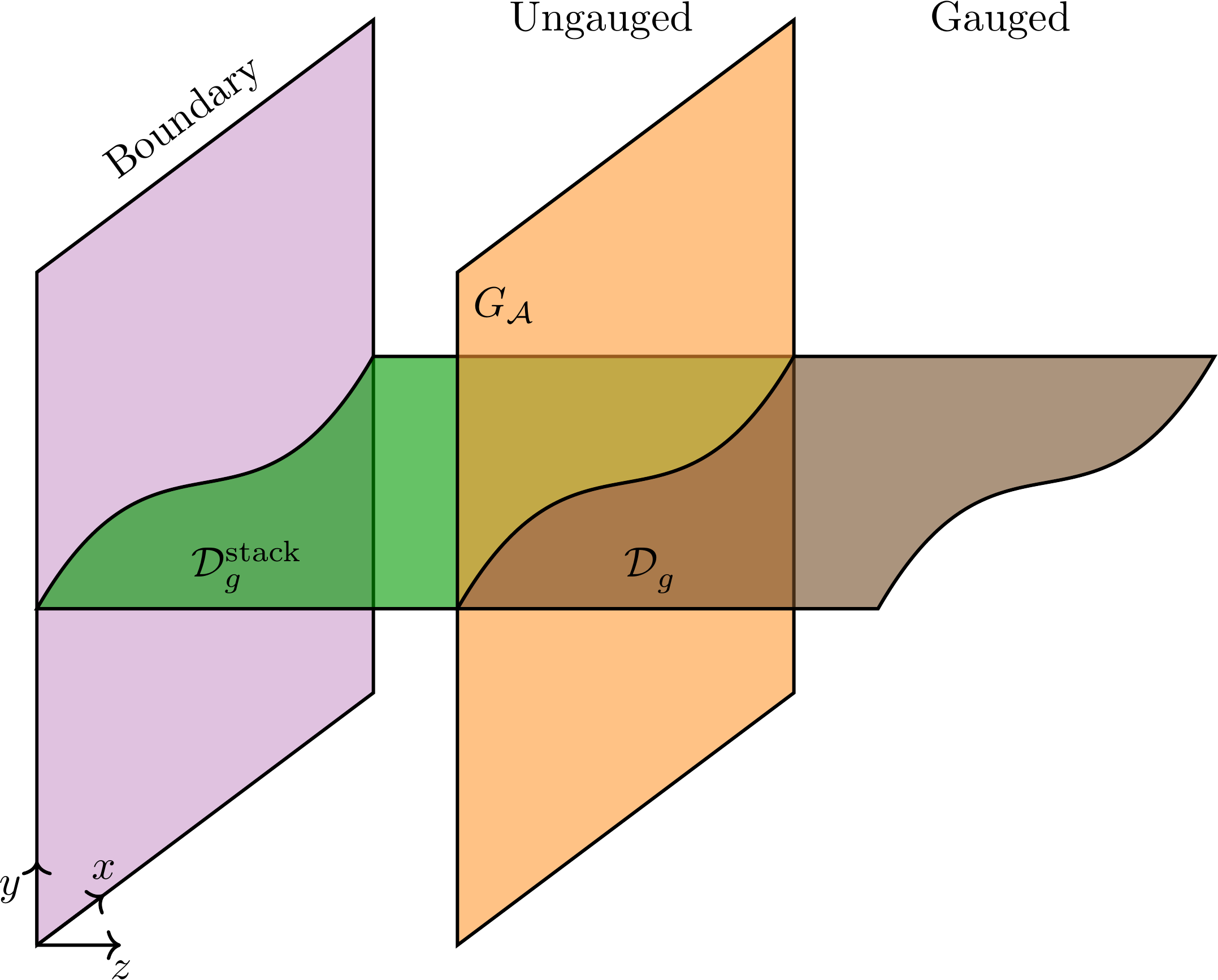}
    \caption{The gapped boundaries of the symmetry TFT correspond to the gapped boundaries (pink) of the ungauged theory (the stack of $\mathcal C$) by fusing with the gapped interface (orange) that implements gauging. The green domain wall $\mathcal D^\text{stack}_g$ generates the anyon permutation symmetry in the stack, and we focus on the anyon permutation symmetry that can pass through the orange gauging interface, where it becomes the brown domain wall $\mathcal D_g$ (see Fig.~\ref{fig:symmetrygauging}). In this case, symmetric gapped boundaries of the ungauged theory correspond to symmetric gapped boundaries of the gauged theory, and vice versa.
    }
    \label{fig:symtftboundary}
\end{figure}

The gapped boundaries of the symmetry TFT are closely related to those of the stack of the anyon theory $\mathcal C$. This is because the symmetry TFT admits a gapped interface with the stack,
namely, the gauging interface $G_{\mathcal A}$ that gauges the ``diagonal'' 1-form symmetry generated by the surface operator $\mathcal U_a$ made from the stack of string operators $a\in {\cal A}$. Thus, given a gapped boundary of the stack, we fuse the gauging interface onto it to obtain a gapped boundary of the symmetry TFT. This is illustrated in Fig.~\ref{fig:symtftboundary}.

We will focus on \emph{simple} gapped boundaries, where the boundary does not have condensed local operators that produce multiple vacua.

\begin{itemize}
\item \textbf{Simple gapped boundary:} Say we have a simple gapped boundary of the stack of ${\cal C}$ --- e.g., we can take a simple gapped boundary of $\mathcal C$ on each layer. To see that the above fusion construction gives a simple gapped boundary of the symmetry TFT, we have to show that there are no condensed local operators on the boundary. The only way they can arise is from line operators in the stack that can end on the gauging interface and the boundary (because when the interface is fused with the boundary, the line operators become local operators). However, the only operators in the stack that can terminate on the gauging interface are the surface operators $\mathcal U_a$ that generate the ``diagonal'' 1-form symmetry, so no line operator by itself can terminate on the gauging interface.\footnote{If the surface associated with $\mathcal U_a$ is a thin tube, which could be interpreted as a line operator, then the surface is actually trivial.} Therefore, the resulting gapped boundary of the symmetry TFT is also simple.

\item \textbf{Symmetric gapped boundary:} Provided the set $\mathcal A$ is preserved by the permutation $g$, a gapped boundary of the stack of $\mathcal C$ that is symmetric under the anyon permutation symmetry gives a gapped boundary of the symmetry TFT that is symmetric under the corresponding anyonic non-invertible subsystem symmetry. This follows from our earlier observation that the domain wall associated with the anyon permutation can pass through the gauging interface when the permutation $g$ preserves the set of condensed anyons $\mathcal A$. See Fig.~\ref{fig:symmetrygauging} for an illustration.

\item \textbf{The converse.} The no-go statements of Section~\ref{sec:anomalyinternal} use the opposite direction: a simple symmetric gapped boundary of the symmetry TFT must give a simple symmetric gapped boundary of the stack. Fusing the gauging interface onto a boundary of the symmetry TFT from the other side, which gauges the dual 1-form symmetry and undoes the condensation, gives a gapped boundary of the stack, and it is symmetric because the domain wall passes through the interface in this direction as well. It is simple by the argument of the first item applied on the other side of the interface: the operators of the symmetry TFT that can terminate on the interface are the surface operators $e^{i\oint b}$ that generate the dual symmetry, and no line operator can terminate on it by itself, so the fusion creates no local operator on the boundary and does not turn a simple boundary into a sum of boundaries permuted by the symmetry. The boundary anyon theory $\Cb$ can change under the fusion, since the surface operators stretched between the interface and the boundary become line operators. This is why the no-go statements have to hold for every $\Cb$.

\end{itemize}
Therefore, analyzing the gapped boundaries of the stack is enough to classify the gapped boundaries of the symmetry TFT.

\begin{figure}[t]
    \centering
    \includegraphics[width=0.3\linewidth]{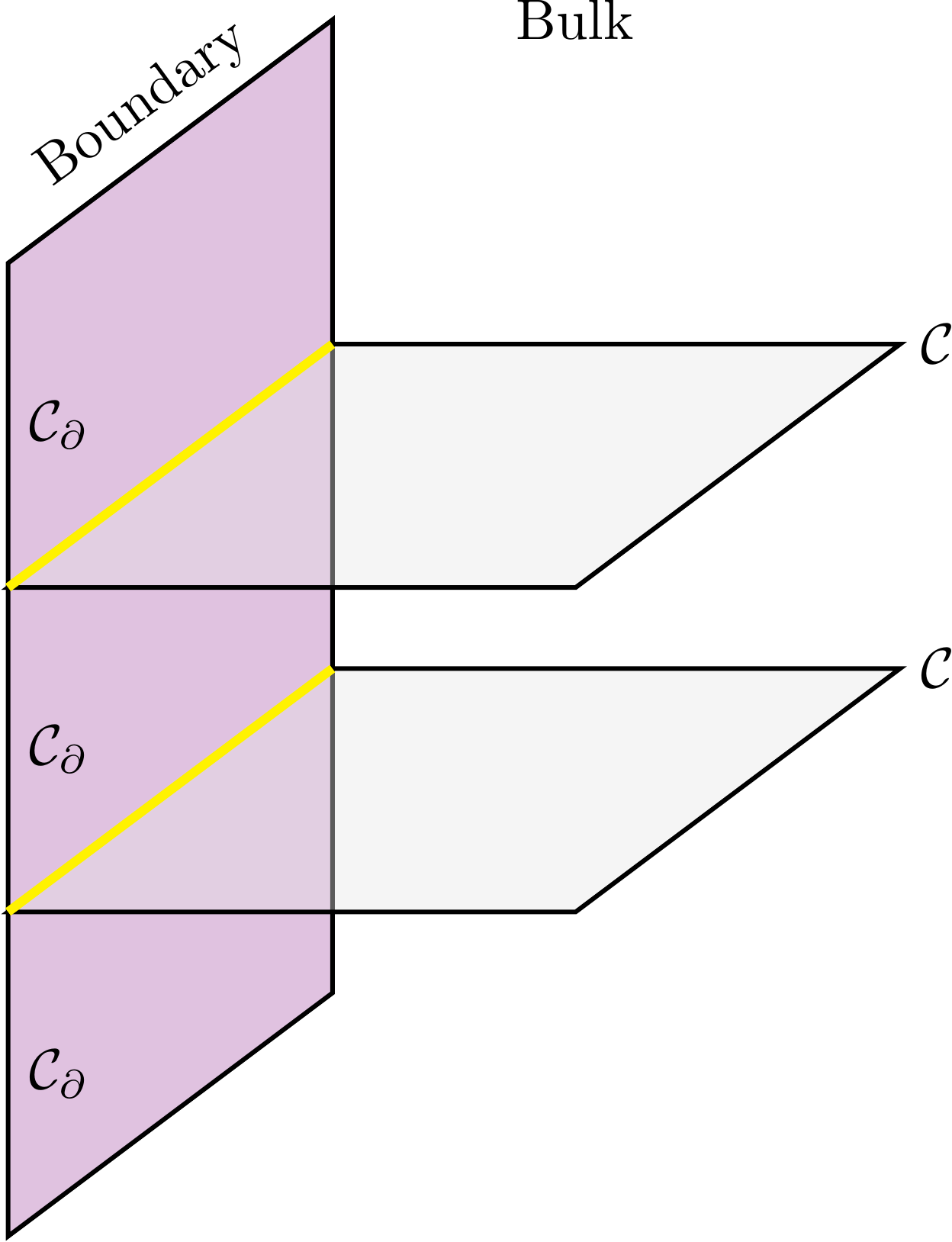}
    \caption{Structure of a gapped boundary of the ungauged theory (the stack of $\mathcal C$ on the grey layers) for one foliation. The pink strips on the boundary host an anyon theory $\Cb$ and each yellow line (the boundary of a layer) corresponds to a gapped junction, or equivalently, a gapped boundary of the folded theory $\mathcal C \times \Cb \times \overline{\Cb}$.
    }
    \label{fig:gappedboundary}
\end{figure}

For one foliation, the gapped boundary consists of strips of a boundary anyon theory $\Cb$, with gapped junctions between $\Cb,\Cb,{\cal C}$. (See Fig.~\ref{fig:gappedboundary}.)
The latter can be viewed as a gapped boundary of the 2+1d theory ${\cal C}\times \Cb\times\overline{\Cb}$ upon folding.
Thus the gapped boundaries can be described by
\begin{itemize}
    \item an anyon theory $\Cb$ on the boundary strips and
    \item a Lagrangian algebra of  ${\cal C}_e\times {\cal C}_{\partial,L(e)}\times \overline{{\cal C}_{\partial,R(e)}}$ for each $e$, where $e$ is an edge on the boundary (i.e., it is the boundary of a bulk layer), and $L(e)$ and $R(e)$ correspond to the boundary strips on the two sides of the edge $e$.

\end{itemize}
In particular, one can always stack another anyon theory $\tilde{\cal C}_\partial$ on the 2+1d boundary (not to be confused with the bulk stack) to give a new gapped boundary; this corresponds to modifying the boundary anyon theory $\Cb\rightarrow \Cb\times\tilde{\cal C}_\partial$ while leaving the theory ${\cal C}$ in the bulk stack intact.

In the construction of gapped boundaries, we focus on translation-invariant gapped boundaries, which implies that each boundary strip has the same anyon theory $\Cb$ and each gapped junction is the same.

\begin{figure}[t]
    \centering
    \includegraphics[width=0.4\linewidth]{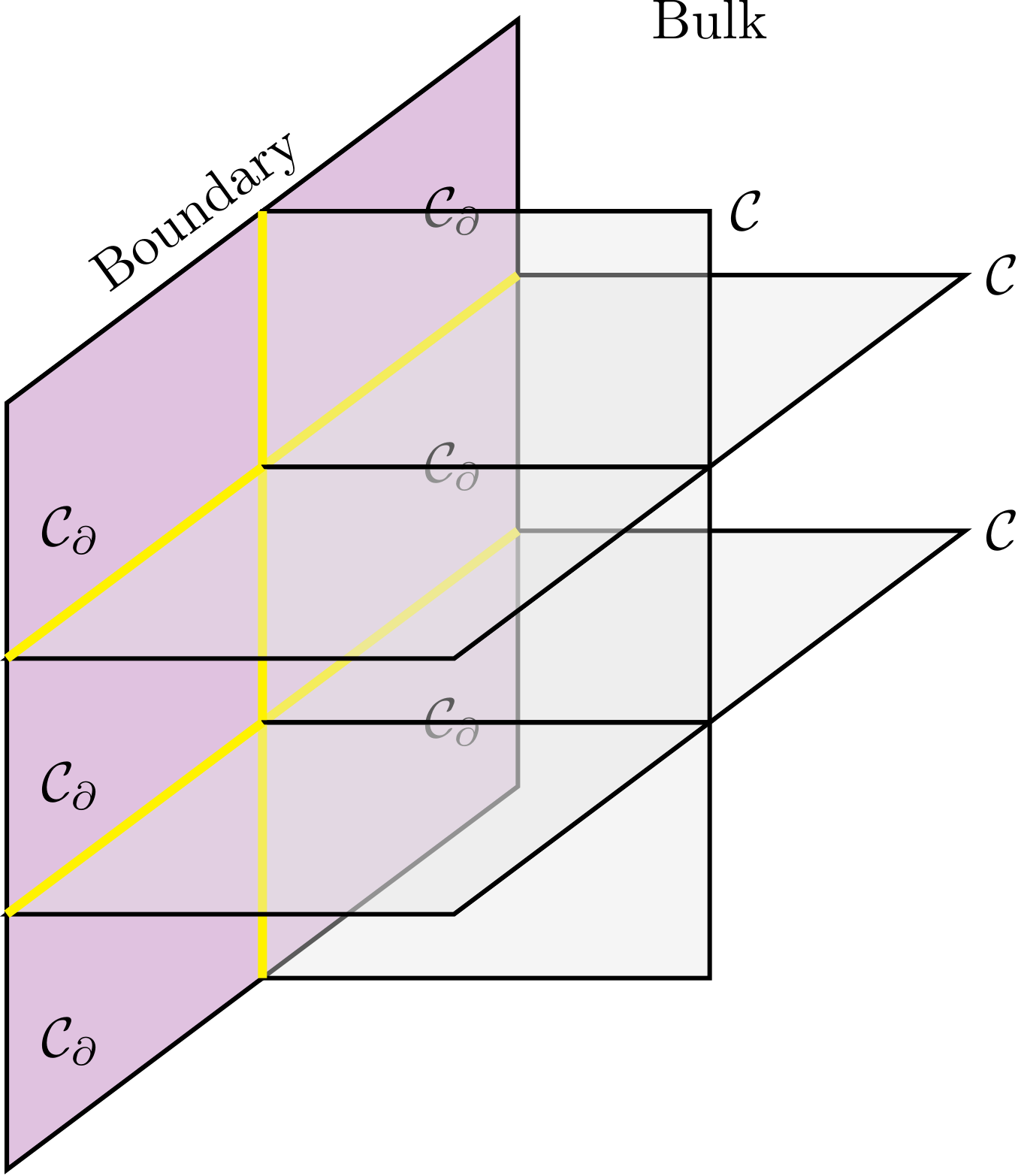}
    \caption{Structure of a gapped  boundary of the ungauged theory (the stack of $\mathcal C$ on the grey layers) for two foliations. The pink plaquettes on the boundary host an anyon theory $\Cb$ and each yellow segment on the boundary lattice corresponds to a gapped junction, or equivalently, a gapped boundary of the folded theory ${\cal C}\times \Cb\times\overline{\Cb}$).}
    \label{fig:gappedboundary2foliation}
\end{figure}

For two foliations, the story is similar except that the boundary anyon theory $\Cb$ is on boundary plaquettes instead of strips. The gapped boundary is, once again, specified by $\Cb$ together with a gapped junction on each edge of the boundary lattice. (See Fig.~\ref{fig:gappedboundary2foliation}.)

\section{Dynamical Consequences of Internal Anyonic Non-Invertible Subsystem Symmetries}
\label{sec:anomalyinternal}

In this section, we explore the dynamical consequences of anyonic non-invertible subsystem symmetries using the symmetry TFT as in e.g. \cite{Zhang:2023wlu,Cordova:2023bja}.
For a 2+1d model with such a symmetry, one can ask (1) whether the model can be gapped with ground states that preserve the symmetry, and (2) whether it can have a unique gapped ground state. A unique gapped ground state is symmetric, so question 2 is a special case of question 1, and we focus on the first question. In terms of the symmetry TFT, question 1 asks whether there is a symmetry-preserving gapped boundary, and question 2 whether there is a gapped boundary that hosts an invertible phase. With the description of the gapped boundaries in Section~\ref{sec:gappedboundarysymtft}, we can answer the first question, and hence deduce dynamical constraints from the symmetries.

\subsection{Anyonic non-invertible subsystem symmetries that do not mix with lattice isometry}
\label{sec:dynwolatticesymmetry}

We start with the anyonic non-invertible symmetry in 2+1d that corresponds to an anyon permutation symmetry in the bulk without mixing with lattice isometry --- in other words, \emph{internal} anyonic non-invertible subsystem symmetry. We postpone the discussion of \emph{crystalline} anyonic non-invertible subsystem symmetries to Section~\ref{sec:dynwithlatticesymmetry}.

Recall that the gapped boundary of the stack of $\mathcal C$ is constructed from an anyon theory $\Cb$ on the boundary and a gapped junction between $\mathcal C$ and two copies of $\Cb$ on either side of the edge. The latter can be recast as a Lagrangian algebra of the folded theory $\mathcal C \times \Cb \times \overline{\Cb}$, which can be written as
\ie\label{eqn:symmetricL}
    {\cal L}^e=\bigoplus_i n_i^e a_i^e\otimes b_i^e\otimes c_i^e,\qquad a_i^e\in {\cal C},b_i^e\in \Cb,c_i^e\in \overline{\Cb}~,
\fe
where $e$ labels the edge on the boundary and $n_i^e$ are non-negative integers. Omitting the edge label $e$ for brevity (without loss of generality if the boundary is translationally-invariant), we can write this more concisely as
\ie\label{eqn:candidateL}
\mathcal L = \bigoplus_a a \times \mathcal L^\partial_a~,
\fe
where $a \in \mathcal C$ and $\mathcal L^\partial_a$ is a sum of anyons in $\Cb \times \overline{\Cb}$. We stress that, unlike what the notation suggests, $\mathcal L^\partial_a$ does not have to be a Lagrangian algebra of $\Cb \times \overline{\Cb}$.

The anyon permutation symmetry $g$ allows symmetric gapped phases if the stack of $\mathcal C$ has symmetric gapped boundaries. By the standing assumption of Section~\ref{sec:anyonsymmetry}, $g$ permutes the anyons of $\mathcal C$ and does not act on the anyons of the boundary theory $\Cb$. Symmetric gapped boundaries are then described by \emph{symmetric} Lagrangian algebras, which satisfy $g(\mathcal L) = \mathcal L$, where $g(\mathcal L)$ is the image of $\mathcal L$ under the action of $g$ on the factor $\mathcal C$ and of the identity on the factor $\Cb\times\overline{\Cb}$. Since $\mathcal L$ is an algebra and not only a sum of anyons, the precise definition is the following: $\mathcal L$ is symmetric, or $g$-invariant, if there is an isomorphism of algebras $g(\mathcal L)\to\mathcal L$ that restricts to the identity on $\mathcal L\cap(\Cb\times\overline{\Cb})$, i.e., on the anyons of the boundary theory that are condensed at the junction. An isomorphism that acts on these anyons by a nontrivial automorphism would combine $g$ with a permutation of the boundary anyons, which the standing assumption excludes.\footnote{\label{fn:ising-junction}An example is the toric code ${\cal C}$ with the electromagnetic duality $g$ and the Ising theory $\Cb$ with anyons $1,\sigma,\psi$. The Lagrangian algebra ${\cal L}=1\boxtimes(1\bar 1+\psi\bar\psi)+(e+m)\boxtimes\sigma\bar\sigma+f\boxtimes(\psi\bar 1+1\bar\psi)$ is invariant under $e\leftrightarrow m$ as a sum of anyons, and $e$ appears in it although $M_{e,e}=1\neq M_{e,m}=-1$. However, after the condensation of $\psi\bar\psi$, the anyon $\sigma\bar\sigma$ splits into two different deconfined anyons, and the junction identifies $e$ with one of them and $m$ with the other. Every isomorphism $g({\cal L})\to{\cal L}$ acts on $\psi\bar\psi$ by the sign $-1$, which exchanges these two anyons. So ${\cal L}$ is invariant only under the duality combined with this exchange of boundary anyons, which is not a symmetry of the kind we consider. The no-go statements below do not address such junctions.} This requirement implies that the multiplicities of the anyons in $\mathcal L$ are $g$-invariant. When ${\cal C}$ and $\Cb$ are Abelian, so that $\mathcal L$ is a Lagrangian subgroup, it is equivalent to the invariance of the subgroup,\footnote{For Abelian theories, every anyon appears in ${\cal L}$ at most once, and the multiplication on a Lagrangian subgroup is unique up to isomorphism. So if $g({\cal L})={\cal L}$ as a set of anyons, an isomorphism $g({\cal L})\to{\cal L}$ exists, and it can only multiply each anyon of ${\cal L}$ by a phase. The requirement is that these phases can be chosen to be $1$ on the condensed boundary anyons. This is always possible. The phases on the condensed boundary anyons are compatible with fusion, so they extend to phases $\chi(x)$ on all the anyons $x$ of ${\cal L}$ with $\chi(xy)=\chi(x)\chi(y)$. Multiplying every anyon $x$ of ${\cal L}$ by $\chi(x)^{-1}$ preserves the multiplication of ${\cal L}$, and it removes the phases on the condensed boundary anyons.} but in general it is a stronger condition. If for any choice of $\Cb$, there is no choice of $\mathcal L$ that is symmetric under $g$, then there cannot be a symmetric gapped boundary of the stack for that $g$. By the converse statement of Section~\ref{sec:gappedboundarysymtft}, it follows that the symmetry TFT also does not have a symmetric gapped boundary, and hence there is no symmetric gapped phase for the corresponding anyonic non-invertible subsystem symmetry.

\paragraph{Assumptions.} We make explicit the assumptions behind this argument, which are used in all the no-go statements below.
\begin{itemize}
\item[(a)] Gapped phases of a 2+1d system with the symmetry correspond to gapped boundaries of the symmetry TFT, and symmetric gapped phases to symmetric gapped boundaries, as for finite symmetries in 1+1d \cite{Ji:2019jhk,Gaiotto:2020iye,Kaidi:2022cpf}. A boundary that is a direct sum of simple boundaries permuted by the symmetry describes spontaneous symmetry breaking.
\item[(b)] Every gapped boundary of the stack has the structure of Figs.~\ref{fig:gappedboundary} and \ref{fig:gappedboundary2foliation}: an anyon theory on each boundary strip (or plaquette), and a gapped junction on each edge. The boundary theories may differ from strip to strip, so translation invariance is not needed for the no-go statements: the argument below only uses the junction on a single edge, and it applies verbatim with $\Cb\times\overline{\Cb}$ replaced by ${\cal C}_{\partial,L(e)}\times\overline{{\cal C}_{\partial,R(e)}}$.
\item[(c)] The symmetry does not permute the anyons of the boundary theories; this is the standing assumption of Section~\ref{sec:anyonsymmetry}. The no-go statements therefore concern gapped boundaries on which the symmetry acts only through the anyons of ${\cal C}$.
\end{itemize}
Under these assumptions, the absence of a $g$-invariant Lagrangian algebra of the junction rules out symmetric gapped phases.

\begin{theorem}\label{thm:nolatticesymmetry}
A system with an anyonic non-invertible subsystem symmetry that is not spontaneously broken must be gapless if there is no $g$-invariant Lagrangian algebra of ${\cal C}\times \Cb\times \overline{\Cb}$ for any anyon theory $\Cb$.
\end{theorem}

Given the crucial role they play in classifying symmetric gapped phases of anyonic non-invertible subsystem symmetries, let us understand the structure of the symmetric Lagrangian algebras of the stack. We do not assume that the anyons are Abelian. We write ${\cal D}=\Cb\times\overline{\Cb}$ and
\ie\label{eqn:L-multiplicities}
{\cal L}=\bigoplus_{a\in{\cal C},\,b\in{\cal D}} n_{a,b}\; a\boxtimes b~,\qquad {\cal L}^\partial_a=\bigoplus_{b\in{\cal D}}n_{a,b}\,b~,
\fe
where $a$ and $b$ run over the simple anyons, and $n_{a,b}$ are non-negative integers with $n_{1,1}=1$. We say that $a\boxtimes b$ is in ${\cal L}$, and that $b$ is in ${\cal L}^\partial_a$, if $n_{a,b}\neq0$. For simple anyons $x,y,z$ of an anyon theory, we denote by $N_{xy}^z$ the fusion multiplicities, by $\theta_x=e^{2\pi i h(x)}$ the topological spins, and by
\ie\label{eqn:channel-monodromy}
M^{z}_{x,y}=R^{yx}_zR^{xy}_z=\frac{\theta_z}{\theta_x\theta_y}~,
\fe
the phase by which the double braiding of $x$ and $y$ acts on the $N_{xy}^z$-dimensional space of the fusion channel $z\subset x\otimes y$. The scalar monodromy is the average of these phases over the fusion channels,
\ie\label{eqn:scalar-monodromy}
M_{x,y}=\frac{S_{x,y}S_{00}}{S_{0,x}S_{0,y}}=\sum_z N_{xy}^z\,\frac{d_z}{d_xd_y}\,M^{z}_{x,y}~,
\fe
where $d_x$ are the quantum dimensions. It is a phase if and only if all the fusion channels of $x\otimes y$ have the same $M^z_{x,y}$. This is the case if $x$ or $y$ is Abelian, since the fusion channel is then unique. The following observations are helpful.
\begin{itemize}
    \item \emph{Action of $g$.} The anyon permutation $g$ acts nontrivially only on the anyons of $\mathcal C$, while the anyons of $\Cb$ are invariant. If ${\cal L}$ is symmetric, then $n_{g(a),b}=n_{a,b}$ for all $a$ and $b$, so we can identify ${\cal L}^\partial_a$ with ${\cal L}^\partial_{g(a)}$ in the decomposition $\mathcal L = \bigoplus_a a \times \mathcal L^\partial_a$.

    \item \emph{Bosons.} Every simple anyon in ${\cal L}$ is a boson: $\theta_a\theta_b=1$ if $n_{a,b}\neq0$.

    \item \emph{Mutual locality, channel by channel.} Take two simple anyons $a\boxtimes b_1$ and $a'\boxtimes b_2$ in ${\cal L}$. Their fusion is
    \ie\label{eqn:fusion-in-L}
    (a\boxtimes b_1)\otimes(a'\boxtimes b_2)=\bigoplus_{c\in{\cal C},\,d\in{\cal D}}N_{aa'}^{c}\,N_{b_1b_2}^{d}\;c\boxtimes d~,
    \fe
    and the double braiding acts on the channel $c\boxtimes d$ by the phase $M^{c}_{a,a'}M^{d}_{b_1,b_2}$. Since ${\cal L}$ is commutative, its multiplication ${\cal L}\otimes{\cal L}\to{\cal L}$ is invariant under the double braiding. Hence, restricted to $(a\boxtimes b_1)\otimes(a'\boxtimes b_2)$, the multiplication vanishes on every channel on which this phase is nontrivial. It can be nonzero only on channels $c\boxtimes d$ that are in ${\cal L}$, and on these the phase is trivial because all three anyons are bosons:
    \ie\label{eqn:channel-locality}
    M^{c}_{a,a'}\,M^{d}_{b_1,b_2}=\theta_c\,\theta_d=1\qquad\text{if } N_{aa'}^{c}N_{b_1b_2}^{d}\neq0 \text{ and } n_{c,d}\neq0~.
    \fe
    Moreover, the multiplication of two simple anyons of ${\cal L}$ never vanishes,\footnote{This follows from associativity. Let $x$ and $y$ be simple anyons in ${\cal L}$, and write $x\cdot y$ for the image of $x\otimes y$ under the multiplication. A condensed anyon can annihilate with its antiparticle into the condensate: ${\cal L}$ contains the antiparticle $\bar x$, and $\bar x\cdot x$ contains the vacuum $1$ (the pairing on ${\cal L}$ given by the multiplication followed by the projection to the vacuum is nondegenerate). Hence $(\bar x\cdot x)\cdot y$ contains $1\cdot y=y$ and is nonzero. By associativity it equals $\bar x\cdot(x\cdot y)$, so $x\cdot y\neq0$.} so at least one such channel exists:
    \ie\label{eqn:channel-existence}
    \text{there are } c\subset a\otimes a' \text{ and } d\subset b_1\otimes b_2 \text{ with } n_{c,d}\neq0~.
    \fe
    This is what mutual locality means in general: $a\boxtimes b_1$ and $a'\boxtimes b_2$ have trivial double braiding in the fusion channels through which they multiply in ${\cal L}$. The other fusion channels are projected out by the multiplication, and the double braiding can be nontrivial on them. In particular, the scalar monodromy $M_{a,a'}M_{b_1,b_2}$ of two anyons in ${\cal L}$ need not be $1$, and need not be a phase. For example, in the Lagrangian algebra $1\bar 1+\sigma\bar\sigma+\psi\bar\psi$ of the Ising theory times its conjugate, $\sigma\bar\sigma\otimes\sigma\bar\sigma=1\bar1+\psi\bar 1+1\bar\psi+\psi\bar\psi$, the double braiding is trivial on the channels $1\bar1$ and $\psi\bar\psi$ and equal to $-1$ on the channels $\psi\bar1$ and $1\bar\psi$, which are not in the algebra, and $M_{\sigma\bar\sigma,\sigma\bar\sigma}=0$. If the four anyons $a,a',b_1,b_2$ are Abelian, the fusion channel is unique, and \eqref{eqn:channel-locality} and \eqref{eqn:channel-existence} reduce to the familiar statements that the anyons in ${\cal L}$ are closed under fusion and that $M_{a,a'}M_{b_1,b_2}=1$.

    \item \emph{Symmetric ${\cal L}$.} Let ${\cal L}$ be symmetric, and take $b_1$ and $b_2$ in ${\cal L}^\partial_a={\cal L}^\partial_{g(a)}$, so that $a\boxtimes b_1$, $a\boxtimes b_2$ and $g(a)\boxtimes b_2$ are all in ${\cal L}$. Applying the previous observation to the pair $a\boxtimes b_1$, $a\boxtimes b_2$ and to the pair $a\boxtimes b_1$, $g(a)\boxtimes b_2$, we find fusion channels
    \ie\label{eqn:channels-a-ga}
    c\subset a\otimes a~,\quad d\subset b_1\otimes b_2~,\quad n_{c,d}\neq0~,\qquad\qquad
    c'\subset a\otimes g(a)~,\quad d'\subset b_1\otimes b_2~,\quad n_{c',d'}\neq0~,
    \fe
    and for all such channels
    \ie\label{eqn:locality-a-ga}
    M^{c}_{a,a}\,M^{d}_{b_1,b_2}=1~,\qquad M^{c'}_{a,g(a)}\,M^{d'}_{b_1,b_2}=1~.
    \fe
    The first equation determines the braiding of $a$ with itself in the channel $c$ from the braiding of $b_1$ and $b_2$ in the channel $d$, and the second determines the braiding of $a$ with $g(a)$ in the channel $c'$ from the braiding of $b_1$ and $b_2$ in the channel $d'$. Since $\theta_{g(a)}=\theta_a$, dividing the two equations gives
    \begin{equation}\label{eqn:fusionspincondition}
    h(c)-h(c')=h(d')-h(d)\quad\text{mod }1~.
    \end{equation}

    \item \emph{A single fusion channel in the boundary theory.} If $b_1\otimes b_2$ has a single fusion channel, for instance because $b_1$ or $b_2$ is Abelian, then $d=d'$ and \eqref{eqn:fusionspincondition} becomes
    \ie\label{eqn:fusionspincondition-single}
    h(c)=h(c')\ \text{mod }1~,\qquad\text{i.e.,}\qquad M^{c}_{a,a}=M^{c'}_{a,g(a)}~,
    \fe
    for all the channels $c\subset a\otimes a$ and $c'\subset a\otimes g(a)$ in \eqref{eqn:channels-a-ga}. If $a$ is also Abelian, then $c=a^2$ and $c'=a\,g(a)$ are unique, and we find
    \ie\label{eqn:R-condition}
    M_{a,a} = M_{a,g(a)}~.
    \fe
    For Abelian ${\cal C}$, we denote the set of anyons $a$ that obey this condition by ${\cal R}_g \subset \mathcal C$; it depends on the permutation $g$.

    \item \emph{Several fusion channels in the boundary theory.} If $b_1\otimes b_2$ has several fusion channels, $d$ and $d'$ can be different, and the conditions \eqref{eqn:channel-locality}--\eqref{eqn:fusionspincondition} do not relate the braiding of $a$ with itself to its braiding with $g(a)$. They can then be satisfied with $h(c)\neq h(c')$. In the example of footnote~\ref{fn:ising-junction}, for $a=e$ and $b_1=b_2=\sigma\bar\sigma$, the channels in \eqref{eqn:channels-a-ga} are $c=1$ with $d\in\{1\bar1,\psi\bar\psi\}$, and $c'=f$ with $d'\in\{\psi\bar1,1\bar\psi\}$, so that $h(c)-h(c')=h(d')-h(d)=\tfrac12$. In this case, the fusion and braiding of the anyons in ${\cal L}$ do not suffice, and one has to use the algebra structure of ${\cal L}$, in the form of the requirement that the isomorphism $g({\cal L})\to{\cal L}$ is the identity on the condensed boundary anyons. This is done in Lemma~\ref{lem:abelian-criterion} below, which shows for Abelian ${\cal C}$ and arbitrary $\Cb$ that every anyon of ${\cal C}$ in a symmetric ${\cal L}$ is in ${\cal R}_g$.

    \item For Abelian ${\cal C}$, the above conditions restrict the anyons $a$ that can appear in the candidate symmetric Lagrangian algebra:
\ie
{\cal L}=\bigoplus_{a\in \hat {\cal R}_g} a\times {\cal L}^\partial_a~,
\fe
    where $\hat {\cal R}_g$ is a subset of ${\cal R}_g$. We note that the anyons in the Lagrangian algebra need not be closed under fusion (except for the case of Abelian anyons), since the multiplication ${\cal L}\times {\cal L}\rightarrow {\cal L}$ projects out some of the fusion channels.

\end{itemize}

These observations suggest the following strategy to find obstructions to symmetric gapped phases of anyonic non-invertible subsystem symmetries for Abelian ${\cal C}$:
\begin{enumerate}
\item Compute the set $\mathcal R_g = \{a\in\mathcal C: M_{a,a} = M_{a,g(a)}\}$. This is independent of $\Cb$.

\item Look for an anyon $x\in{\cal C}$ that is not a boson but braids trivially with every anyon in ${\cal R}_g$. For Abelian ${\cal C}$, Lemma~\ref{lem:abelian-criterion} below shows that every anyon that braids trivially with all of ${\cal R}_g$ is a boson that belongs to every symmetric ${\cal L}$, for any $\Cb$. So if such an $x$ exists, there is no symmetric Lagrangian algebra for any $\Cb$, and hence, by Theorem~\ref{thm:nolatticesymmetry}, no symmetric gapped boundary of the symmetry TFT.
\end{enumerate}

The observations above use only the fusion and braiding of the anyons in ${\cal L}$. To cover all boundary theories $\Cb$, including those with several fusion channels, we use Lemma~\ref{lem:abelian-criterion} below. Let us first explain it in words for Abelian ${\cal C}$.

A junction does two things. First, it condenses some of the anyons of ${\cal C}$ by themselves. These are the anyons $a$ for which $a\boxtimes 1$ is in ${\cal L}$, and we denote this set by ${\cal A}_1$. In the same way, it condenses some of the anyons of $\Cb\times\overline{\Cb}$ by themselves. Second, the anyons that remain deconfined on the two sides pass through the junction, which identifies them one to one. The reason is that ${\cal L}$ is Lagrangian: the junction is gapped and supports no anyons of its own, so after the two condensations it is a transparent wall between the two resulting theories, and every deconfined anyon on one side continues as exactly one deconfined anyon on the other side. This is proven in \cite{Davydov:2010wit}. On the side of ${\cal C}$, the deconfined anyons are those that braid trivially with all anyons in ${\cal A}_1$, and two of them that differ by an anyon in ${\cal A}_1$ are regarded as the same. An anyon $a$ of ${\cal C}$ appears in ${\cal L}$ precisely when it is deconfined, and ${\cal L}^\partial_a$ then records the boundary anyon with which it is identified.

Now act with $g$. Since $g$ does not act on the boundary anyons, the junction is invariant only if $a$ and $g(a)$ are identified with the same boundary anyon. Because the identification is one to one, $a$ and $g(a)$ must be the same deconfined anyon, which means that they differ by a condensed anyon: $g(a)a^{-1}$ is in ${\cal A}_1$. Since $a$ braids trivially with the condensed anyons, it braids with $g(a)$ in the same way as with itself, which is the condition $M_{a,a}=M_{a,g(a)}$. This argument does not refer to fusion channels of the boundary anyons, so it applies to non-Abelian $\Cb$ as well.

\begin{lemma}\label{lem:abelian-criterion}
Let ${\cal C}$ be Abelian, let $\Cb$ be any anyon theory, Abelian or not, and let ${\cal L}$ be a symmetric Lagrangian algebra of ${\cal C}\times\Cb\times\overline{\Cb}$. Let ${\cal A}_1$ be the set of anyons $a$ of ${\cal C}$ such that $a\boxtimes 1$ is in ${\cal L}$, and let ${\cal A}_1^\perp$ be the set of anyons of ${\cal C}$ that braid trivially with all anyons in ${\cal A}_1$. Then:
\begin{enumerate}
\item ${\cal A}_1$ is a group of bosons with trivial mutual braiding, and $g({\cal A}_1)={\cal A}_1$.
\item An anyon $a$ of ${\cal C}$ appears in ${\cal L}$ if and only if $a\in{\cal A}_1^\perp$.
\item $g(a)a^{-1}\in{\cal A}_1$ for every $a\in{\cal A}_1^\perp$.
\end{enumerate}
Consequently, every anyon of ${\cal C}$ that appears in ${\cal L}$ is in ${\cal R}_g$, i.e., $\hat{\cal R}_g={\cal A}_1^\perp\subset{\cal R}_g$, and every anyon that braids trivially with all of ${\cal R}_g$ is a boson in ${\cal A}_1$.
\end{lemma}
\begin{proof}
We first derive the last two statements from 1--3. For $a\in{\cal A}_1^\perp$, the braiding is bilinear, so $M_{a,g(a)}=M_{a,a}M_{a,g(a)a^{-1}}=M_{a,a}$, because $g(a)a^{-1}$ is in ${\cal A}_1$ and $a$ braids trivially with ${\cal A}_1$. Therefore ${\cal A}_1^\perp\subset{\cal R}_g$. By the nondegeneracy of the braiding, an anyon that braids trivially with all of ${\cal R}_g\supset{\cal A}_1^\perp$ lies in $({\cal A}_1^\perp)^\perp={\cal A}_1$, and is therefore a boson.

Statements 1--3 are the precise form of the picture described above, and follow from the structure of Lagrangian algebras of a product of two anyon theories \cite{Davydov:2010wit}. Let ${\cal D}=\Cb\times\overline{\Cb}$. The anyons of ${\cal C}$ and of ${\cal D}$ that are condensed by themselves form condensable algebras ${\cal A}_1={\cal L}\cap{\cal C}$ and ${\cal B}={\cal L}\cap{\cal D}$, and ${\cal L}$ is determined by these together with a one-to-one map $\varphi$, compatible with fusion and braiding, from the deconfined anyons of ${\cal C}$ after condensing ${\cal A}_1$ to the deconfined anyons of ${\cal D}$ after condensing ${\cal B}$ (a braided equivalence $\varphi:{\cal C}^{\rm loc}_{{\cal A}_1}\to({\cal D}^{\rm loc}_{\cal B})^{\rm rev}$). Explicitly, ${\cal L}=\bigoplus_{M}M\boxtimes\varphi(M)^*$, where $M$ runs over the deconfined anyons of ${\cal C}$, and the summands are pairwise distinct. For Abelian ${\cal C}$, ${\cal A}_1$ is a group of bosons with trivial mutual braiding, and the deconfined anyons are the cosets $M=a{\cal A}_1$ with $a\in{\cal A}_1^\perp$. This gives statement 2. Since $g$ acts only on ${\cal C}$, we have $g({\cal L})=\bigoplus_M g(M)\boxtimes\varphi(M)^*$. An isomorphism of algebras $f:g({\cal L})\to{\cal L}$ maps $g({\cal A}_1)$ to ${\cal A}_1$, which gives statement 1, and it maps every summand $g(M)\boxtimes\varphi(M)^*$ of $g({\cal L})$ to a summand $M'\boxtimes\varphi(M')^*$ of ${\cal L}$. If $f$ is the identity on ${\cal B}$, then $\varphi(M')$ and $\varphi(M)$ are the same deconfined anyon of ${\cal D}$, hence $M'=M$ because $\varphi$ is one to one, and therefore $g(M)=M$. For $M=a{\cal A}_1$ this says that $g(a)a^{-1}\in{\cal A}_1$, which is statement 3.
\end{proof}
In the examples below, we use the lemma as in step 2 of the strategy above: we exhibit a non-boson $x$ that braids trivially with all of ${\cal R}_g$, which rules out symmetric Lagrangian algebras for every $\Cb$.

Note that if ${\cal C}$ is a (twisted or untwisted) finite group gauge theory and $g$ is an automorphism of the gauge group, then $\hat {\cal R}_g$ can be the sum of electric charges, and for this $\hat {\cal R}_g$ no $x$ exists (the only particle that braids trivially with all electric charges is a pure electric charge, but then the particle is already included in $\hat {\cal R}_g$). Thus the above strategy does not work in this case. In fact, there is no obstruction at all: the boundary that condenses all the electric charges is a Lagrangian algebra of ${\cal C}$, and it is invariant under any automorphism of the gauge group that preserves the twist, so it gives a symmetric gapped boundary with trivial $\Cb$.

\subsection{Example: partial electromagnetic duality in two copies of toric code}
\label{sec:Z2xZ2emp}

Let ${\cal C}$ be two copies of the $\mathbb Z_N$ toric code, with anyons labeled by $(Q_e,Q_m;Q_e',Q_m')\in\mathbb Z_N^4$ and spin
\begin{equation}
    h(Q_e,Q_m;Q_e',Q_m')=\frac{Q_eQ_m}{N}+\frac{Q_e'Q_m'}{N}\quad\text{mod }1~.
\end{equation}
The permutation $g$ is the electromagnetic duality of the second copy,
\begin{equation}
    g\left(Q_e,Q_m;Q_e',Q_m'\right)=\left(Q_e,Q_m;Q_m',Q_e'\right)~,
\end{equation}
and we condense ${\cal A}=\{(0,Q_m;0,0)\}\simeq\mathbb Z_N$, generated by the magnetic anyon $m$ of the first copy. Since $g$ acts trivially on the first copy, ${\cal A}$ is invariant, and $g$ survives the condensation for any number of foliations (Example~1 of Section~\ref{sec:1-fol-symtft}).

The electromagnetic duality of the toric code can be implemented by a finite-depth circuit \cite{Barkeshli:2022wuz,Shirley:2025yji,Kobayashi:2026upe,Thorngren:2026sxu}, and similarly for the $\mathbb Z_N$ toric code. Since the first copy is a spectator, the condition $M_{a,a}=M_{a,g(a)}$ of Section~\ref{sec:dynwolatticesymmetry} only involves the second copy, and gives
\begin{equation}
    {\cal R}_g=\left\{(Q_e,Q_m;Q_e',Q_m'):\ (Q_e'-Q_m')^2=0\ \text{mod }N\right\}~,
\end{equation}
with $(Q_e,Q_m)$ arbitrary. Write $N=\prod_p p^{k_p}$ as a product of powers of distinct primes, and let
\begin{equation}\label{eq:d-of-N}
    d=\prod_p p^{\lceil k_p/2\rceil}~.
\end{equation}
Then $q^2=0$ mod $N$ if and only if $d$ divides $q$, so every anyon in ${\cal R}_g$ has $Q_e'-Q_m'$ divisible by $d$. The anyon $x=(0,0;N/d,-N/d)$ then braids trivially with all of ${\cal R}_g$, so by Lemma~\ref{lem:abelian-criterion} $x\times1$ would have to belong to every symmetric Lagrangian algebra. Indeed, its braiding phase with $(Q_e,Q_m;Q_e',Q_m')$ is $e^{2\pi i(Q_m'-Q_e')/d}$. But $x$ has spin $-N/d^2{}=-\prod_{p:\,k_p\text{ odd}}p^{-1}$ mod $1$, which is nonzero whenever $N$ is not a perfect square, so no such Lagrangian algebra exists. For square-free $N$, $d=N$ and $x=(0,0;1,-1)$, with spin $-1/N$; for $N=8$, $d=4$ and $x=(0,0;2,-2)$, with spin $\frac12$. From Theorem~\ref{thm:nolatticesymmetry}, we conclude:

\begin{theorem}\label{thm:Z2xZ2emp}
    Suppose a 2+1d system has an anyonic non-invertible subsystem symmetry described by the electromagnetic duality of the second copy in two copies of the $\mathbb Z_N$ toric code, where $N$ is not a perfect square. Then either (i) the 2+1d system spontaneously breaks the anyonic non-invertible subsystem symmetry, or (ii) if the symmetry is not broken, the system must be gapless.
\end{theorem}

The condition is sharp. For $N=n^2$, the product of any Lagrangian subgroup of the first copy with the duality-invariant Lagrangian subgroup $\{(Q_e',Q_m')\in(n\mathbb Z_N)^2\}$ of the second copy is a $g$-invariant Lagrangian subgroup of ${\cal C}$, and hence gives a symmetric gapped boundary with trivial $\Cb$; for $N=4$, the invariant subgroup of the second copy is $\{(0,0),(0,2),(2,0),(2,2)\}$. Thus, under the assumptions of Section~\ref{sec:dynwolatticesymmetry}, this symmetry forbids symmetric gapped phases if and only if $N$ is not a perfect square.

\subsection{Example: anyon permutation symmetry in $U(1)_{12}\times U(1)_{-12}=(\mathbb{Z}_{12})_{12}$}
\label{sec:example-Z12}

Consider ${\cal C}$ given by the double of $U(1)_{12}$.
The anyons are labeled by $(Q_1,Q_2)\in\mathbb{Z}_{12}\times\mathbb{Z}_{12}$, with spin
\begin{equation}
    h(Q_1,Q_2)=\frac{Q_1^2-Q_2^2}{24}\quad\text{mod }1~.
\end{equation}
The anyon permutation symmetry is
\begin{equation}
g    (Q_1,Q_2)= (5Q_1,Q_2)~.
\end{equation}
Since $5^2=1$ mod $24$, this permutation preserves the spins and has order 2.

We can also present the anyons using $(\mathbb{Z}_{12})_{12}$ twisted gauge theory, which is related to $U(1)_{12}\times U(1)_{-12}$ by a change of variables:
\begin{equation}
    \frac{12}{4\pi}ada-\frac{12}{4\pi}bdb=\frac{12}{4\pi}\tilde a d\tilde a-\frac{12}{2\pi}\tilde a d\tilde b,\quad \tilde a=a+b,\;\tilde b=b~.
\end{equation}
Thus the anyons $e^{iQ_e\int \tilde a+iQ_m\int \tilde b}$ with electric and magnetic charges $(Q_e,Q_m)$ correspond to
\begin{equation}
    Q_1=Q_e,\quad Q_2=Q_e+Q_m\Rightarrow Q_e=Q_1,\quad Q_m=-Q_1+Q_2
\end{equation}
The anyon permutation symmetry in this presentation is
\begin{equation}
    g(Q_e,Q_m)=(5Q_e,Q_m-4Q_e)~.
\end{equation}

The set ${\cal R}_g$ is
\begin{equation}
    {\cal R}_g=\{(Q_1,Q_2):\frac{Q_1^2}{12}-\frac{Q_2^2}{12}=\frac{5Q_1^2}{12}-\frac{Q_2^2}{12}\text{ mod }1\}=\{(0,Q_2),(3,Q_2),(6,Q_2),(9,Q_2)\}~.
\end{equation}
where $4Q_1^2=0$ mod $12$ gives $Q_1=0,3,6,9$.
The anyon $x=(4,0)$ braids trivially with every anyon in ${\cal R}_g$, so by Lemma~\ref{lem:abelian-criterion} $x\times 1$ would have to belong to every symmetric Lagrangian algebra. But $x$ has spin $2/3$ mod $1$ and is not a boson, so no such Lagrangian algebra exists.  As we explain at the end of Section~\ref{sec:example-Z8m4}, this example factorizes as $(\mathbb Z_{12})_{12}=(\mathbb Z_3)_0\times(\mathbb Z_4)_4$, with $g$ acting as an electromagnetic duality on the $\mathbb Z_3$ toric code, and $x$ is the obstructing anyon of that toric code. Thus we conclude:

\begin{theorem}\label{thm:Z12}
    Suppose a 2+1d system has an anyonic non-invertible subsystem symmetry described by the anyon permutation symmetry $g:(Q_1,Q_2)\mapsto (5Q_1,Q_2)$ in $(\mathbb{Z}_{12})_{12}=U(1)_{12}\times U(1)_{-12}$. Then either (i) the 2+1d system spontaneously breaks the anyonic non-invertible subsystem symmetry, or (ii) if the symmetry is not broken, the system must be gapless.
\end{theorem}

The theorem applies to all anyonic non-invertible subsystem symmetries with various global relations obtained by condensing suitable Abelian anyons in the symmetry TFT. For example, the symmetry TFT can be $U(1)_{12}\times U(1)_{-12}$ with the anyon $(Q_1,Q_2)=(3,3)$ condensed, which is invariant under the permutation $g(3,3)= (15,3)=(3,3)\in\mathbb{Z}_{12}\times\mathbb{Z}_{12}$. We construct a lattice model with this symmetry, and test the theorem numerically, in Section~\ref{sec:U1_12example}.

\subsection{Example: $U(1)_{2(4m+2)}\times U(1)_{-2(4m+2)}=(\mathbb{Z}_{8m+4})_{8m+4}$}
\label{sec:example-Z8m4}

The last example can be generalized to ${\cal C}=U(1)_{2(4m+2)}\times U(1)_{-2(4m+2)}$.
The anyons are labeled by $(Q_1,Q_2)\in \mathbb{Z}_{8m+4}\times \mathbb{Z}_{8m+4}$, and the spin is
\begin{equation}
    h(Q_1,Q_2)=\frac{Q_1^2-Q_2^2}{16m+8}\quad \text{mod }1~.
\end{equation}
The anyon permutation symmetry is
\begin{equation}
    g(Q_1,Q_2)=\left((4m+1)Q_1,Q_2\right)~,
\end{equation}
which preserves the spins since $(4m+1)^2=16m^2+8m+1=m(16m+8)+1$, and hence also has order 2.

The set ${\cal R}_g$ is
\begin{equation}
    {\cal R}_g=\{(Q_1,Q_2): \frac{Q_1^2}{8m+4}=\frac{(4m+1)Q_1^2}{8m+4}\text{ mod }1\}~.
\end{equation}
In other words, the anyons in the set ${\cal R}_g$ satisfy $4m Q_1^2=0$ mod $(8m+4)$.
Since $(8m+4)=4(2m+1)$, we can decompose
\begin{equation}
    Q_1=4r+(2m+1)s,\quad r\in\mathbb{Z}_{2m+1},s\in\mathbb{Z}_4~.
\end{equation}
The equation $4mQ_1^2=0$ mod $(8m+4)$ becomes
\begin{equation}
    4m \left(4r+(2m+1)s\right)^2=0\text{ mod }(8m+4)~.
\end{equation}
On the left hand side, the mixed term $rs$ has coefficient which is an integer multiple of $8m+4$, and moreover
\begin{equation}
    4m(2m+1)^2=2m(8m^2+8m+2)=2m^2(8m+4)+2m(4m+2)=(2m^2+m)(8m+4)
\end{equation}
is also an integer multiple of $(8m+4)$. Thus the equation $4mQ_1^2=0$ mod $(8m+4)$ is equivalent to
\begin{equation}
    64mr^2=0\text{ mod }(8m+4)\Rightarrow
    16mr^2=0\text{ mod }(2m+1)\Rightarrow r^2=0\text{ mod }(2m+1)~,
\end{equation}
where in the last equality we used $\gcd(16m,2m+1)=\gcd(16m-8(2m+1),2m+1)=1$.

Let $d$ be given by \eqref{eq:d-of-N} with $N=2m+1$, so that $r^2=0$ mod $(2m+1)$ if and only if $d$ divides $r$. Thus the set ${\cal R}_g$ is
\begin{equation}
    {\cal R}_g=\{(4r+(2m+1)s,Q_2):\ d\,|\,r\}~,
\end{equation}
which for square-free $2m+1$ reduces to $\{(0,Q_2),(2m+1,Q_2),(4m+2,Q_2),(6m+3,Q_2)\}$. The anyon
\begin{equation}\label{eq:x-Z8m4}
    x=\Big(\frac{4(2m+1)}{d},0\Big)~,\qquad h(x)=\frac{2(2m+1)}{d^2}\quad\text{mod }1~,
\end{equation}
braids with $(4r+(2m+1)s,Q_2)$ by the phase $e^{2\pi i(4r+(2m+1)s)/d}=1$, so it braids trivially with all anyons in ${\cal R}_g$. Since $(2m+1)/d^2$ is the inverse of the product of the primes that appear in $2m+1$ with an odd power, and these primes are odd, the spin of $x$ is nontrivial if and only if $2m+1$ is not a perfect square. For square-free $2m+1$, $x=(4,0)$ with spin $2/(2m+1)$. For $m=0$, $x$ is trivial. We conclude:
\begin{theorem}
    Suppose a 2+1d system has an anyonic non-invertible subsystem symmetry described by the anyon permutation symmetry $g:(Q_1,Q_2)\mapsto ((4m+1)Q_1,Q_2)$ in $(\mathbb{Z}_{8m+4})_{8m+4}=U(1)_{8m+4}\times U(1)_{-8m-4}$. Moreover, suppose that $2m+1$ is not a perfect square.
    Then either (i) the 2+1d system spontaneously breaks the anyonic non-invertible subsystem symmetry, or (ii) if the symmetry is not broken, the system must be gapless.
\end{theorem}

The theorem applies to all anyonic non-invertible subsystem symmetries with various global relations obtained by condensing suitable Abelian anyons in the symmetry TFT. For example, the symmetry TFT can be $U(1)_{8m+4}\times U(1)_{-8m-4}$ with the anyon $(Q_1,Q_2)=(2m+1,2m+1)$ condensed, which is invariant under the permutation $g(2m+1,2m+1)= ((4m+1)(2m+1),2m+1)=(2m+1,2m+1)\in\mathbb{Z}_{8m+4}\times\mathbb{Z}_{8m+4}$.

\paragraph{Interpretation as factorized theory.} The examples of this and the previous subsections are instances of the factorized class ${\cal C}={\cal C}_1\otimes{\cal C}_2$ of Example~1 in Section~\ref{sec:1-fol-symtft}, with an electromagnetic duality acting on one factor. Since $8m+4=4(2m+1)$ with $2m+1$ odd, the anyons of ${\cal C}$ split into two mutually transparent subtheories,
\begin{equation}\label{eq:Z8m4-factorization}
{\cal C}={\cal C}_{\rm odd}\otimes{\cal C}_4~,\qquad {\cal C}_{\rm odd}=\{(4a,4b)\}~,\qquad {\cal C}_4=\{((2m+1)a,(2m+1)b)\}~.
\end{equation}
The factor ${\cal C}_{\rm odd}$ is a $\mathbb Z_{2m+1}$ toric code, with bosons $e=(4,4)$ and $m=(4,-4)$ that braid with phase $e^{2\pi i\cdot 8/(2m+1)}$, a primitive $(2m+1)$-th root of unity. The factor ${\cal C}_4$ has $\mathbb Z_4\times\mathbb Z_4$ fusion rules. Since $4m+1\equiv1$ mod $4$ and $4m+1\equiv-1$ mod $2m+1$, the permutation $g$ acts trivially on ${\cal C}_4$, and on ${\cal C}_{\rm odd}$ it acts as $e\mapsto\bar m$, $m\mapsto\bar e$, i.e., $(Q_e,Q_m)\mapsto(-Q_m,-Q_e)$: the electromagnetic duality composed with charge conjugation. The condensed anyon $(2m+1,2m+1)$ lies in ${\cal C}_4$, so the subsystem symmetry comes from ${\cal C}_4$ and the permutation from ${\cal C}_{\rm odd}$, and they do not interact. The obstruction is the analogue of Theorem~\ref{thm:Z2xZ2emp} for $N=2m+1$, with ${\cal C}_4$ in the role of the spectator copy, and the argument there carries over: here ${\cal R}_g\cap{\cal C}_{\rm odd}=\{(Q_e,Q_m):(Q_e+Q_m)^2=0\text{ mod }2m+1\}$, and the obstructing anyon \eqref{eq:x-Z8m4} is $(Q_e,Q_m)=(t,t)$ with $2t=(2m+1)/d$ mod $2m+1$, which generates the same subgroup as $((2m+1)/d,(2m+1)/d)$ and is the analogue of the anyon $x$ there. This also explains the condition on $2m+1$, and the condition is sharp in the same sense: if $2m+1=k^2$ is a perfect square, the subgroup generated by $e^k$ and $m^k$ in ${\cal C}_{\rm odd}$, times any Lagrangian subgroup of ${\cal C}_4$ (e.g.\ the diagonal $\{((2m+1)a,(2m+1)a)\}$), is a $g$-invariant Lagrangian subgroup of ${\cal C}$, so symmetric gapped phases exist. For $m=1$, this is the factorization $(\mathbb Z_{12})_{12}=(\mathbb Z_3)_0\times(\mathbb Z_4)_4$ of the previous subsection, with $g$ acting on the $\mathbb Z_3$ toric code. The lattice model of Section~\ref{sec:U1_12example} is built on this factorization.

\subsection{Example: SWAP permutation in $\mathbb{Z}_2\times\mathbb{Z}_2$ toric code allows symmetric gapped boundaries}
\label{sec:example-swap}

Consider $\mathbb{Z}_2\times\mathbb{Z}_2$ toric code with SWAP symmetry that exchanges the two copies. The anyons are labeled by electric and magnetic charges $(Q_e,Q_m),(Q_e',Q_m')$.
The SWAP action is
\begin{equation}
    g(Q_e,Q_m,Q_e',Q_m')=(Q_e',Q_m',Q_e,Q_m)~.
\end{equation}
Denote the pure electric and magnetic charges by $e,e',m,m'$. We condense ${\cal A}=\{1,mm'\}$, which is invariant under the SWAP, so the SWAP survives the condensation for any number of foliations.
The set ${\cal R}_g$ is given by the entire set of anyons: writing an anyon as $a=(u,v)$ with $u,v$ in the two copies, $M_{a,a}=1$ because all spins are $0$ or $1/2$, and $M_{a,g(a)}=M_{u,v}M_{v,u}=M_{u,v}^2=1$. So the strategy of Section~\ref{sec:dynwolatticesymmetry} cannot produce an obstruction, consistent with the symmetric gapped boundary with trivial $\Cb=1$:
\begin{equation}
    {\cal L}=1+e+e'+ee'~.
\end{equation}
This Lagrangian subgroup is manifestly invariant under the SWAP symmetry. More generally, for the SWAP of ${\cal C}_0\otimes{\cal C}_0$, the boundary ${\cal L}_0\otimes{\cal L}_0$ of Example~2 in Section~\ref{sec:1-fol-symtft} is SWAP-symmetric, so no obstructing $x$ exists for any ${\cal C}_0$.

\subsection{Example: an order-four permutation of two toric codes}
\label{sec:example-TC2-order4}

Let ${\cal C}$ be two copies of the toric code, with the permutation $g$ of \eqref{eq:g-order4} and ${\cal A}=\{1,m\}$. Since $m$ is invariant, $g$ survives the condensation for any number of foliations (Section~\ref{sec:symtft}). Of the six Lagrangian subgroups of ${\cal C}$, $g$ exchanges $\langle m,m'\rangle\leftrightarrow\langle m,e'\rangle$ and permutes the other four cyclically,
\begin{equation}\label{eq:g-order4-lagrangians}
\langle e,m'\rangle\to\langle e,e'\rangle\to\langle ee',mm'\rangle\to\langle me',em'\rangle\to\langle e,m'\rangle~,
\end{equation}
so no simple gapped boundary of ${\cal C}$ is $g$-invariant. The following proposition shows that this persists for all the gapped boundaries relevant for Theorem~\ref{thm:nolatticesymmetry}.

\begin{proposition}\label{prop:order4}
For any anyon theory $\Cb$, there is no $g$-invariant Lagrangian algebra of ${\cal C}\times\Cb\times\overline{\Cb}$. Therefore, a system with the corresponding anyonic non-invertible subsystem symmetry either spontaneously breaks it or is gapless.
\end{proposition}

\begin{proof}
Suppose ${\cal L}$ is a $g$-invariant Lagrangian algebra of ${\cal C}\times\Cb\times\overline{\Cb}$, and let ${\cal A}_1={\cal L}\cap{\cal C}$. By Lemma~\ref{lem:abelian-criterion}, ${\cal A}_1$ is a $g$-invariant subgroup of mutually local bosons, and $g(a)a^{-1}\in{\cal A}_1$ for every $a\in{\cal A}_1^\perp$. No such ${\cal A}_1$ exists:
\begin{itemize}
\item A subgroup of order $4$ of mutually local bosons is one of the six Lagrangian subgroups, and none of these is $g$-invariant by \eqref{eq:g-order4-lagrangians}.
\item A $g$-invariant subgroup of order $2$ is generated by a nontrivial boson fixed by $g$, so it is $\{1,m\}$. Then, ${\cal A}_1^\perp$ is generated by $m,e',m'$, and $g(e')e'^{-1}=mm'e'\notin{\cal A}_1$. Equivalently, on ${\cal A}_1^\perp/{\cal A}_1$, which is a single toric code generated by $e',m'$, $g$ acts as the electromagnetic duality $e'\mapsto mm'\equiv m'$, $m'\mapsto e'$.
\item For ${\cal A}_1=\{1\}$, ${\cal A}_1^\perp={\cal C}$, and the condition would require $g$ to act trivially on ${\cal C}$.
\end{itemize}
Hence no such ${\cal L}$ exists, and the second statement follows from Theorem~\ref{thm:nolatticesymmetry}.
\end{proof}

The proof shows that the obstruction is inherited from the electromagnetic duality: after condensing $m$ inside ${\cal C}$, the permutation $g$ reduces to the electromagnetic duality of the remaining toric code, which has no symmetric Lagrangian algebra: the toric code has no nontrivial boson that is invariant under the duality, so ${\cal A}_1$ in Lemma~\ref{lem:abelian-criterion} would be trivial, and the lemma would then require the duality to act trivially. The symmetry itself, however, is not a Kramers-Wannier duality: on the boundary it has order four up to projectors and translations, as we show in Section~\ref{sec:order4-chain}. Unlike the electromagnetic duality, $g$ preserves the condensed boson, so no half-translation is needed for two foliations.

\section{Dynamical Consequences of Crystalline Anyonic Non-Invertible Subsystem Symmetries}
\label{sec:dynwithlatticesymmetry}

In this section, we study the dynamical implications of anyonic non-invertible subsystem symmetries that act on the underlying spatial lattice by a lattice isometry. We mostly consider lattice rotations and reflections, and we follow the strategy of Section~\ref{sec:dynwolatticesymmetry}.

The difference from the internal case is that the anyon permutation alone does not have to leave the Lagrangian algebra \eqref{eqn:symmetricL} of a junction invariant. The isometry maps the anyons $a_i^e,b_i^e,c_i^e$ at the edge $e$ to anyons at the image of $e$, so it is only the configuration of all the $\{{\cal L}^e\}$ that has to be invariant under {\it the combination of the anyon permutation and the lattice isometry}. The results are as follows. If no symmetry element maps a leaf to itself, a symmetric gapped boundary always exists (Proposition~\ref{prop:free}). An element that maps a leaf to itself constrains the junction of that leaf. For an internal element, the constraint is the one of Section~\ref{sec:dynwolatticesymmetry}. A lattice isometry that maps a leaf to itself also moves the boundary anyon theories on the two sides of the leaf (Table~\ref{tab:leaf-fixing}): for trivial boundary theories the constraint is again the invariance of the junction, and for a $180^\circ$ rotation and Abelian boundary theories it is given by Lemma~\ref{lem:rotation}. Section~\ref{sec:crystalline-example} applies these statements to the crystalline extensions of the order-four permutation.

\begin{figure}[t]
    \centering
    \includegraphics[width=0.9\linewidth]{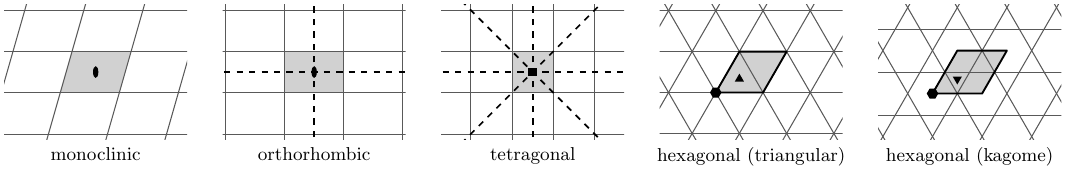}
    \caption{The two-dimensional lattices considered in this section. The shaded region is a primitive unit cell; for the two hexagonal lattices it is a rhombus with a $60^\circ$ angle, outlined in black. Filled symbols mark rotation centers: $2$-fold (lens), $4$-fold (square), $3$-fold (triangle), and $6$-fold (hexagon). Dashed lines are reflection axes.}
    \label{fig:lattices}
\end{figure}

\begin{figure}[t]
    \centering
    \includegraphics[width=0.8\linewidth]{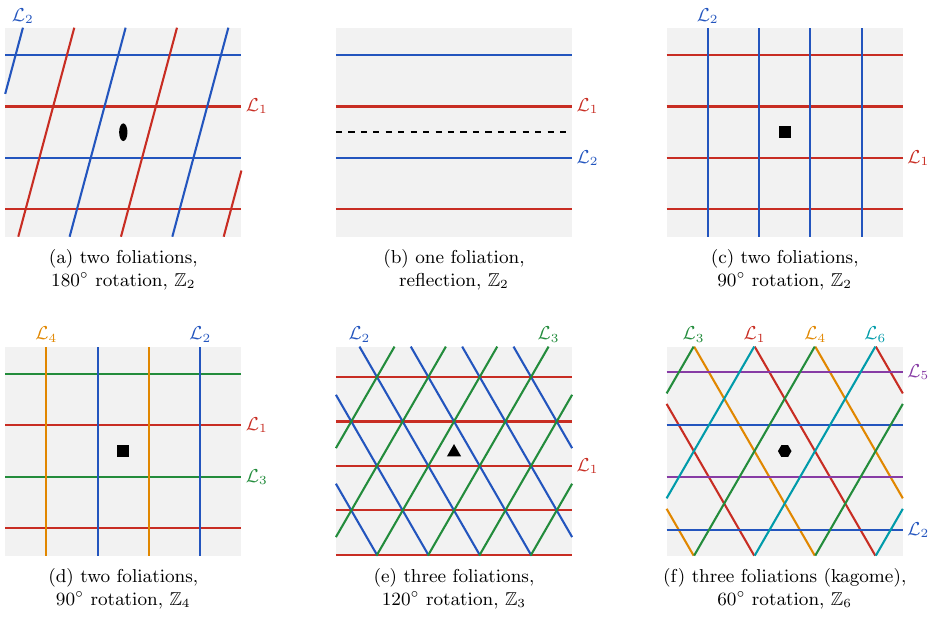}
    \caption{Symmetric gapped boundaries for fully crystalline anyonic non-invertible subsystem symmetries, viewed from the bulk. Each line is the intersection of a leaf with the boundary. Lines of the same color carry the same Lagrangian algebra $\mathcal L_i$ on their junction, and each $\mathcal L_i$ is labeled once per panel. All the patterns have trivial $\Cb$. The map $g_h$ of the anyons, defined in Section~\ref{sec:fulllatticesymmetry}, acts as $\mathcal L_i\mapsto\mathcal L_{i+1}$ (indices mod the orbit length). In each panel, the rotation about the marked point, or in (b) the reflection about the dashed line, composed with the permutation leaves the pattern invariant. (a) Two foliations with $180^\circ$ rotation: $\mathcal L_1,\mathcal L_2$ alternate in each foliation (shown on a monoclinic lattice; the same pattern applies to orthorhombic and tetragonal lattices). (b) One foliation with a reflection parallel to the leaves. (c) Tetragonal, $90^\circ$ rotation with a $\mathbb Z_2$ permutation. (d) Tetragonal, $90^\circ$ rotation with a $\mathbb Z_4$ permutation. (e) Hexagonal (triangular), $120^\circ$ rotation about the center of a triangle. (f) Hexagonal (kagome), $60^\circ$ rotation about the center of a hexagon; within each foliation $\mathcal L_i$ and $\mathcal L_{i+3}$ alternate.}
    \label{fig:crystalline-boundaries}
\end{figure}

The analysis thus depends on the lattice and on its isometries. We consider monoclinic, orthorhombic, tetragonal, hexagonal triangular, and hexagonal kagome lattices, shown in Fig.~\ref{fig:lattices}. The leaves of the foliations meet the 2+1d boundary along the lattice lines, and the gapped boundary is specified by a Lagrangian algebra on each such line. The symmetric gapped boundaries found below are illustrated in Fig.~\ref{fig:crystalline-boundaries}.

\subsection{Crystalline symmetries acting freely on the leaves admit symmetric gapped phases}
\label{sec:fulllatticesymmetry}

Let us begin with symmetries where each nontrivial symmetry transformation acts on the lattice by a lattice isometry.
We will call such symmetries ``fully crystalline''.
We will show that fully crystalline anyonic non-invertible subsystem symmetries always admit a symmetric gapped phase, provided the lattice isometries act freely on the leaves.

\begin{figure}[t]
    \centering
    \includegraphics[width=0.9\linewidth]{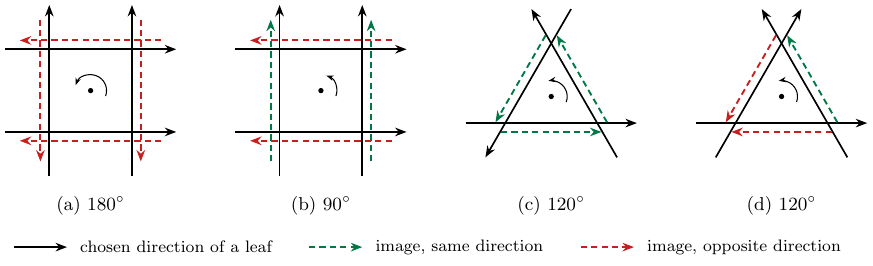}
    \caption{Action of lattice rotations on the directions of the leaves. A solid arrow is a leaf with its chosen direction, which together with the $z$ direction orients the layer on that leaf. A dashed arrow is the image, under the rotation about the dot, of the direction of the leaf that is mapped to this leaf. Where it agrees with the chosen direction (green), the rotation preserves the orientation of the layer. Where it is opposite (red), the rotation reverses the layer, and it has to be combined with $\rho$. (a) The $180^\circ$ rotation reverses every layer. (b) The $90^\circ$ rotation reverses the layers of one of the two foliations. No choice of directions avoids the reversal in (a) and (b): the $180^\circ$ rotation maps every direction to its opposite, and it is the square of the $90^\circ$ rotation. (c) Three foliations with directions related by the $120^\circ$ rotation: no layer is reversed. (d) With one direction reversed relative to (c), the $120^\circ$ rotation reverses the layers of two of the three foliations.}
    \label{fig:layer-orientation}
\end{figure}

\paragraph{Action of the isometries on the layers.} A lattice isometry acts on the boundary plane, and we extend it to the bulk of the symmetry TFT trivially along the $z$ direction. It maps the layer on a leaf $\ell$ to the layer on the image leaf, and it may or may not preserve the orientation of the layer, which is given by a direction along the leaf together with the $z$ direction. Fix a direction along the leaves of each foliation. Then (Fig.~\ref{fig:layer-orientation}):
\begin{itemize}
\item A reflection about a line parallel to the leaves, and a translation, preserve the orientation of every layer. For example, for leaves along $y$, the reflection $x\to-x$ maps the $yz$ layer at $x$ to the one at $-x$ and does not act on the coordinates $(y,z)$ of the layer.
\item A reflection about a line perpendicular to the leaves and a $180^\circ$ rotation reverse the orientation of every layer. For example, for leaves along $y$, the reflection $y\to-y$ maps every $yz$ layer to itself and reverses its coordinate $y$, and the $180^\circ$ rotation about the $z$ axis also acts on a $yz$ layer as $y\to-y$.
\item The $90^\circ$ rotation of the square lattice maps the leaves along $x$ to the leaves along $y$, and the leaves along $y$ to the leaves along $x$ with the opposite direction. It therefore reverses the layers of one of the two foliations, whatever directions are chosen, and its square reverses all of them.
\item For three foliations, the answer depends on the relative directions of the three foliations. If they are related by the $120^\circ$ rotation, so that the three normals add up to zero, the $120^\circ$ rotation preserves the orientation of every layer, and the $60^\circ$ rotation reverses every layer. If the direction of one foliation is reversed relative to this choice, the $120^\circ$ rotation reverses the layers of two of the three foliations, and the $60^\circ$ rotation those of one. The two choices define different stacks unless ${\cal C}$ is equivalent to its mirror image. We use the first one, for which the $120^\circ$ rotation needs no further assumption.
\end{itemize}
An isometry that reverses a layer maps ${\cal C}$ to its mirror image $\overline{\cal C}$. It can be a symmetry only if it is combined with a braided equivalence $\rho:{\cal C}\to\overline{\cal C}$, i.e., a map of the anyons that preserves the fusion and complex conjugates the spins and the braiding. Note that $\rho$ is neither time reversal nor a spatial reflection. The latter two always relate ${\cal C}$ to $\overline{\cal C}$, whereas $\rho$ is a map between the anyons of the same theory, and it exists only when ${\cal C}$ is braided equivalent to $\overline{\cal C}$. This is an assumption on ${\cal C}$ in addition to Input~1 of Section~\ref{sec:anyonsymmetry}, and $\rho$ is part of the data of the symmetry. The existence of a gapped boundary does not guarantee it.\footnote{For instance, the twisted $\mathbb Z_3$ gauge theory has a gapped boundary, but its anyons have the spins $1$, $e^{2\pi i/9}$, $e^{8\pi i/9}$, $e^{14\pi i/9}$, a set that is not invariant under complex conjugation, so this theory is not equivalent to its mirror image.} For the toric code, $\rho$ can be taken to act trivially on the labels $1,e,m,f$. For $U(1)_k\times U(1)_{-k}$, one can take $\rho:(Q_1,Q_2)\mapsto(Q_2,Q_1)$, which is not trivial on the labels: the permutation $g$ of Section~\ref{sec:example-Z12} has order two, while $g\rho:(Q_1,Q_2)\mapsto(5Q_2,Q_1)$ has order four on the anyons. On the four Lagrangian subgroups of $(\mathbb Z_{12})_{12}$, however, $g$ and $g\rho$ act in the same way, since $\rho$ leaves each of them invariant.

Let $G$ denote the symmetry group, where each $h\in G$ acts on the lattice by an isometry. We denote by $g_h$ the corresponding map of the anyons from the layer on a leaf $\ell$ to the layer on $h\cdot\ell$: it is the anyon permutation of $h$, composed with $\rho$ if $h$ reverses the orientation of that layer. It depends on $\ell$ only through this, and we leave the dependence implicit. We assume that these maps compose as $g_{h'h}=g_{h'}g_h$, so that $G$ acts on the anyons of the stack. Each of them maps Lagrangian algebras of ${\cal C}$ to Lagrangian algebras of ${\cal C}$.

We first take the boundary anyon theory $\Cb$ to be trivial. A gapped boundary is then specified by a Lagrangian algebra ${\cal L}_\ell$ of ${\cal C}$ on the junction of each leaf $\ell$, and it is symmetric if ${\cal L}_{h\cdot \ell}=g_h({\cal L}_\ell)$ for all $h\in G$ and all leaves $\ell$. Note that ${\cal L}_\ell$ is the junction of the physical boundary, which encodes the phase of the 2+1d system, and not the reference boundary ${\cal L}_0$ of Section~\ref{sec:anyonsymmetry}. The anyons of ${\cal A}$ are not condensed on the reference boundary, where their lines generate the subsystem symmetry. On the physical boundary they may be condensed: if $a\in{\cal A}$ is in ${\cal L}_\ell$, the subsystem symmetry generated by the line of $a$ is unbroken on the leaf $\ell$, as in the paramagnetic phase of the Ising model, where $m$ is condensed on the physical boundary (Appendix~\ref{app:ising}).
\begin{proposition}\label{prop:free}
If $G$ acts freely on the leaves, i.e., no $h\neq 1$ maps a leaf to itself, then the symmetry TFT admits a symmetric gapped boundary with trivial $\Cb$. Consequently, the anyonic non-invertible subsystem symmetry admits a symmetric gapped phase.
\end{proposition}
\begin{proof}
Choose a leaf $\ell_O$ in each $G$-orbit $O$ of leaves, and a Lagrangian algebra ${\cal L}_O$ of ${\cal C}$ for its junction, which exists by Input~1 of Section~\ref{sec:anyonsymmetry}. For a leaf $\ell=h\cdot\ell_O$ in the orbit, set ${\cal L}_\ell=g_h({\cal L}_O)$. Since the action is free, $h$ is uniquely determined by $\ell$, so this is well defined. For any $h'\in G$, the leaf $h'\cdot\ell=h'h\cdot\ell_O$ carries $g_{h'h}({\cal L}_O)=g_{h'}({\cal L}_\ell)$, so the configuration is symmetric. Choosing the same ${\cal L}_O$ for orbits related by a lattice translation gives a configuration that is invariant under a sublattice of translations.
\end{proof}
\paragraph{Symmetry elements that map a leaf to itself.} Conversely, suppose a nontrivial $h\in G$ maps some leaf $\ell$ to itself. Then the junction of $\ell$ must be invariant under $h$. With trivial $\Cb$, the condition is $g_h({\cal L}_\ell)={\cal L}_\ell$ for a Lagrangian algebra of ${\cal C}$, whatever the isometry. With nontrivial $\Cb$, the junction also involves the boundary theories on the two sides of $\ell$, i.e., the factors $\Cb$ and $\overline{\Cb}$. By the standing assumption, $h$ does not permute the boundary anyons, but a lattice isometry moves them. Without translations along $\ell$, there are four kinds of elements, listed in Table~\ref{tab:leaf-fixing}. A reflection reverses the orientation of the boundary plane, so it maps the boundary theory on a strip to its mirror image on the image strip, and a symmetric boundary requires the two to agree. An internal symmetry leaves the boundary anyons in place: its condition is the one studied in Section~\ref{sec:dynwolatticesymmetry}, and Theorem~\ref{thm:nolatticesymmetry} and Lemma~\ref{lem:abelian-criterion} apply to it for every $\Cb$. In the other three rows, the condition is not of the internal type, and Lemma~\ref{lem:abelian-criterion} does not apply. For the $180^\circ$ rotation and Abelian $\Cb$, Lemma~\ref{lem:rotation} below takes its place. For the two reflections, we only have the statement for trivial $\Cb$.

\begin{table}[t]
\centering
\small
\renewcommand{\arraystretch}{1.2}
\setlength{\tabcolsep}{4pt}
\begin{tabular}{@{}p{0.22\linewidth}ccp{0.24\linewidth}p{0.24\linewidth}@{}}
\toprule
Element $h$ that maps $\ell$ to itself & \begin{tabular}[c]{@{}c@{}}Reverses the\\layer on $\ell$\end{tabular} & \begin{tabular}[c]{@{}c@{}}Exchanges the\\sides of $\ell$\end{tabular} & Action on the boundary theories & Condition for nontrivial $\Cb$ \\
\midrule
Internal symmetry & No & No & None & Theorem~\ref{thm:nolatticesymmetry}, Lemma~\ref{lem:abelian-criterion} \\
Reflection about a line perpendicular to $\ell$ & Yes & No & Each side is mapped to its mirror image & Not analyzed \\
Reflection about $\ell$ & No & Yes & The two sides are exchanged and mirrored & Not analyzed \\
$180^\circ$ rotation about a point of $\ell$ & Yes & Yes & The two sides are exchanged & Lemma~\ref{lem:rotation}, for Abelian $\Cb$ \\
\bottomrule
\end{tabular}
\caption{The symmetry elements that map a leaf $\ell$ to itself. With trivial $\Cb$, the condition on the junction is $g_h({\cal L}_\ell)={\cal L}_\ell$ in all four rows. The last column gives what is known for nontrivial $\Cb$.}
\label{tab:leaf-fixing}
\end{table}

When no Lagrangian algebra satisfies the condition, the symmetry forbids symmetric gapped phases: it is either spontaneously broken or the system is gapless.

\begin{lemma}\label{lem:rotation}
Let ${\cal C}$ and $\Cb$ be Abelian. Suppose that $h$ maps the leaf $\ell$ to itself by a $180^\circ$ rotation about a point of $\ell$, and that it acts on the anyons of ${\cal C}$ by $g_h$, which includes $\rho$ since the rotation reverses the layer. Let the Lagrangian subgroup ${\cal L}$ of the junction of $\ell$ be invariant under $h$, let ${\cal A}_1$ be the set of anyons $a$ of ${\cal C}$ such that $a\boxtimes 1$ is in ${\cal L}$, and let ${\cal A}_1^\perp$ be the set of anyons of ${\cal C}$ that braid trivially with all anyons in ${\cal A}_1$. Then:
\begin{enumerate}
\item ${\cal A}_1$ is a group of bosons with trivial mutual braiding, and $g_h({\cal A}_1)={\cal A}_1$.
\item An anyon $a$ of ${\cal C}$ appears in ${\cal L}$ if and only if $a\in{\cal A}_1^\perp$.
\item $M_{a,g_h(a)}=1$ for every $a\in{\cal A}_1^\perp$.
\end{enumerate}
\end{lemma}
\begin{proof}
The rotation preserves the orientation of the boundary plane and maps the strip on one side of $\ell$ to the strip on the other side. Hence both strips carry the same theory $\Cb$, and, by the standing assumption, $h$ maps an anyon $b$ on one side to the same anyon $b$ on the other side. On the junction, it therefore maps $a\boxtimes b\boxtimes\overline c$ to $g_h(a)\boxtimes c\boxtimes\overline{b}$. If ${\cal L}$ is invariant, both are in ${\cal L}$, so their mutual braiding is trivial,
\begin{equation}
1=M_{a,g_h(a)}\,M_{b,c}\,M_{c,b}^{-1}=M_{a,g_h(a)}~.
\end{equation}
This is statement 3. Statements 1 and 2 hold for every Lagrangian subgroup of a product, as in Lemma~\ref{lem:abelian-criterion}, and ${\cal A}_1$ is invariant because ${\cal L}$ is.
\end{proof}

In contrast to Lemma~\ref{lem:abelian-criterion}, where $M_{a,a}=M_{a,g(a)}$, the exchange of the two sides gives $M_{a,g_h(a)}=1$. The lemma does not cover a non-Abelian $\Cb$. It also does not cover a reflection about $\ell$: the two strips are then mirror images of each other, the boundary anyons contribute $M_{b,c}^2$ to the braiding above, and no condition on ${\cal C}$ alone follows. The same is true for a reflection about a line perpendicular to $\ell$, which maps the boundary anyons on each side to those of the mirror image on the same side. For these cases we only have the statement for trivial $\Cb$.

Lemma~\ref{lem:rotation} is stated for the $180^\circ$ rotation because this is the only rotation that can map a leaf to itself. Rotations by other angles constrain a leaf through their powers:
\begin{corollary}[Rotations of higher order]\label{cor:rotations}
Let ${\cal C}$ and $\Cb$ be Abelian, let $h$ act on the lattice by a rotation of order $n$ about a point $p$, and let $\ell$ be a leaf.
\begin{enumerate}
\item If $p$ is not on $\ell$, or if $n$ is odd, the only powers of $h$ that map $\ell$ to itself are the internal ones, $h^{jn}$. They constrain the junction of $\ell$ through Lemma~\ref{lem:abelian-criterion}.
\item If $p$ is on $\ell$ and $n$ is even, then $h^{n/2}$ maps $\ell$ to itself by the $180^\circ$ rotation about $p$, and Lemma~\ref{lem:rotation} applies to it: $g_{h^{n/2}}({\cal A}_1)={\cal A}_1$, and $M_{a,g_{h^{n/2}}(a)}=1$ for every $a\in{\cal A}_1^\perp$. The other powers of $h$ that map $\ell$ to itself are $h^{n/2}$ times internal ones.
\end{enumerate}
In both cases, the junctions of the other leaves in the orbit of $\ell$ are the images of the junction of $\ell$ under the powers of $h$, and, if the points where leaves cross carry no data of their own, $h$ imposes no further condition.
\end{corollary}
\begin{proof}
A rotation of the plane by an angle $\theta$ maps a line to itself only if $\theta$ is a multiple of $180^\circ$, and for an odd multiple only if its center is on the line. Hence $h^j$ maps $\ell$ to itself in two cases. Either $j$ is a multiple of $n$, and then $h^j$ acts trivially on the lattice, i.e., it is internal. Or $n$ is even, $p$ is on $\ell$ and $j$ is an odd multiple of $n/2$, and then $h^j$ is $h^{n/2}$ times an internal element. As in the proof of Proposition~\ref{prop:free}, a configuration of junctions is invariant under $h$ if and only if the junction of one leaf in each orbit is invariant under the powers of $h$ that map this leaf to itself, and the junctions of the other leaves of the orbit are its images.
\end{proof}
For the lattices of Fig.~\ref{fig:lattices}, the $90^\circ$ rotation about a vertex of the square lattice constrains the two leaves through the vertex by its square, and the $60^\circ$ rotation about a vertex of the triangular lattice constrains the three leaves through the vertex by its cube. A $120^\circ$ rotation gives no condition beyond the internal one of $h^3$, wherever its center is, and neither does any rotation about a point that lies on no leaf, as in Table~\ref{tab:crystalline-lattices}.

\paragraph{Role of the orientation reversal.} Whether a symmetric gapped phase exists does not depend on the reversal of the layers as such: the reversal enters only through $\rho$ in the map $g_h$. If the isometries act freely on the leaves, Proposition~\ref{prop:free} holds whichever layers are reversed. On a leaf that is mapped to itself, the condition with trivial $\Cb$ is $g_h({\cal L}_\ell)={\cal L}_\ell$ in all rows of Table~\ref{tab:leaf-fixing}, and the difference between Lemma~\ref{lem:abelian-criterion} and Lemma~\ref{lem:rotation} comes from the exchange of the two sides of the leaf: in the proof of Lemma~\ref{lem:rotation}, the reversal only replaces $g$ by $g_h$. The reversal thus matters in two ways. The symmetry can be defined only if ${\cal C}\simeq\overline{\cal C}$, and the map that has to preserve the junction is $g_h$, which complex conjugates the spins, and not the anyon permutation alone. When $\rho$ is trivial on the labels, as for the toric code, the second point has no effect, and the conditions in Section~\ref{sec:crystalline-example} are those of the permutation $g$.

Proposition~\ref{prop:free} and the converse statement above say that the lattice isometries constrain the phase only through the leaves that they map to themselves. It would be interesting to compare this with the crystalline equivalence principle \cite{Thorngren:2016hdm}, which relates phases with spatial symmetries to phases with internal symmetries, and with its recent generalization to topological field theories with categorical symmetries \cite{Stockall:2025cep}. These results do not apply directly here, since the subsystem symmetry is tied to the foliation and the isometries act on a discrete set of leaves.

All the symmetric gapped boundaries listed below are instances of Proposition~\ref{prop:free}; see Table~\ref{tab:crystalline-lattices} and Fig.~\ref{fig:crystalline-boundaries}. The proposition also covers cases not listed separately, such as a single foliation with the $180^\circ$ rotation about a point midway between two adjacent leaves, which admits the same alternating pattern as Fig.~\ref{fig:crystalline-boundaries}(b).

\paragraph{Examples for each of the two-dimensional lattices.} Table~\ref{tab:crystalline-lattices} lists the cases for the lattices of Fig.~\ref{fig:lattices}: monoclinic (the unit cell is a generic parallelogram), orthorhombic (the conventional unit cell is a rectangle: the primitive rectangular lattice, and the centered rectangular lattice, whose primitive unit cell is a rhombus; both have point group $\mathbb Z_2\times\mathbb Z_2$, generated by two perpendicular reflections), tetragonal (the unit cell is a square, with point group $\mathbb D_4$), and the hexagonal triangular and kagome lattices (point group $\mathbb D_6$). For the centered rectangular lattice, we take the leaves along the edges of the rhombus, and the rotation is about the center of the rhombus. In every row, the symmetry is generated by one element $h$, the Lagrangian algebras ${\cal L}_1,{\cal L}_2,\ldots$ form an orbit of its action $g_h$ on the anyons, whose length is the order of $g_h$ (or a divisor of it, in which case some of the ${\cal L}_i$ coincide), and the isometries act freely on the leaves, so that the pattern is a symmetric gapped boundary with trivial $\Cb$ by Proposition~\ref{prop:free}. The rows with the $180^\circ$, $90^\circ$ and $60^\circ$ rotations assume ${\cal C}\simeq\overline{\cal C}$, and $g_h$ then includes $\rho$ on the layers that the rotation reverses; the reflection parallel to the leaves needs no such assumption, and neither does the $120^\circ$ rotation, since we orient the three foliations symmetrically. For other choices of foliation and isometry, some leaf is mapped to itself, and the question reduces to the condition on that leaf (Table~\ref{tab:leaf-fixing}); when it cannot be met, the symmetry is spontaneously broken or the system is gapless.

\begin{table}[t]
\centering
\small
\renewcommand{\arraystretch}{1.2}
\setlength{\tabcolsep}{4pt}
\begin{tabular}{@{}p{0.2\linewidth}cp{0.24\linewidth}cp{0.33\linewidth}c@{}}
\toprule
Lattice & Fol. & Isometry & Order & Pattern of junctions & Fig.~\ref{fig:crystalline-boundaries} \\
\midrule
Monoclinic, orthorhombic, tetragonal & 2 & $180^\circ$ rotation about the center of the unit cell & 2 & ${\cal L}_1,{\cal L}_2$ alternate on the even and odd leaves of each foliation & (a) \\
Orthorhombic, tetragonal & 1 & Reflection about the line through the center of the unit cell parallel to the leaves & 2 & ${\cal L}_1,{\cal L}_2$ alternate on the even and odd leaves & (b) \\
Tetragonal & 2 & $90^\circ$ rotation about the center of the unit cell & 2 & ${\cal L}_1$ on the horizontal leaves, ${\cal L}_2$ on the vertical leaves & (c) \\
Tetragonal & 2 & $90^\circ$ rotation about the center of the unit cell & 4 & ${\cal L}_1,{\cal L}_3$ alternate on the horizontal leaves and ${\cal L}_2,{\cal L}_4$ on the vertical leaves, with the relative offset fixed by the rotation center & (d) \\
Hexagonal (triangular, kagome) & 3 & $120^\circ$ rotation about the center of a triangle & 3 & One ${\cal L}_i$ per foliation & (e) \\
Hexagonal (kagome) & 3 & $60^\circ$ rotation about the center of a hexagon & 6 & ${\cal L}_i,{\cal L}_{i+3}$ alternate along the $i$-th foliation, $i=1,2,3$ & (f) \\
\bottomrule
\end{tabular}
\caption{Fully crystalline anyonic non-invertible subsystem symmetries that admit a symmetric gapped phase, with trivial $\Cb$, by Proposition~\ref{prop:free}. The columns give the lattice, the number of foliations, the lattice isometry, the order of the map $g_h$ of the anyons that is combined with it (the anyon permutation, composed with $\rho$ on the layers that the isometry reverses), the pattern of Lagrangian algebras on the junctions, and the panel of Fig.~\ref{fig:crystalline-boundaries} that shows it.}
\label{tab:crystalline-lattices}
\end{table}

\paragraph{Combining the permutation with translations.} Input~5 of Section~\ref{sec:anyonsymmetry} excludes lattice translations. If it is relaxed, so that the symmetry is generated by $h=gT_{\bf a}$ for a lattice translation $T_{\bf a}$ by a vector ${\bf a}$ that is not parallel to any of the foliations, then no nonzero power of $h$ maps a leaf to itself. By Proposition~\ref{prop:free}, a symmetric gapped boundary then exists for any order of $g$, any number of foliations, and any of the lattices above: the Lagrangian algebras along each orbit of leaves are $g^k({\cal L}_O)$, $k\in\mathbb Z$, which repeat with period equal to the orbit length of ${\cal L}_O$. 
From the discussion of symmetric gapped boundaries of symmetry TFT, when a symmetric gapped phase exists, the translation symmetry in 2+1d is broken in the symmetric gapped phases for Fig.~\ref{fig:crystalline-boundaries} (a), (b), (d), and (f).
As noted in Section~\ref{sec:anyonsymmetry}, translations combined with internal symmetries can also carry Lieb-Schultz-Mattis-type anomalies \cite{Oishi:2026lsm,Oishi:2026typeiv}, which this boundary analysis does not capture.

\subsection{General crystalline anyonic non-invertible subsystem symmetries}

Consider the general situation of crystalline anyonic non-invertible subsystem symmetries where part of the symmetry leaves the lattice invariant and acts as an internal symmetry. For example, powers of lattice rotations or inversions can give the fermion parity internal symmetry; see e.g. \cite{Cheng:2018aaz}. For such symmetry, the internal part of the symmetry forms a subcategory that includes the identity. The entire symmetry is an extension of this internal symmetry.
As discussed in Section~\ref{sec:fulllatticesymmetry}, isometries that act freely on the leaves do not provide an obstruction to a symmetric gapped phase. Thus we can focus on the internal part of the symmetry---this is what is discussed in Section~\ref{sec:dynwolatticesymmetry}---together with any other elements that map a leaf to itself (Proposition~\ref{prop:free} and Table~\ref{tab:leaf-fixing}). Which elements map a leaf to itself depends on the lattice isometry and on the number of foliations. Section~\ref{sec:crystalline-example} gives an example in which this decides whether a symmetric gapped phase exists, and whether it preserves the lattice translations.

\subsection{Example: crystalline extensions of the order-four permutation of two toric codes}
\label{sec:crystalline-example}

Consider again two copies of the toric code with the order-four permutation $g$ of \eqref{eq:g-order4} and ${\cal A}=\{1,m\}$ (Section~\ref{sec:example-TC2-order4}). We take either one foliation, with leaves at $x\in\mathbb Z$, or two foliations on the square lattice, with vertical leaves at $x\in\mathbb Z$ and horizontal leaves at $y\in\mathbb Z$. We combine $g$ with lattice isometries in several ways, and in each case we ask whether the resulting symmetry is anomalous, i.e., whether it forbids symmetric gapped phases. The rotations below reverse the orientation of some of the layers, and we take the equivalence $\rho$ of Section~\ref{sec:fulllatticesymmetry} to act trivially on the anyon labels of the toric codes, so that $g_h=g$ for $h=gR$. We also assume that the crossings of vertical and horizontal leaves on the boundary carry no junction data beyond the Lagrangian algebras of the two leaves. Additional data at the crossings or at rotation centers could give rise to protected corner modes, as in higher-order topological phases protected by non-invertible and subsystem symmetries \cite{ParayilMana:2025hot}; we do not consider this here.

\begin{figure}[t]
\centering
\includegraphics[width=\linewidth]{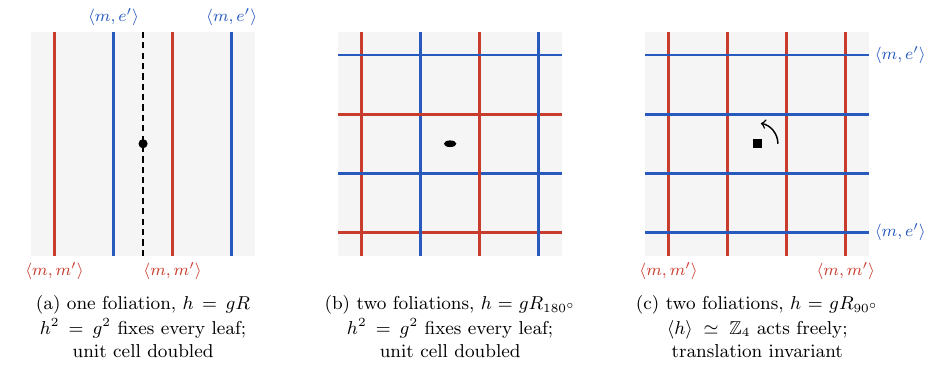}
\caption{Symmetric gapped boundaries for crystalline extensions of the order-four permutation $g$ of two toric codes, viewed from the bulk. Each line is the intersection of a leaf with the boundary and is labeled by the Lagrangian subgroup of its junction. The subgroups $\langle m,m'\rangle$ (red) and $\langle m,e'\rangle$ (blue) are exchanged by $g$ and fixed by $g^2$. (a)~One foliation with $h=gR$, where $R$ is the reflection about the dashed line (or the $180^\circ$ rotation about the dot). (b)~Two foliations with $h=gR_{180^\circ}$ about a plaquette center. In (a) and (b), $h^2=g^2$ fixes every leaf, and the pattern doubles the unit cell. (c)~Two foliations with $h=gR_{90^\circ}$ about a plaquette center (square). The rotation exchanges the two foliations, and the pattern is invariant under all translations.}
\label{fig:order4-crystalline}
\end{figure}

The outcome is decided by which symmetry elements map a leaf to itself. We use the two Lagrangian subgroups $\langle m,m'\rangle$ and $\langle m,e'\rangle$ of ${\cal C}$ on the junctions of the physical boundary. Both contain the anyon $m$ of ${\cal A}$. This is allowed, because they are not the reference boundary (Section~\ref{sec:fulllatticesymmetry}): it means that the subsystem symmetry generated by the lines of $m$ is unbroken. Within this example it is also the only choice. By \eqref{eq:g-order4-lagrangians}, they are the only Lagrangian subgroups of ${\cal C}$ that are invariant under $g^2$, which acts as $e\mapsto me'em'$, $e'\mapsto me'$, $m'\mapsto mm'$. This invariance is required on every leaf that $h^2$ maps to itself, and on every leaf of a translation-invariant configuration for $h=gR_{90^\circ}$. The other four Lagrangian subgroups form a single orbit of length four. For $h=gR_{90^\circ}$ about a plaquette center, they give the pattern of Fig.~\ref{fig:crystalline-boundaries}(d), which is symmetric but has period two in each direction. The two subgroups are exchanged by $g$. The cases are summarized in Table~\ref{tab:order4-crystalline} and Fig.~\ref{fig:order4-crystalline}.

\begin{table}[t]
\centering
\small
\renewcommand{\arraystretch}{1.2}
\setlength{\tabcolsep}{5pt}
\begin{tabular}{@{}llccc@{}}
\toprule
Foliations & Symmetry & \begin{tabular}[c]{@{}c@{}}Elements that map\\some leaf to itself\end{tabular} & \begin{tabular}[c]{@{}c@{}}Symmetric\\gapped phase?\end{tabular} & \begin{tabular}[c]{@{}c@{}}Translation\\invariant?\end{tabular} \\
\midrule
1 or 2 & $g$ internal & $g$ & No & --- \\
1 & $h=gR$, $R:x\mapsto 1-x$ & $h^2=g^2$ & Yes & No \\
2 & $h=gR_{180^\circ}$ about a vertex & $h$ & No$^*$ & --- \\
2 & $h=gR_{180^\circ}$ about a plaquette center & $h^2=g^2$ & Yes & No \\
2 & $h=gR_{90^\circ}$ about a plaquette center & none & Yes & Yes \\
2 & $h=gR_{90^\circ}$ about a vertex & $h^2=g^2R_{180^\circ}$ & Yes & Yes \\
\bottomrule
\end{tabular}
\caption{Crystalline extensions of the order-four permutation $g$ of two toric codes with ${\cal A}=\{1,m\}$ (Section~\ref{sec:crystalline-example}). The third column lists the elements that map some leaf to itself; on such a leaf, the Lagrangian algebra must be invariant under the anyon part of that element. $^*$In this case the element exchanges the two sides of the leaf, and the statement is established for Abelian $\Cb$ (Lemma~\ref{lem:rotation}). The last column refers to symmetric gapped boundaries with trivial $\Cb$, and ``No'' means that no such boundary is invariant under the translation by one leaf; the patterns of Fig.~\ref{fig:order4-crystalline}(a) and (b) have period two. Only the $90^\circ$ rotation, which exchanges the two foliations, allows a translation-invariant symmetric gapped phase.}
\label{tab:order4-crystalline}
\end{table}

\paragraph{Internal symmetry: anomalous.} Let $g$ act as an internal symmetry, for one or two foliations. The symmetry group may also contain lattice isometries that act trivially on the anyons, as in the group $\mathbb Z_4\times\mathbb Z_2$ generated by $g$ and by a reflection. Since $g$ maps every leaf to itself and preserves its two sides, each ${\cal L}_\ell$ must be invariant under $g$. By Proposition~\ref{prop:order4} this is impossible, and the symmetry forbids symmetric gapped phases.

\paragraph{Crystalline symmetry that maps every leaf to a parallel leaf: not anomalous, doubled unit cell.} Let the symmetry group be $\mathbb Z_4$, generated by $h=gR$, where the isometry $R$ maps every leaf to a different leaf of the same foliation. For one foliation, $R$ is the reflection $x\mapsto 1-x$, or the $180^\circ$ rotation about a point midway between the leaves $x=0$ and $x=1$. For two foliations, $R$ is the $180^\circ$ rotation about a plaquette center. No leaf is fixed by $h$, but $h^2=g^2$ is internal and maps every leaf to itself, so the action on the leaves is not free and Proposition~\ref{prop:free} does not apply directly. Instead, we need ${\cal L}_{R(\ell)}=g({\cal L}_\ell)$ together with the internal condition $g^2({\cal L}_\ell)={\cal L}_\ell$ on every leaf. Both are satisfied by putting $\langle m,m'\rangle$ on the even leaves and $\langle m,e'\rangle$ on the odd leaves of each foliation, with trivial $\Cb$ (Fig.~\ref{fig:order4-crystalline}(a) and (b)). This is a symmetric gapped boundary. Its unit cell is doubled in the direction transverse to the leaves. For one foliation, these are the physical boundaries of the gapped vacua $\mathsf D_g v_1$ and $v_1$ of the lattice chain of Section~\ref{sec:order4-chain} (Table~\ref{tab:order4-vacua}), where $\mathsf D_g$ denotes the non-invertible symmetry operator of that chain. The corresponding phase alternates between the two vacua from leaf to leaf, and $h$ exchanges them.

\paragraph{Crystalline symmetry that maps a leaf to itself: anomalous for Abelian $\Cb$.} For two foliations, let $h=gR_{180^\circ}$ with the rotation about a vertex. Then $h$ maps the two leaves through the vertex to themselves, and it exchanges the two sides of each of them. With trivial $\Cb$, each of these leaves must carry a $g$-invariant Lagrangian subgroup of ${\cal C}$, which does not exist by \eqref{eq:g-order4-lagrangians}. The same conclusion holds for every Abelian $\Cb$, by Lemma~\ref{lem:rotation}. For $a=e^{\alpha}m^{\beta}e'^{\gamma}m'^{\delta}$, the permutation \eqref{eq:g-order4} gives
\begin{equation}
M_{a,g(a)}=(-1)^{(\alpha+1)(\gamma+\delta)}~.
\end{equation}
The group ${\cal A}_1$ of the lemma is a $g$-invariant group of bosons with trivial mutual braiding. It cannot have four elements, since it would then be a $g$-invariant Lagrangian subgroup of ${\cal C}$, so it is $\{1\}$ or $\{1,m\}$, because $m$ is the only nontrivial anyon that $g$ leaves invariant. In both cases $e'$ is in ${\cal A}_1^\perp$, while $M_{e',g(e')}=M_{e',mm'}=-1$, in contradiction with statement 3. Hence the symmetry forbids symmetric gapped phases with Abelian $\Cb$. For non-Abelian $\Cb$ we have only a partial statement. Since $h^2=g^2$ is internal, Lemma~\ref{lem:abelian-criterion} applies to it and gives $g^2(a)a^{-1}\in{\cal A}_1$ for all $a\in{\cal A}_1^\perp$, which requires ${\cal A}_1=\{1,m\}$: the anyon $m$ must be condensed at the junction. The question is then whether the electromagnetic duality $e'\leftrightarrow m'$ of the remaining toric code can be compensated by the exchange of the two sides, and we have not analyzed it.

\paragraph{Crystalline symmetry that exchanges the two foliations: not anomalous, translation invariant.} For two foliations, let $h=gR_{90^\circ}$ with the rotation about a plaquette center. The rotation about $(\tfrac12,\tfrac12)$ maps the vertical leaf at $x=n$ to the horizontal leaf at $y=n$, and the horizontal leaf at $y=n$ to the vertical leaf at $x=1-n$. Hence no nontrivial power of $h$ fixes a leaf, $\langle h\rangle\simeq\mathbb Z_4$ acts freely on the leaves, and a symmetric gapped boundary exists by Proposition~\ref{prop:free}. Moreover, since $g$ exchanges $\langle m,m'\rangle$ and $\langle m,e'\rangle$, we can choose
\begin{equation}\label{eq:order4-C4-boundary}
{\cal L}_\ell=\langle m,m'\rangle~~\text{for every vertical leaf } \ell~,\qquad {\cal L}_\ell=\langle m,e'\rangle~~\text{for every horizontal leaf } \ell~,
\end{equation}
with trivial $\Cb$. Indeed, $h$ maps vertical leaves to horizontal ones, and $g(\langle m,m'\rangle)=\langle m,e'\rangle$, and it maps horizontal leaves to vertical ones, and $g(\langle m,e'\rangle)=\langle m,m'\rangle$. This boundary is invariant under all lattice translations (Fig.~\ref{fig:order4-crystalline}(c)). If the rotation is about a vertex instead, $h^2=g^2R_{180^\circ}$ maps the two leaves through the vertex to themselves, so their Lagrangian subgroups must be $g^2$-invariant. Both subgroups in \eqref{eq:order4-C4-boundary} are, so the same translation-invariant configuration is again symmetric. For Abelian $\Cb$, the condition on these two leaves is that of Corollary~\ref{cor:rotations} for $h^2$: $g^2({\cal A}_1)={\cal A}_1$ and $M_{a,g^2(a)}=1$ for $a\in{\cal A}_1^\perp$.

\paragraph{One foliation versus two foliations.} With a single foliation and no translations, the lattice isometries permute the leaves by a group of order at most two, generated by a map $x\mapsto c-x$. So if $h$ acts on the anyons by $g$, then $h^2$ acts by $g^2$ and maps every leaf to itself: some power of the permutation always acts within the leaves. Moreover, suppose that the configuration is also invariant under the translation $x\mapsto x+1$, i.e., ${\cal L}_x={\cal L}$ for all $x$. Then $h$ requires ${\cal L}=g({\cal L})$, so a translation-invariant symmetric boundary with trivial $\Cb$ would need a $g$-invariant Lagrangian subgroup of ${\cal C}$, which does not exist by \eqref{eq:g-order4-lagrangians}.\footnote{With a nontrivial $\Cb$, the isometry $x\mapsto c-x$ also exchanges $\Cb$ and $\overline{\Cb}$ in the junction. If the isometry is the $180^\circ$ rotation and $\Cb$ is Abelian, Lemma~\ref{lem:rotation} excludes such a boundary by the argument given above for the rotation about a vertex. We have not analyzed the reflection, nor non-Abelian $\Cb$.} Hence, for one foliation, no symmetric gapped boundary with trivial $\Cb$ is invariant under the translation by one leaf, and if the lattice translations are also symmetries of the system, the corresponding symmetric phase breaks them spontaneously. The alternating pattern of Fig.~\ref{fig:order4-crystalline}(a) has period two, which is the smallest possible. The conditions ${\cal L}_{c-x}=g({\cal L}_x)$ and $g^2({\cal L}_x)={\cal L}_x$ do not force this period: they allow any assignment of $\langle m,m'\rangle$ and $\langle m,e'\rangle$ to the leaves on one side of the reflection axis. The same is true for $h=gR_{180^\circ}$ with two foliations, since $h$ then maps vertical leaves to vertical leaves. By contrast, the boundary \eqref{eq:order4-C4-boundary} preserves all translations: the $90^\circ$ rotation maps the leaves of one foliation to the leaves of the other, so the two Lagrangian subgroups exchanged by $g$ can sit on different foliations. Table~\ref{tab:order4-crystalline} summarizes these cases.

Physically, in the phase described by \eqref{eq:order4-C4-boundary}, each vertical chain is in the gapped vacuum with physical boundary $\langle m,m'\rangle$, and each horizontal chain is in the vacuum with physical boundary $\langle m,e'\rangle$. These are the two kinds of gapped vacua found numerically in Section~\ref{sec:order4-chain}, which are exchanged by the non-invertible symmetry operator $\mathsf D_g$ of the chain. In terms of the symmetries, with the reference boundary ${\cal L}_0=\langle e,m'\rangle$ of Section~\ref{sec:order4-chain}: the phase is invariant under $h$ and under the lattice translations, and the subsystem symmetry generated by the lines of $m$ is unbroken, since $m$ is condensed on every junction. On the leaves with $\langle m,m'\rangle$, the anyon $m'$ is condensed on both the reference and the physical boundary, so the invertible symmetry generated by the line of $e'$ is spontaneously broken there, with $|{\cal L}_0\cap\langle m,m'\rangle|=2$ ground states per leaf, while the leaves with $\langle m,e'\rangle$ have a unique ground state. Since the gauged diagonal symmetry is unbroken, the gauge field is deconfined, and the phase has in addition $\mathbb Z_2$ topological order (Section~\ref{sec:order4-crystalline-lattice}). A lattice realization with exact translation invariance also needs the chain vacua to be mapped to themselves by $\mathsf D_g^2$, up to translation, because $h^2=g^2R_{180^\circ}$. In Section~\ref{sec:order4-chain}, this holds in the gapped region with $u>0$, where we found no lattice doubling, but not in the gapped region with $u<0$, where $\mathsf D_g^2$ maps the vacuum $v_1$ to a distinct vacuum. Section~\ref{sec:order4-crystalline-lattice} gives a lattice model with this symmetry. Its translation-invariant symmetric phase is \eqref{eq:order4-C4-boundary} with the two foliations exchanged.

\section{Lattice Models with Anyonic Non-Invertible Subsystem Symmetries}
\label{sec:lattice}

We will construct a family of lattice models that exhibit anyonic non-invertible subsystem symmetries. The models are obtained using a coupled-wire construction as follows:
\begin{itemize}
    \item[1.] We begin with a 1+1d lattice model whose non-invertible symmetry is described by a 2+1d anyon theory enriched with an anyon permutation 0-form symmetry. For example, the 1+1d lattice model can be the anyon chain (modified to have tensor product Hilbert space).

    \item[2. ] We stack the 1+1d model to obtain a 2+1d model, and gauge the diagonal symmetry generated by the product, over all the chains, of the symmetry line of an anyon in ${\cal A}$. This is a 0-form symmetry of the 2+1d stack. In the 3+1d symmetry TFT, it corresponds to gauging the diagonal 1-form symmetry of the stack of anyon theories (Section~\ref{sec:symtft}).

\end{itemize}

The resulting model has a non-invertible subsystem symmetry. The dynamical constraints from the non-invertible subsystem symmetry then constrain the phases of the lattice models.

In the following, we illustrate the construction with two symmetries. The first is the order-four permutation symmetry of Section~\ref{sec:example-TC2-order4}. We construct a chain that carries it and test its dynamics numerically, finding a gapless regime in which the symmetry is unbroken and gapped phases in which it is spontaneously broken; we then gauge the stack of chains and show that the electric term of the gauge field is not symmetric (Section~\ref{sec:order4-chain}). From the same chains we build a 2+1d model with the crystalline symmetry of Section~\ref{sec:crystalline-example} (Section~\ref{sec:order4-crystalline-lattice}). The second is the permutation in $(\mathbb Z_{12})_{12}$ of Section~\ref{sec:example-Z12}, for which the invertible symmetry of the chain is anomalous and cannot act on-site (Section~\ref{sec:U1_12example}). There the Hilbert space and the symmetry operators factorize into a $\mathbb Z_3$ clock chain and a $\mathbb Z_4$ clock chain, which the Hamiltonian can couple, and we also test the ground-state degeneracies predicted by the symmetry TFT. The plaquette Ising model, which arises from the same construction with the Kramers-Wannier duality, is discussed in Appendix~\ref{sec:plaquette-ising}.

\subsection{Example: a chain with an order-four non-invertible symmetry}
\label{sec:order4-chain}

The Kramers-Wannier duality of the Ising chain (Appendix~\ref{app:ising}) comes from the electromagnetic duality of the toric code, which does not preserve any nontrivial boson. Here we construct a 1+1d lattice model whose non-invertible symmetry comes instead from the order-four permutation $g$ of two toric codes in \eqref{eq:g-order4}, which preserves the boson $m$. Its subsystem version is discussed at the end of this subsection.

\paragraph{Setup.} Consider a periodic chain with two qubits per site, acted on by Pauli operators $\sigma^{x,z}_i$ and $\tau^{x,z}_i$, and let $T$ translate both by one site. As the reference boundary of the symmetry TFT ${\cal C}=\text{TC}\times\text{TC}'$, we take the Lagrangian subgroup ${\cal L}_0=\langle e,m'\rangle$. On this boundary, $m$ and $e'$ act as symmetry lines. This is what the subsystem version below requires, because $m$ is the anyon that is condensed in the stack. The local operators
\begin{equation}
M_i=\sigma^x_i~,\qquad E_i=\sigma^z_i\sigma^z_{i+1}~,\qquad E'_i=\tau^x_i~,\qquad M'_i=\tau^z_i\tau^z_{i+1}
\end{equation}
carry the anyon labels $m$, $e$, $e'$, $m'$, respectively, and they generate all local operators that commute with the symmetry lines $\eta_m=\prod_i\sigma^x_i$ and $\eta_{e'}=\prod_i\tau^x_i$. We write
\begin{equation}
O \mapsto O' \qquad \Longleftrightarrow \qquad \mathsf D_g\, O = O'\, \mathsf D_g~,
\end{equation}
for the action of the non-invertible symmetry operator $\mathsf D_g$; this is not conjugation by an invertible operator. The action of $\mathsf D_g$ is
\begin{equation}\label{eq:order4-rules-M}
\begin{aligned}
&M_i \mapsto -M_{i} E_{i-1} E_{i}~,\qquad &&E_i \mapsto E_{i} E'_{i+1}~,\\
&E'_i \mapsto -M_{i} E_{i-1} E_{i} M'_{i}~,\qquad &&M'_i \mapsto E'_{i+1}~.
\end{aligned}
\end{equation}
The extra factors $E_{i-1}E_{i}$ in the image of $M_i$ carry trivial anyon label, so $m$ is still fixed, and the Kramers-Wannier part of the action is oriented as $\tau^x_i\mapsto\tau^z_i\tau^z_{i+1}\mapsto\tau^x_{i+1}$. Applying \eqref{eq:order4-rules-M} four times maps $M_i,E_i,E'_i,M'_i$ to $M_{i+1},E_{i+1},E'_{i+1},M'_{i+1}$. Summing over the orbits of $M_i$, $E'_i$ and $E_i$ (the orbit of $M'_i$ coincides with that of $E'_i$) gives the most general Hamiltonian of this type,
\ie\label{eq:order4-H-M}
H = -\sum_i \Big\{ & u\Big[M_{i} - M_{i} E_{i-1} E_{i} + M_{i} E'_{i} E'_{i+1} - M_{i+1} E_{i} E_{i+1} M'_{i} M'_{i+1}\Big] \\
 & + v\Big[E'_{i} + M'_{i} + M_{i} E'_{i} - M_{i} E_{i-1} E_{i} M'_{i}\Big] \\
 & + w\Big[E_{i} + E_{i} E'_{i+1} + M_{i} E_{i} E'_{i} M'_{i} + E_{i} M'_{i}\Big] \Big\}~,
\fe
where in the $w$ orbit a sum over $i$ has been reindexed, and $u,v,w$ are independent real couplings. All monomials are Hermitian, and $H$ commutes with $\mathsf D_g$, $\eta_m$ and $\eta_{e'}$.

The choice of the reference boundary within its orbit under $g$ does not matter. By \eqref{eq:g-order4-lagrangians}, the orbit of ${\cal L}_0$ is $\langle e,m'\rangle\to\langle e,e'\rangle\to\langle ee',mm'\rangle\to\langle me',em'\rangle$, and since $\mathsf D_g$ is a symmetry, a $\mathsf D_g$-symmetric Hamiltonian is described equally well with any of these four reference boundaries. The other two Lagrangian subgroups, $\langle m,m'\rangle$ and $\langle m,e'\rangle$, form a second orbit. On them $m$ is condensed, so its line acts trivially, and they cannot be used for a subsystem symmetry generated by the lines of $m$. We therefore do not consider them as reference boundaries. They appear below as the physical boundaries of the gapped vacua.

\paragraph{Fusion rules.} The relations $\mathsf D_g O=O'\mathsf D_g$ determine $\mathsf D_g$ only up to multiplication by the symmetry line $\eta_m$. We take $\mathsf D_g$ to be the simple solution, which commutes with $\eta_m$ and has equal weight in its two eigenspaces. With the usual unnormalized Kramers-Wannier convention and a suitable overall phase,
\ie\label{eq:order4-fusion}
\mathsf D_g^\dagger \mathsf D_g=1+\eta_m\eta_{e'}~,\qquad \mathsf D_g \mathsf D_g^\dagger=1+\eta_{e'}~,\qquad \mathsf D_g^4=(1+\eta_m)(1+\eta_{e'})\,T~.
\fe
The projectors have a simple interpretation: $\mathsf D_g\mathsf D_g^\dagger$ and $\mathsf D_g^\dagger\mathsf D_g$ contain the symmetry lines of the anyons that condense on $g({\cal L}_0)$ and on $g^{-1}({\cal L}_0)$, respectively, but not on ${\cal L}_0$ (cf.\ Section~\ref{sec:fusion}). Here $g({\cal L}_0)=\langle e,e'\rangle$ contributes $e'$, while $g^{-1}({\cal L}_0)=\langle me',em'\rangle$ contributes $me'$. In contrast to the Kramers-Wannier duality, for which $\mathsf D^2$ is already proportional to a translation, here only $\mathsf D_g^4$ is, and $\mathsf D_g\mathsf D_g^\dagger\neq\mathsf D_g^\dagger\mathsf D_g$.

\paragraph{Dynamical consequence.} By \eqref{eq:g-order4-lagrangians}, none of the six simple gapped boundaries of ${\cal C}$ is $g$-invariant. Hence, for any $u,v,w$, and for any further deformation that commutes with $\mathsf D_g$, the chain \eqref{eq:order4-H-M} is either gapless or spontaneously breaks $\mathsf D_g$.

\begin{figure}[t]
\centering
\includegraphics[width=\linewidth]{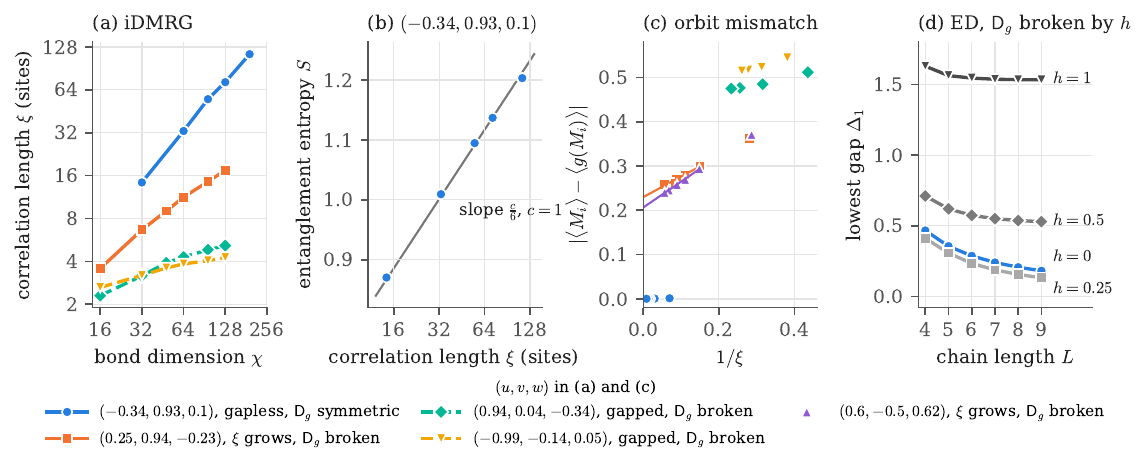}
\caption{Numerical tests of the order-four chain \eqref{eq:order4-H-M}. (a) iDMRG correlation length $\xi$ versus bond dimension $\chi$ at representative couplings $(u,v,w)$. Solid lines: $\xi$ keeps growing with $\chi$, at a point where the state is $\mathsf D_g$-symmetric and at a point where $\mathsf D_g$ is broken; the point $(0.6,-0.5,0.62)$, shown only in (c), behaves as the latter. Dashed lines: $\xi$ grows slowly and the entanglement entropy converges (gapped, $\mathsf D_g$ broken). (b) Entanglement entropy versus correlation length at the symmetric point, for $\chi=32, 64, 96, 128, 192$. The line has the slope $\frac c6$ with $c=1$; only its offset is fitted. (c) Orbit mismatch $|\langle M_i\rangle-\langle g(M_i)\rangle|$ versus $1/\xi$ for the same bond dimensions as in (a). It vanishes at the symmetric point and is of order one at the gapped points. At the two points with a growing correlation length where $\mathsf D_g$ is broken, the lines are linear fits for $\chi\ge32$, which extrapolate to $0.23$ and $0.21$ as $\xi\to\infty$. (d) Lowest gap $\Delta_1$ from exact diagonalization at the symmetric point with the $\mathsf D_g$-breaking perturbation $-h\sum_i(M_i+E'_i)$. For $h=0$ the gap decreases as $1/L$; for $h\geq0.5$ the ground state is unique, with a gap that does not depend on $L$.}
\label{fig:order4-dynamics}
\end{figure}

\paragraph{Numerical checks.} We tested this prediction using exact diagonalization on periodic chains of up to $L=10$ sites (20 qubits), resolved by the eigenvalues of the two symmetry lines, and infinite DMRG (iDMRG) with a four-site unit cell and bond dimension $\chi\leq192$ at representative points of the coupling sphere $u^2+v^2+w^2=1$. Here a site carries both qubits $\sigma_i,\tau_i$. We found no symmetric gapped phase. Apart from one region that we could not resolve, described below, every point we examined is of one of the two kinds allowed by the symmetry: it is gapless with $\mathsf D_g$ unbroken, or $\mathsf D_g$ is spontaneously broken.
\begin{itemize}
\item \emph{Gapless with $\mathsf D_g$ unbroken.} At $(u,v,w)=(-0.34,0.93,0.10)$, the iDMRG state is symmetric: the expectation values along each orbit of \eqref{eq:order4-rules-M} are equal, $\langle g^k(M_i)\rangle=0.030$ and $\langle g^k(E'_i)\rangle=0.421$ for all $k$, to within $0.001$ at $\chi=192$. The correlation length grows without bound, from $\xi=14$ sites at $\chi=32$ to $\xi=114$ sites at $\chi=192$, and the entanglement entropy follows $S=\frac c6\ln\xi+\text{const}$ (Fig.~\ref{fig:order4-dynamics}(a),(b)). A least-squares fit over the bond dimensions $\chi=32, 64, 96, 128, 192$ gives $c=0.97$, and the estimates from successive bond dimensions are $c=1.00, 0.99, 0.92, 0.88$. Their scatter is of the size of the residual dependence on the number of iDMRG sweeps: continuing the sweeps until $\xi$ and $S$ no longer change, which we did for $\chi\le96$, shifts $S$ by up to $0.005$ and gives $c=1.02, 0.96$. This is consistent with a critical state of central charge $c=1$, at an accuracy of about $0.1$. On rings, the ground state is unique, in the sector $(\eta_m,\eta_{e'})=(+,+)$, and the gaps close as $1/L$: for $L=6,8,10$, the lowest states with $\eta_m=-1$ have $L(E-E_0)=1.72,1.65,1.61$, and the lowest state in the sector $(+,-)$ has $L(E-E_0)=3.11,3.07,3.05$. The ratio of the two, $1.81,1.86,1.89$, increases towards a value close to $2$. This is the ratio for two decoupled critical Ising chains, where the two spin fields have scaling dimension $\frac18$ and their product has $\frac14$. It is the decoupling point of the Ashkin-Teller critical line, which has $c=1$ and along which this ratio varies continuously. This behavior is not confined to one point. On the cut $(u,v,w)=(\cos\theta,\sin\theta,0)$ we find the same symmetric state, with a correlation length that doubles from $\chi=32$ to $\chi=64$, for $109^\circ\le\theta\le112^\circ$, and at $\theta=110^\circ$ also for all the values $-0.1\le w\le0.2$ that we tried. At $\theta=110^\circ$, $w=0$, we followed it to $\chi=192$, where $\xi=52$ sites, and the same fit gives $c=1.04$; at $\theta=110^\circ$, $w=0.05$, it gives $c=0.98$ for $\chi\le128$.\footnote{On the cut $w=0$, the Hamiltonian \eqref{eq:order4-H-M} has an additional symmetry: the products of $\sigma^x_i$ over the even and over the odd sites are conserved separately. In the gapless window it is spontaneously broken to $\eta_m$, with $\langle E_i\rangle=\pm0.61$, and on rings of length $L=2$ mod $4$ the ground state is exactly twofold degenerate. For this reason we quote a point with $w\neq0$, where neither occurs.} We have not identified the critical theory beyond these observations.
\item \emph{Gapped with $\mathsf D_g$ spontaneously broken, $u<0$.} At $(u,v,w)=(-0.99,-0.14,0.05)$, the correlation length changes little, from $\xi=3.2$ sites at $\chi=32$ to $4.3$ sites at $\chi=128$, the entanglement entropy converges to $S\approx0.617$, and the expectation values along the orbit of $M_i$ differ, $\langle M_i\rangle\approx-0.81$ versus $\langle g(M_i)\rangle=-\langle\sigma^z_{i-1}\sigma^x_i\sigma^z_{i+1}\rangle\approx-0.30$ (Fig.~\ref{fig:order4-dynamics}(a), dashed lines). The iDMRG ground state $v_1$ obtained from a paramagnetic seed has $\langle M_i\rangle=\langle\sigma^x_i\rangle=-0.81$ and $\langle E'_i\rangle=\langle\tau^x_i\rangle=0.87$, i.e., $m$ and $e'$ condense: its physical boundary is $\langle m,e'\rangle$. The non-invertible symmetry predicts the other vacua. Since $\mathsf D_g O=O'\mathsf D_g$ and $v_1$ lies in the sector $\eta_m\eta_{e'}=+1$, where $\mathsf D_g^\dagger\mathsf D_g=2$, the state $\mathsf D_g^k v_1$ has $\langle g^{k}(O)\rangle$ equal to $\langle O\rangle$ in $v_1$: its orbit values are those of $v_1$ shifted by $k$ steps. Seeding iDMRG with different product states, we find all of them, degenerate in energy density to $2\times10^{-5}$ at $\chi=64$ (Table~\ref{tab:order4-vacua}). In $\mathsf D_g v_1$, the operators $g(M_i)$ and $M'_i$ condense, with $\tau$ N\'eel order along $z$: it is the vacuum with physical boundary $g(\langle m,e'\rangle)=\langle m,m'\rangle$. $\mathsf D_g^2v_1$ is a second $\langle m,e'\rangle$-type vacuum, distinguished from $v_1$ by the sign of $\langle\tau^x_i\rangle=-0.89$. None of these vacua are related by an invertible symmetry of the Hamiltonian. The second vacuum of each type is a lattice effect: $g^2(E'_i)=M_iE'_i$, so $\mathsf D_g^2$ dresses the $e'$ condensate with the $m$ condensate, and the latter has $\langle M_i\rangle<0$, which flips the sign. Consequently, every ground state counted by the orbit $\{\langle m,m'\rangle,\langle m,e'\rangle\}$ is doubled: on the ring with $L=10$ we find $6$ low-lying states in the sectors $(\eta_m,\eta_{e'})=(+,+)^4,(+,-)^2$, exactly twice the content $(+,+)^2,(+,-)$ obtained from $|{\cal L}_0\cap{\cal L}'|$ summed over the orbit. They lie within $0.17$ of the ground state, and the next state is at $1.26$.
\item \emph{Gapped with $\mathsf D_g$ spontaneously broken, $u>0$.} At $(u,v,w)=(0.94,0.04,-0.34)$, the entanglement entropy again converges, to $S\approx0.64$, with $\xi=5.2$ sites at $\chi=128$. Here $\langle M_i\rangle=+0.78$ and $\langle g(M_i)\rangle=+0.31$ in the vacuum $v_1$ with physical boundary $\langle m,e'\rangle$, and the orbit values of $\mathsf D_g v_1$, with physical boundary $\langle m,m'\rangle$, are again those of $v_1$ shifted by one step. In contrast to the case $u<0$, the orbit values have period two, so $\mathsf D_g^2$ maps each vacuum to itself and no doubling occurs: the rings with $L=8$ and $L=10$ have exactly the three low-lying states $(\eta_m,\eta_{e'})=(+,+)^2,(+,-)$ predicted for the orbit $\{\langle m,m'\rangle,\langle m,e'\rangle\}$, within $0.17$ and $0.54$ of the ground state, below gaps of $1.50$ and $1.40$, respectively.
\item \emph{$\mathsf D_g$ spontaneously broken, with a long correlation length.} At $(u,v,w)=(0.25,0.94,-0.23)$ and $(0.6,-0.5,0.62)$, the orbit values have the same pattern as in the previous item, $\langle M_i\rangle\approx0.64$ and $\langle g(M_i)\rangle\approx0.38$ at the first point and $0.68$ and $0.44$ at the second, at $\chi=128$. Their difference decreases with $\chi$, but for $32\le\chi\le128$ it follows $0.23+0.46/\xi$ at the first point and $0.21+0.58/\xi$ at the second to within $0.002$ (Fig.~\ref{fig:order4-dynamics}(c)). It extrapolates to a nonzero value, so $\mathsf D_g$ is spontaneously broken, independently of the unresolved question of whether these points are gapless. At the symmetric point above, the same difference is $0.0014$ at $\chi=32$ and $0.0002$ at $\chi=192$. Here the correlation length exceeds what our bond dimensions resolve: it grows from $\xi\approx3.5$ sites at $\chi=16$ to $\xi\approx17$ sites at $\chi=128$ (Fig.~\ref{fig:order4-dynamics}(a)), and the entanglement entropy still grows, although more and more slowly, in contrast to the symmetric point above. We could not decide whether these points are gapped with a long correlation length, or gapless with $\mathsf D_g$ broken. On the cut $w=0$, the same behavior is found for $30^\circ\le\theta\le95^\circ$, between the gapped points $\theta=0^\circ$ and $\theta=105^\circ$ of the region without doubling. At these points the ring spectra depend strongly on $L$ mod $4$, reflecting the translation in $\mathsf D_g^4$, which makes the finite-size gaps at $L\le10$ unreliable.
\end{itemize}
We could not resolve one region of the cut $w=0$, $113^\circ\le\theta\le135^\circ$, which lies between the symmetric gapless window and the gapped region with $u<0$: there the entanglement entropy exceeds $1.7$ at $\chi=64$ and the orbit values still change with $\chi$. As a rough survey of the rest of the coupling sphere, at $200$ random points the lowest gap on a ring of $L=8$ sites never exceeds $0.65$, and it is below $0.5$ at $89\%$ of the points. We also observe that the sectors $(\eta_m,\eta_{e'})=(-,+)$ and $(-,-)$ have identical spectra, for all $L\leq7$ and all $\mathsf D_g$-symmetric couplings we tried; the degeneracy is lifted by $\mathsf D_g$-breaking terms. This follows from \eqref{eq:order4-fusion}: $\mathsf D_g$ is injective on the sector $(-,-)$ and maps it into $\eta_{e'}=+1$, so it is an invertible intertwiner onto $(-,+)$.

As a control, the perturbation $-h\sum_i(M_i+E'_i)$ preserves $\eta_m$ and $\eta_{e'}$ but breaks $\mathsf D_g$. At the symmetric gapless point $(-0.34,0.93,0.10)$, the gap on rings decreases as $1/L$ for $h=0$, and still decreases with $L$ for $h=0.25$, while $h=0.5$ and $h=1$ produce a unique ground state with gaps of $0.53$ and $1.53$ that do not depend on $L$ (Fig.~\ref{fig:order4-dynamics}(d)). Thus the trivially gapped phase is reached once $\mathsf D_g$ is broken explicitly: it is $\mathsf D_g$, and not the invertible symmetry, that forbids it.

\begin{table}[t]
\centering
\small
\renewcommand{\arraystretch}{1.2}
\setlength{\tabcolsep}{4.5pt}
\begin{tabular}{@{}lccccccccc@{}}
\toprule
 & \multicolumn{4}{c}{orbit of $M_i$: $\langle g^k(M_i)\rangle$, $k=0,1,2,3$} & \multicolumn{4}{c}{orbit of $E'_i$: $\langle g^k(E'_i)\rangle$, $k=0,1,2,3$} & energy per site \\
\cmidrule(lr){2-5}\cmidrule(lr){6-9}
$v_1$ & $-0.814$ & $-0.300$ & $-0.814$ & $-0.340$ & $\phantom{-}0.870$ & $-0.029$ & $-0.894$ & $-0.029$ & $-2.258865$ \\
$\mathsf D_g v_1$ & $-0.341$ & $-0.814$ & $-0.300$ & $-0.814$ & $-0.029$ & $\phantom{-}0.869$ & $-0.029$ & $-0.894$ & $-2.258884$ \\
$\mathsf D_g^2 v_1$ & $-0.814$ & $-0.340$ & $-0.814$ & $-0.300$ & $-0.894$ & $-0.029$ & $\phantom{-}0.869$ & $-0.029$ & $-2.258866$ \\
\bottomrule
\end{tabular}
\caption{The vacua of the chain \eqref{eq:order4-H-M} at $(u,v,w)=(-0.99,-0.14,0.05)$ from iDMRG at bond dimension $\chi=64$, seeded with different product states. Here $g^0(M_i)=\sigma^x_i$, $g(M_i)=-\sigma^z_{i-1}\sigma^x_i\sigma^z_{i+1}$, $g^0(E'_i)=\tau^x_i$, and $g^3(E'_i)=g^{-1}(E'_i)=\tau^z_{i-1}\tau^z_i$. Each row is the previous one shifted cyclically by one step, as required by $\mathsf D_gO=O'\mathsf D_g$; the shift of $\langle E'_i\rangle$ from $+0.870$ to $-0.894$ between $v_1$ and $\mathsf D_g^2v_1$ is the doubling discussed in the text. The remaining vacua follow by the symmetry lines, the translation, and $\mathsf D_g^3v_1$.}
\label{tab:order4-vacua}
\end{table}

\paragraph{Subsystem version.} Stack copies of the chain \eqref{eq:order4-H-M} along the $y$ direction, labeled by $r$, and let $\eta_m^{(r)}$ be the symmetry line of the $r$-th chain. Condensing the diagonal product of the $m$ anyons in the 3+1d symmetry TFT imposes $\prod_r\eta_m^{(r)}=1$ on the boundary, as in \eqref{eq:KW-global-relation} of Appendix~\ref{app:KW-fusion}, so we gauge the diagonal $\mathbb Z_2$ symmetry generated by $\prod_r\eta_m^{(r)}$. Since $\mathsf D_g$ commutes with $\eta_m$ on each chain, the product of the $\mathsf D_g$'s commutes with this diagonal symmetry and survives the gauging.

Explicitly, we proceed as for the stack of Ising chains in \eqref{eq:g-st-Is-Ham}. Let $\sigma_{i,r},\tau_{i,r}$ be the qubits of the $r$-th chain, so that the sites $(i,r)$ form a square lattice, and write $M_{i,r},E_{i,r},E'_{i,r},M'_{i,r}$ for the operators of that chain. The diagonal symmetry $\prod_{i,r}\sigma^x_{i,r}$ is a $\mathbb Z_2$ 0-form symmetry of the 2+1d stack, and its charged local operators are $\sigma^z_{i,r}$. To gauge it, we introduce a qubit with Pauli operators $\hat X,\hat Z$ on every link of the square lattice, and impose the Gauss law at every site and the flatness of the gauge field on every plaquette,
\ie\label{eq:order4-gauss}
\sigma^x_{i,r}\,\hat X_{i+\frac12,r}\hat X_{i-\frac12,r}\hat X_{i,r+\frac12}\hat X_{i,r-\frac12}=1~,\qquad
\hat Z_{i+\frac12,r}\hat Z_{i+1,r+\frac12}\hat Z_{i+\frac12,r+1}\hat Z_{i,r+\frac12}=1~.
\fe
Among the operators in \eqref{eq:order4-H-M}, only $E_{i,r}=\sigma^z_{i,r}\sigma^z_{i+1,r}$ involves $\sigma^z$, and it is minimally coupled to the gauge field,
\ie\label{eq:order4-min-coupling}
E_{i,r}\ \to\ \tilde E_{i,r}=\sigma^z_{i,r}\,\hat Z_{i+\frac12,r}\,\sigma^z_{i+1,r}~,
\fe
while $M_{i,r}=\sigma^x_{i,r}$, $E'_{i,r}$ and $M'_{i,r}$ are unchanged. The gauged Hamiltonian is the sum over the chains of \eqref{eq:order4-H-M} with this replacement,
\ie\label{eq:order4-H-sub}
H_\text{sub}=\sum_r H\big[M_{i,r},\tilde E_{i,r},E'_{i,r},M'_{i,r}\big]~.
\fe
The operators $M_{i,r},\tilde E_{i,r},E'_{i,r},M'_{i,r}$ commute with the constraints \eqref{eq:order4-gauss}, and on every chain they obey the same local algebra as before the gauging. Hence the rules \eqref{eq:order4-rules-M}, with $E$ replaced by $\tilde E$, define the action of the symmetry operator on them, and $H_\text{sub}$, which is a sum over the same orbits, commutes with it. The product of the Gauss law constraints over all sites gives $\prod_r\eta_m^{(r)}=1$ with $\eta_m^{(r)}=\prod_i\sigma^x_{i,r}$, which is the global relation of the subsystem symmetry. For two foliations, one starts instead from chains along both the rows and the columns of the square lattice, as in \eqref{eq:st-Is-Ham}, with one $\sigma$ qubit of each foliation at every site; the Gauss law then contains the product of the two operators $\sigma^x$ at the site, and the operators $E$ of both foliations are minimally coupled as in \eqref{eq:order4-min-coupling}.

The result is a 2+1d lattice model with an anyonic non-invertible subsystem symmetry, which by Proposition~\ref{prop:order4} admits no symmetric gapped phase. The same holds for two foliations, because $m$ is invariant under $g$. The reference boundary $\langle e,m'\rangle$ is used here because $m$ acts as a symmetry line on it, just as the condensed $m$ does in the plaquette Ising model of Appendix~\ref{sec:plaquette-ising}.

\paragraph{Deformation by the electric term.} In \eqref{eq:order4-gauss} the flatness of the gauge field is a constraint. If it is imposed energetically instead, by a plaquette term as in \eqref{eq:g-st-Is-Ham}, the gauged model has one more local operator that commutes with the Gauss law and with the invertible subsystem symmetries $\eta_m^{(r)}$ and $\eta_{e'}^{(r)}$: the operator $\hat X_\ell$ on a link $\ell$. It does not commute with all the terms of the Hamiltonian, since it anticommutes with the two plaquette terms adjacent to $\ell$ and, if $\ell$ lies along a chain, with $\tilde E$ on $\ell$. Adding $-\hat\lambda\sum_\ell\hat X_\ell$ is the deformation that produces the plaquette Ising model from the gauged stack of Ising chains: for large $\hat\lambda$ it condenses the fluxes of the gauge field and confines the gauge charges (Appendix~\ref{sec:plaquette-ising}). This term preserves the invertible subsystem symmetries, but not the non-invertible symmetry, which acts on it as follows. Let $\mathsf D$ denote the symmetry operator of $H_\text{sub}$, which obeys \eqref{eq:order4-rules-M} with $E$ replaced by $\tilde E$. On a link along a chain, $\hat X_{i+\frac12,r}$ is a local operator that carries the label of the anyon $m$: it is charged under the holonomy $\prod_i\hat Z_{i+\frac12,r}$ of the gauge field along the chain. Since $g(m)=m$, the symmetry maps it to a local operator,
\begin{equation}\label{eq:order4-rule-X}
\mathsf D\,\hat X_{i+\frac12,r}=\big(i\hat X_{i+\frac12,r}\tilde E_{i,r}\big)\,\mathsf D~,
\end{equation}
and it commutes with $\hat X$ on the links transverse to the chains. This is compatible with \eqref{eq:order4-rules-M} and with the Gauss law \eqref{eq:order4-gauss}, which expresses $M_{i,r}$ as the product of the four operators $\hat X$ around the site, and we checked on a ring of three sites that an operator with these rules exists. There are two consequences.

First, the electric term on the links along the chains is not symmetric. The operator $M_{i,r}$ commutes with $\hat X_{i+\frac12,r}$, while its image $-M_{i,r}\tilde E_{i-1,r}\tilde E_{i,r}$ anticommutes with it, so no nonzero operator that obeys \eqref{eq:order4-rules-M} commutes with $\hat X_{i+\frac12,r}$, and the same is true for the sum of $\hat X_\ell$ over these links.\footnote{Let $\mathsf D$ obey \eqref{eq:order4-rules-M} and commute with $\hat X=\sum_j\hat X_{j+\frac12,r}$. Moving $\mathsf D$ through $M_{j,r}\hat X=\hat XM_{j,r}$ gives $(\hat X_{j-\frac12,r}\hat X_{j+\frac12,r}+1)\mathsf D=0$, and multiplying this by $\tilde E_{j,r}$ from the right and moving $\mathsf D$ through it gives $(\hat X_{j-\frac12,r}\hat X_{j+\frac12,r}-1)\mathsf D=0$. Hence $\mathsf D=0$.} The same obstruction is present for the Kramers-Wannier duality of the chains in the gauged stack of Ising chains, where the self-duality \eqref{eq:Dsub-fusion} of the plaquette Ising model is a symmetry of the deformed model at large $\hat\lambda$ and not of the gauged stack (Appendix~\ref{sec:plaquette-ising}).

Second, the orbit of $\hat X_\ell$ under the symmetry does not close. Applying \eqref{eq:order4-rule-X} and \eqref{eq:order4-rules-M} four times gives, on the chain $r$,
\begin{equation}\label{eq:order4-orbit-X}
\hat X_{i+\frac12}\mapsto i\hat X_{i+\frac12}\tilde E_{i}\mapsto -\hat X_{i+\frac12}E'_{i+1}\mapsto -i\hat X_{i+\frac12}M_{i+1}\tilde E_{i+1}M'_{i+1}\mapsto \hat X_{i+\frac12}M_{i+1}=\hat X_{i+\frac32,r}\,\hat X_{i+1,r+\frac12}\hat X_{i+1,r-\frac12}~,
\end{equation}
where the last step uses the Gauss law \eqref{eq:order4-gauss} for one foliation. Four steps thus translate $\hat X_\ell$ only up to the electric fields on the transverse links at the site in between: $\mathsf D^4$ translates the matter fields covariantly, and it does not translate the fluxes of the gauge field. Consequently, the sum of the first four operators in \eqref{eq:order4-orbit-X} over all links along the chains commutes with $\mathsf D$ only on the states where the two transverse electric fields at every site multiply to one. For one foliation, this can be enforced by a large electric term on the transverse links, which commutes with $\mathsf D$ and with \eqref{eq:order4-H-sub}. However, by the Gauss law every chain is then gauged by itself, and the result is a stack of decoupled chains. With two foliations, every link lies along a chain, and we did not find a local symmetric term that creates the fluxes of the gauge field. Whether the model deformed by the electric term acquires a non-invertible subsystem symmetry of its own at large $\hat\lambda$, as the plaquette Ising model does, is left to future work (Section~\ref{sec:outlook}).

\subsection{Example: a 2+1d model with the crystalline order-four symmetry}
\label{sec:order4-crystalline-lattice}

We now give a lattice model for the crystalline symmetry $h=gR_{90^\circ}$ of Section~\ref{sec:crystalline-example}, built from the chains of Section~\ref{sec:order4-chain}. It is exactly solvable along two lines in its parameter space, and it realizes the translation-invariant symmetric gapped phase predicted there.

\paragraph{Setup.} Put one chain with reference boundary $\langle e,m'\rangle$ on every leaf of the two foliations of the square lattice. On the vertical leaf at $x=n$, the qubit $\sigma_j$ sits at the vertex $(n,j)$ and $\tau_j$ at the edge midpoint $(n,j-\tfrac12)$. On the horizontal leaf at $y=n$, $\sigma_i$ sits at $(i,n)$ and $\tau_i$ at $(i-\tfrac12,n)$. Each vertex thus carries two $\sigma$ qubits, one for each foliation, and each edge carries one $\tau$ qubit. This placement of the $\tau$ qubits is a choice. It keeps on the vertices only the $\sigma$ qubits, which enter the Gauss law of the subsystem version below, and it makes $R$ act on all qubits by a permutation of the vertices and edges. Placing $\tau_j$ on the vertex of $\sigma_j$ instead also admits symmetric local terms, and we have not studied that model. On every leaf we use the operators $M_j,E_j,E'_j,M'_j$ of Section~\ref{sec:order4-chain}, with $j$ increasing along $+y$ on vertical leaves and along $+x$ on horizontal leaves, and we write $\mathsf D_g^{(\ell)}$ for the operator $\mathsf D_g$ of the leaf $\ell$. Let $R$ be the $90^\circ$ rotation about the plaquette center $(\tfrac12,\tfrac12)$, $(x,y)\mapsto(1-y,x)$, acting on the qubits by permutation. It maps the vertical leaf at $x=n$ to the horizontal leaf at $y=n$, with $\sigma_j\mapsto\sigma_{1-j}$ and $\tau_j\mapsto\tau_{2-j}$, and the horizontal leaf at $y=n$ to the vertical leaf at $x=1-n$, with $\sigma_i\mapsto\sigma_i$ and $\tau_i\mapsto\tau_i$. The symmetry operator is
\begin{equation}\label{eq:U-crystalline}
\Dcr=R\,\prod_\ell \mathsf D_g^{(\ell)}~,\qquad \Dcr\,O=R\big(\mathsf D_g(O)\big)\,\Dcr~,
\end{equation}
where $\mathsf D_g(O)$ is given by \eqref{eq:order4-rules-M} on the leaf of $O$. It commutes with the symmetry lines $\eta_m^{(\ell)}$ and $\eta_{e'}^{(\ell)}$ of all leaves, up to their permutation by $R$, and acts on the anyon labels of every leaf by $g$, so it realizes $h$.

\paragraph{$(\Dcr)^4$ is not a translation.} On a single chain, $\mathsf D_g^4$ is the translation $T$ (up to projectors). Here, $(\Dcr)^4$ acts on the local operators of each leaf by an automorphism $Y$ that is not a lattice translation. For example, on a vertical leaf,
\begin{equation}
Y(E'_j)=E'_{j+1}~,\qquad Y(M_jE'_j)=M_{j-1}E'_{j-1}~.
\end{equation}
The reason is that $(\Dcr)^4$ contains two $180^\circ$ rotations, each of which reverses the leaves, and a reflected copy of $\mathsf D_g$ is a realization of $g$ whose fourth power is $T^{-1}$ rather than $T$. We did not find a placement of the qubits, or a realization of $g$ among compositions of $\mathsf D_g$ with sublattice translations, for which $(\Dcr)^4$ becomes trivial. Since $Y$ commutes with every $\Dcr$-symmetric Hamiltonian, it restricts the allowed terms. Among all Pauli strings supported on at most four consecutive sites of a leaf and commuting with $\eta_m$ and $\eta_{e'}$, only those mapped by $Y$ to a translate of themselves have a finite $\Dcr$-orbit, and these form two families, $F=A,B$, which $Y$ translates by $+1$ and by $-1$ sites. Operators in different families commute. On a vertical leaf, the families are generated by
\begin{equation}\label{eq:AB-sectors}
\begin{aligned}
&X^A_j=M_jE'_j~,\qquad K^A_j=M_jE_{j-1}E_j~,\qquad X^B_j=E'_j~,\qquad K^B_j=M_jE_{j-1}E_jM'_{j-1}M'_j~,
\end{aligned}
\end{equation}
and on a horizontal leaf by their images under $\Dcr$,
\begin{equation}\label{eq:AB-sectors-h}
X^A_i=M'_i~,\qquad K^A_i=-M_iE'_iE'_{i+1}~,\qquad X^B_i=-M_iE_{i-1}E_iM'_i~,\qquad K^B_i=-M_i~.
\end{equation}
On every leaf, $\Dcr$ maps the operators $X^F_j$ and $K^F_j$ to the operators with the same name on the image leaf, up to a translation, with $F$ preserved from vertical to horizontal leaves and exchanged from horizontal to vertical leaves. Within each family, $X^F_j$ anticommutes with $K^F_{j\pm1}$ and commutes with all other generators.

\paragraph{Hamiltonian.} The four shortest $\Dcr$-orbits give the model
\begin{equation}\label{eq:H-crystalline}
H=-\sum_\ell\sum_j\sum_{F=A,B}\Big(J\,X^F_{\ell,j}+\lambda\,K^F_{\ell,j}\Big)-\sum_{\langle\ell\ell'\rangle}\sum_j\sum_{F=A,B}\Big(\kappa_X\,X^F_{\ell,j}X^F_{\ell',j}+\kappa_K\,K^F_{\ell,j}K^F_{\ell',j}\Big)~,
\end{equation}
where $\ell$ runs over all leaves of both foliations, $\langle\ell\ell'\rangle$ over pairs of neighboring parallel leaves, and $J,\lambda,\kappa_X,\kappa_K$ are real. Explicitly, the $J$ terms are the $v$ orbit of \eqref{eq:order4-H-M} and the $\lambda$ terms are its $u$ orbit with $u=-\lambda$, with consecutive members of each $\mathsf D_g$ orbit placed on alternating foliations. One checks from \eqref{eq:order4-rules-M} that $\Dcr H=H\Dcr$, and $H$ is invariant under all lattice translations. Three kinds of terms are absent. The $w$ orbit of \eqref{eq:order4-H-M} has no finite $\Dcr$-orbit. Neither does a product of operators from different families. And a product of a vertical and a horizontal operator is moved by $Y$ along $y$ and along $x$, respectively, so it has no finite $\Dcr$-orbit either. Thus, in this realization, the symmetry does not allow terms that couple the two foliations directly.

\paragraph{Subsystem version.} The model \eqref{eq:H-crystalline} has the symmetry lines $\eta_m^{(\ell)}$ of all the leaves. As in Section~\ref{sec:order4-chain}, the model with the anyonic non-invertible subsystem symmetry is obtained by gauging the diagonal $\mathbb Z_2$ symmetry generated by $\prod_\ell\eta_m^{(\ell)}$, where the product is over the leaves of both foliations. This corresponds to condensing the diagonal product of the $m$ anyons of all the layers in the symmetry TFT. At the vertex ${\bf r}=(x,y)$, let $\sigma_{V,{\bf r}}$ and $\sigma_{H,{\bf r}}$ be the $\sigma$ qubits of the vertical and of the horizontal leaf through ${\bf r}$. The charged local operators are $\sigma^z_{V,{\bf r}}$ and $\sigma^z_{H,{\bf r}}$. We introduce a qubit with Pauli operators $\hat X,\hat Z$ on every link of the square lattice, in addition to the $\tau$ qubit on that link, and we impose the Gauss law at every vertex and the flatness of the gauge field on every plaquette,
\ie\label{eq:crystalline-gauss}
\sigma^x_{V,{\bf r}}\,\sigma^x_{H,{\bf r}}\,\hat X_{x+\frac12,y}\hat X_{x-\frac12,y}\hat X_{x,y+\frac12}\hat X_{x,y-\frac12}=1~,\qquad
\hat Z_{x+\frac12,y}\hat Z_{x+1,y+\frac12}\hat Z_{x+\frac12,y+1}\hat Z_{x,y+\frac12}=1~.
\fe
On every leaf, the operators $E_j=\sigma^z_j\sigma^z_{j+1}$ are minimally coupled to the gauge field on the link between the sites $j$ and $j+1$ of that leaf, and $M_j$, $E'_j$, $M'_j$ are unchanged:
\ie\label{eq:crystalline-min-coupling}
E_j\ \to\ \tilde E_j=\sigma^z_j\,\hat Z_{j+\frac12}\,\sigma^z_{j+1}~.
\fe
The gauged Hamiltonian $H_\text{sub}$ is \eqref{eq:H-crystalline} with this replacement in \eqref{eq:AB-sectors} and \eqref{eq:AB-sectors-h}. The operators $X^F$ that do not contain $E$ are unchanged, and
\ie\label{eq:crystalline-H-sub}
&\text{vertical leaves:}\qquad &&K^A_j\to M_j\tilde E_{j-1}\tilde E_j~,\qquad K^B_j\to M_j\tilde E_{j-1}\tilde E_jM'_{j-1}M'_j~,\\
&\text{horizontal leaves:}\qquad &&X^B_i\to -M_i\tilde E_{i-1}\tilde E_iM'_i~.
\fe
The resulting operators commute with the constraints \eqref{eq:crystalline-gauss}, and on every leaf they obey the same algebra as before the gauging. The rotation $R$ permutes the link qubits together with the other qubits, it maps the constraints to themselves, and it maps $\tilde E_j$ on a leaf to an operator $\tilde E$ on the image leaf. Hence $\Dcr$, with the rules \eqref{eq:order4-rules-M} applied to $M,\tilde E,E',M'$, is a symmetry of $H_\text{sub}$. The product of the Gauss laws over all vertices gives $\prod_\ell\eta_m^{(\ell)}=1$, which is the global relation of the subsystem symmetry. We verified these statements symbolically on a $4\times4$ torus. The mapping to Ising-type models and the phases described below are stated for the model before the gauging. They carry over to $H_\text{sub}$, with one addition: in a phase in which the gauged symmetry is unbroken, such as the $J$-dominant phase below, the gauge field is deconfined and $H_\text{sub}$ has in addition $\mathbb Z_2$ topological order, as in the paramagnetic phase of the gauged stack of Ising chains (Appendix~\ref{sec:plaquette-ising}).

\paragraph{Exact mapping to Ising-type models.} By the relations below \eqref{eq:AB-sectors-h}, on each leaf the operators $X^F_{2k},K^F_{2k+1}$ and $K^F_{2k},X^F_{2k+1}$ generate two Ising bond algebras, one for each parity of $j$, with $X^F$ as the transverse field and $K^F$ as the Ising coupling. The couplings in \eqref{eq:H-crystalline} only connect operators of the same family and the same parity of $j$. Each foliation, with $n$ leaves of $L$ sites, is therefore equivalent to four decoupled copies of
\begin{equation}\label{eq:H-eff}
H_{\rm eff}=-\sum_{n,k}\Big(J\,\tilde X_{n,k}+\lambda\,\tilde Z_{n,k}\tilde Z_{n,k+1}+\kappa_X\,\tilde X_{n,k}\tilde X_{n+1,k}+\kappa_K\,\tilde Z_{n,k}\tilde Z_{n,k+1}\tilde Z_{n+1,k}\tilde Z_{n+1,k+1}\Big)
\end{equation}
on an $n\times L/2$ lattice of qubits, up to boundary conditions that depend on the symmetry sector. Here $\tilde X_{n,k}$ represents $X^F_{2k}$ on the leaf $n$, and $\tilde Z_{n,k}\tilde Z_{n,k+1}$ represents $K^F_{2k+1}$. The model \eqref{eq:H-eff} has the subsystem symmetry $\prod_k\tilde X_{n,k}$ for each leaf $n$. The Kramers-Wannier transformation along each leaf, $\tilde X_{n,k}\to\tilde Z_{n,k}\tilde Z_{n,k+1}\to\tilde X_{n,k+1}$, maps $(J,\lambda,\kappa_X,\kappa_K)\to(\lambda,J,\kappa_K,\kappa_X)$. Two lines are exactly solvable or known. For $\kappa_X=\kappa_K=0$, every leaf is equivalent to four decoupled transverse-field Ising chains, so the model is gapped for $|\lambda|\neq|J|$, with an Ising transition of total central charge $2$ per leaf at $|\lambda|=|J|$. For $\lambda=\kappa_X=0$, \eqref{eq:H-eff} is the plaquette Ising model \eqref{eq:pIs-Ham}, whose transition at $\kappa_K=J$ is believed to be first order (Appendix~\ref{sec:plaquette-ising}).

\paragraph{Phases.}
\begin{itemize}
\item \emph{$J$ dominant, $J>0$: symmetric, gapped, translation invariant.} At $\lambda=\kappa_X=\kappa_K=0$, every vertical leaf is in the product state $\sigma^x_j=\tau^x_j=1$, where $M$ and $E'$ condense, so its physical boundary is $\langle m,e'\rangle$ and it has a unique ground state. Every horizontal leaf has $M'_i=1$ and $M_iE_{i-1}E_i=-1$, so its physical boundary is $\langle m,m'\rangle$, with two ground states that differ by $\eta_{e'}$. These counts are $|{\cal L}_0\cap\langle m,e'\rangle|=1$ and $|{\cal L}_0\cap\langle m,m'\rangle|=2$ for ${\cal L}_0=\langle e,m'\rangle$, without any doubling. This is the configuration \eqref{eq:order4-C4-boundary} with the roles of the two foliations exchanged, which is also $h$-symmetric. Since $(\Dcr)^2$ maps the vacuum of each vertical leaf to itself, $h$ is unbroken, and nothing breaks the lattice translations. The gap is of order $J$, so the phase persists for small $\lambda,\kappa_X,\kappa_K$, which couple the leaves of each foliation.
\item \emph{$\lambda$ dominant, $\lambda>0$: gapped, $h$ spontaneously broken.} At $J=\kappa_X=\kappa_K=0$, every vertical leaf has $M_jE_{j-1}E_j=1$ and $M'_j=s$ with $s=\pm1$, so its physical boundary is $\langle m,m'\rangle$, and every horizontal leaf has $M_i=-1$ and $\langle E'_i\rangle=\pm1$, so its physical boundary is $\langle m,e'\rangle$. This is the configuration \eqref{eq:order4-C4-boundary} itself, but every vacuum is doubled, as in the gapped region with $u<0$ of the chain in Section~\ref{sec:order4-chain}: $(\Dcr)^2$ maps $M'_j$ to $-M_{j+1}E_jE_{j+1}M'_{j+1}$, so it exchanges the vacua with $s=+1$ and $s=-1$. Hence $h^2=g^2R_{180^\circ}$, and with it $h$, is spontaneously broken. The sign of $\lambda$ matters here. For $\lambda<0$ one has $M_jE_{j-1}E_j=-1$ instead, so $(\Dcr)^2$ maps $M'_j$ to $M'_{j+1}$ on these states and does not exchange the two vacua, as in the gapped region with $u>0$ of the chain. They remain degenerate in the model \eqref{eq:H-crystalline}, now because of the subsystem symmetry of \eqref{eq:H-eff} and not because of $h$. We have not analyzed this case further.
\item \emph{$\kappa_K$ dominant.} The products $K^F_{\ell,j}K^F_{\ell',j}$ on neighboring parallel leaves condense, as in the ordered phase of the plaquette Ising model, and the subsystem symmetries of \eqref{eq:H-eff} are spontaneously broken. We have not analyzed which Lagrangian algebras of the symmetry TFT describe this phase.
\end{itemize}
The first two items realize the lattice caveat of Section~\ref{sec:crystalline-example}: the translation-invariant symmetric phase uses vacua without doubling, while for $\lambda>0$ the other assignment of the two Lagrangian subgroups to the foliations comes with the doubling, which breaks $h$.

\begin{figure}[t]
\centering
\includegraphics[width=0.95\linewidth]{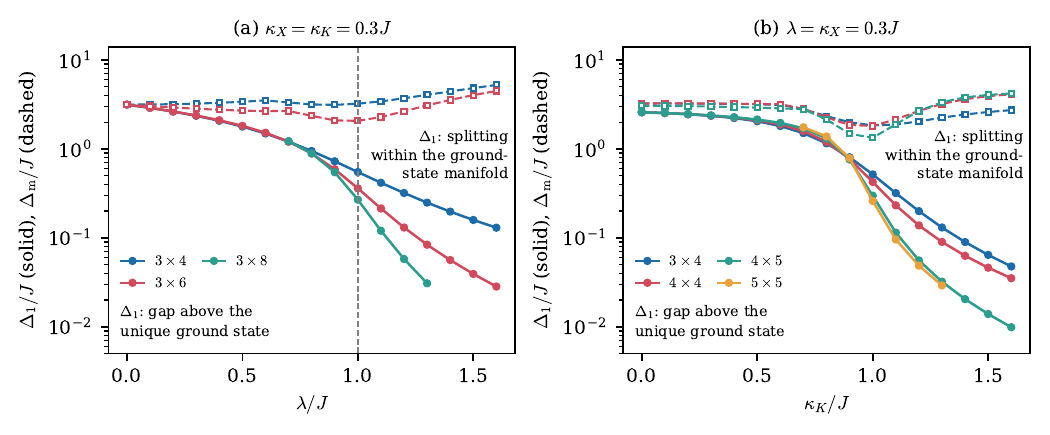}
\caption{Low-lying spectrum of the effective model \eqref{eq:H-eff}, which gives the spectrum of each foliation of the 2+1d model \eqref{eq:H-crystalline}, on $n\times m$ tori with periodic boundary conditions ($n$ leaves of $L=2m$ sites, i.e.\ $4nm$ qubits per foliation). Solid lines: $\Delta_1=E_1-E_0$. Dashed lines, for the smaller tori: the gap $\Delta_{\rm m}$ above the lowest state of every sector of the leaf parities $\prod_k\tilde X_{n,k}$. In the symmetric phase the ground state is unique and $\Delta_1$ is the gap above it, of order $J$ and almost independent of size. In the ordered regimes the $2^n$ lowest states, one per sector, form the ground-state manifold: $\Delta_1$ is a splitting within it, which decreases with the size, and $\Delta_{\rm m}$ is the gap above it, which stays of order $J$. (a) Along $\lambda$, at $\kappa_X=\kappa_K=0.3J$. For $\kappa_X=\kappa_K$, the Kramers-Wannier transformation along the leaves exchanges the two regimes and maps the point $\lambda=J$ (dashed vertical line) to itself, so a single direct transition, if there is one, is at $\lambda=J$. (b) Along $\kappa_K$, at $\lambda=\kappa_X=0.3J$.}
\label{fig:order4-crystalline-ed}
\end{figure}

\paragraph{Numerical checks.}
\begin{itemize}
\item \emph{Symmetry.} We constructed $\mathsf D_g$ explicitly on rings of $L=3,4,5,6$ sites, by projecting a random matrix onto the solutions of $\mathsf D_gO=O'\mathsf D_g$ for all generators. It reproduces $\mathsf D_g^4\propto(1+\eta_m)(1+\eta_{e'})T$ of \eqref{eq:order4-fusion}. With it, we checked $\Dcr H=H\Dcr$ on two coupled leaves of $L=4$ sites ($16$ qubits), for generic values of all four couplings, to a relative accuracy of $10^{-15}$.
\item \emph{Mapping.} Exact diagonalization of the full qubit model agrees with four copies of \eqref{eq:H-eff} to $10^{-8}$, both for two coupled leaves of $L=4$ sites at $(\lambda,\kappa_X,\kappa_K)=(0.3,0.4,0.6)J$ and on a $3\times4$ torus at $(0.3,0,0)J$.
\item \emph{Symmetric phase on a torus.} On a $3\times4$ torus ($24$ qubits per foliation, resolved by $\eta_m^{(\ell)}$, $\eta_{e'}^{(\ell)}$ and the sublattice parities $\prod_{j\,{\rm even}}\sigma^x_j$ of every leaf), at $(\lambda,\kappa_X,\kappa_K)=(0.3,0,0)J$, the vertical foliation has a unique ground state with gap $1.66J$, and the horizontal foliation has $2^3=8$ states within $0.53J$ of its ground state, followed by the same gap $1.66J$. Both foliations have the same ground-state energy, as required by $\Dcr$. The $8$ states are the two $\eta_{e'}$ ground states of each horizontal leaf, split by tunneling: the splitting between the $\eta_{e'}=\pm1$ ground states of a single horizontal leaf at this coupling is $0.18J$ at $L=4$ and decreases exponentially with $L$, to $0.039J$, $0.0098J$ and $0.0026J$ at $L=6,8,10$. With couplings between leaves, at $(\lambda,\kappa_X,\kappa_K)=(0.3,0.3,0.3)J$, the picture is the same: the vertical foliation has a unique ground state with gap $2.68J$, and the horizontal foliation has $8$ states within $0.57J$ of its ground state, followed by the same gap $2.68J$.
\item \emph{Phase diagram.} Using \eqref{eq:H-eff}, we computed the gap on tori up to $5\times5$, which corresponds to $100$ qubits per foliation (Fig.~\ref{fig:order4-crystalline-ed}). In the symmetric phase, the lowest gap $\Delta_1$ is of order $J$ and nearly independent of size: at $\lambda=0.6J$ on the line of panel (a), $\Delta_1=1.49J$ and $1.52J$ on $3\times4$ and $3\times6$ tori. Beyond $\lambda\approx J$ in panel (a), and beyond $\kappa_K\approx J$ in panel (b), $\Delta_1$ decreases rapidly with size, as expected for the tunneling splitting between ordered ground states. For example, at $\lambda=1.6J$ it is $0.13J$ and $0.028J$ on $3\times4$ and $3\times6$ tori, and at $\kappa_K=1.6J$ it is $0.048J$, $0.035J$ and $0.0099J$ on $3\times4$, $4\times4$ and $4\times5$ tori. In the ordered regimes the $2^n$ lowest states, one in each sector of the leaf parities $\prod_k\tilde X_{n,k}$, form the ground-state manifold, $\Delta_1$ is a splitting within it, and the gap $\Delta_{\rm m}$ above the manifold stays of order $J$ (dashed lines in Fig.~\ref{fig:order4-crystalline-ed}). What the duality fixes on the line of panel (a) is the following. For $\kappa_X=\kappa_K$, the Kramers-Wannier transformation exchanges the $J$-dominant and the $\lambda$-dominant regimes and maps the point $\lambda=J$ to itself, so this point cannot lie inside either phase: either it is the single transition between them, or it lies in an intermediate phase that is mapped to itself. On the decoupled line $\kappa_X=\kappa_K=0$, the mapping to Ising chains shows that the transition is direct and continuous. At $\kappa_X=\kappa_K=0.3J$ this is not established: the spectra are consistent with a single transition near $\lambda=J$, where $\Delta_{\rm m}$ has its minimum and decreases with the size, from $3.1J$ to $2.1J$ between $3\times4$ and $3\times6$ tori, but these sizes exclude neither a narrow intermediate phase nor a first-order transition. On the line of panel (b), the transition is near $\kappa_K\approx J$, where $\Delta_{\rm m}$ has its minimum, $1.8J$, $1.8J$ and $1.3J$ on $3\times4$, $4\times4$ and $4\times5$ tori, and our sizes do not determine its order.
\end{itemize}

\paragraph{Comparison with the predictions of the symmetry.} The analysis of Sections~\ref{sec:fulllatticesymmetry} and \ref{sec:crystalline-example} makes predictions that hold for every $\Dcr$-symmetric Hamiltonian, not only at the solvable points. Table~\ref{tab:order4-crystalline-checks} compares them with the numerics. For the ground-state sectors, we use the counting of Section~\ref{sec:order4-chain}: on a ring, a leaf in the vacuum with physical boundary ${\cal L}$ has one ground state for each anyon $a\in{\cal L}_0\cap{\cal L}$, and its eigenvalue under the symmetry line $\eta_b$ is the braiding phase of $a$ with $b$. For ${\cal L}_0=\langle e,m'\rangle$, the boundary $\langle m,e'\rangle$ gives the sector $(\eta_m,\eta_{e'})=(+,+)$, and $\langle m,m'\rangle$ gives $(+,+)$ and, from $a=m'$, $(+,-)$. To test whether $h$ is broken, we applied the explicit operator $(\Dcr)^2$, which maps a vertical leaf to a vertical leaf as $\mathsf D_g R\,\mathsf D_g$, to the ground states of a vertical leaf with $L=6$. In the symmetric phase it maps the ground state to itself. In the $\lambda$-dominant phase it maps the vacuum with $\langle M'_j\rangle=+0.92$ to the one with $\langle M'_j\rangle=-0.92$, which is orthogonal to it. Every prediction in the table is borne out. The symmetry does not predict where the transitions occur or what kind they are, and it says nothing about the $\kappa_K$-dominant phase, which we have not related to a configuration of Lagrangian algebras.

The analysis also predicts that the translation-invariant symmetric phase needs both foliations. With a single foliation, a model that is symmetric under $h=gR$ and under the translation $T_x$ by one leaf is also symmetric under $T_x^{-1}h$, which maps the leaf at $x=0$ to itself and acts on its anyons by $g$. This element is the reflection about the leaf, or the $180^\circ$ rotation about a point of the leaf if $R$ is a rotation, so it exchanges the two sides of the leaf, as in the last two rows of Table~\ref{tab:leaf-fixing}. A symmetric gapped boundary with trivial $\Cb$ would need a $g$-invariant Lagrangian subgroup, which does not exist by \eqref{eq:g-order4-lagrangians}. For the rotation, Lemma~\ref{lem:rotation} excludes every Abelian $\Cb$, by the argument of Section~\ref{sec:crystalline-example}. For the reflection with nontrivial $\Cb$, and for non-Abelian $\Cb$, the condition involves the exchange of the two boundary factors and remains open. For decoupled leaves, the symmetry requires every leaf to be a $\mathsf D_g$-symmetric chain of Section~\ref{sec:order4-chain}, for which we found no symmetric gapped phase.

\begin{table}[htb]
\centering
\small
\renewcommand{\arraystretch}{1.25}
\begin{tabular}{@{}p{0.36\linewidth}p{0.13\linewidth}p{0.45\linewidth}@{}}
\toprule
 Prediction of the symmetry & Source & Numerics \\
\midrule
 A gapped, $h$-symmetric and translation-invariant phase is allowed. & Prop.~\ref{prop:free}, Table~\ref{tab:order4-crystalline} & $J$-dominant phase: gap $1.41J$ and $1.40J$ on single leaves with $L=8,10$ at $(\lambda,\kappa_X,\kappa_K)=(0.3,0,0)J$, and $1.66J$ and $2.68J$ on $3\times4$ tori without and with couplings between leaves. No unit-cell doubling. $(\Dcr)^2$ maps the vertical ground state to itself ($L=6$). \\
In that phase, the vertical leaves ($\langle m,e'\rangle$) have one ground state in the sector $(+,+)$, and the horizontal leaves ($\langle m,m'\rangle$) have two, in $(+,+)$ and $(+,-)$. & ${\cal L}_0\cap{\cal L}$ & Exactly these sectors on single leaves with $L=8,10$ at the same coupling; the two horizontal ground states are split by $0.0098J$ and $0.0026J$. On $3\times4$ tori, $1$ and $2^3$ ground states for the two foliations. \\
The assignment \eqref{eq:order4-C4-boundary} needs leaf vacua mapped to themselves by $\mathsf D_g^2$ up to translation. Otherwise the vacua double and $h$ is broken. & Section~\ref{sec:crystalline-example} & $\lambda$-dominant phase ($\lambda=2.5J$, $L=8,10$): vertical sectors $(+,+)^2,(+,-)^2$ and horizontal sectors $(+,+)^2$, twice the counts for $\langle m,m'\rangle$ and $\langle m,e'\rangle$. $(\Dcr)^2$ exchanges the two vertical vacua with $\langle M'_j\rangle=\pm0.92$. \\
The $h$-symmetric and $h$-broken phases are separated by a phase transition. & & For $\kappa_X=\kappa_K=0$ (exact): the gap closes at $\lambda=J$, with four Ising chains per leaf ($c=2$). For $\kappa_X=\kappa_K=0.3J$: the duality exchanges the two regimes and fixes $\lambda=J$, and the finite-size spectra change character near this point (Fig.~\ref{fig:order4-crystalline-ed}(a)); they do not determine the nature of the transition. \\
$\Dcr$ maps each foliation to the other, so both have the same ground-state energy. & Eq.~\eqref{eq:U-crystalline} & Equal to $10^{-6}J$ on all tori computed. \\
\bottomrule
\end{tabular}
\caption{Predictions of the crystalline symmetry $h=gR_{90^\circ}$ for the 2+1d model \eqref{eq:H-crystalline}, compared with exact diagonalization. Sectors are labeled by $(\eta_m,\eta_{e'})$ on each leaf, with exponents giving multiplicities, and ${\cal L}_0=\langle e,m'\rangle$.}
\label{tab:order4-crystalline-checks}
\end{table}

\subsection{Example: a lattice model for the $(\mathbb{Z}_{12})_{12}$ symmetry TFT}\label{sec:U1_12example}

Our second example is the symmetry of Section~\ref{sec:example-Z12}: the permutation $g:(Q_1,Q_2)\mapsto(5Q_1,Q_2)$ of ${\cal C}=(\mathbb Z_{12})_{12}$, with the anyon $(3,3)$ condensed. It complements the order-four chain of Section~\ref{sec:order4-chain} in two ways. First, the invertible symmetry of the chain is anomalous, so it cannot act on-site, and we show how the construction of this section is carried out in that case. Second, by the factorization \eqref{eq:Z8m4-factorization} with $m=1$, ${\cal C}={\cal C}_{\rm odd}\otimes{\cal C}_4$, the two ingredients of the symmetry separate: the permutation acts only on the $\mathbb Z_3$ toric code ${\cal C}_{\rm odd}$, with $e=(4,4)\mapsto\bar m$ and $m=(4,-4)\mapsto\bar e$, while the condensed anyon $(3,3)$ lies in ${\cal C}_4=\{(3a,3b)\}$. This is in contrast to the order-four example, where no such factorization exists (Example~3 of Section~\ref{sec:1-fol-symtft}). The Hilbert space and the symmetry operators of the lattice model factorize accordingly: a chain of qutrits carries the non-invertible symmetry, and a chain of four-state clocks carries the anomalous symmetry that contains the line gauged in the stack. The Hamiltonian does not have to factorize: the term with $\lambda$ in \eqref{eq:Z12-H} couples the two chains. This makes the predictions of the symmetry TFT for the gapped phases explicit enough to be tested in detail.

\paragraph{Reference boundary.} We take the Lagrangian subgroup ${\cal L}_0=\{(Q,-Q)\}$. The symmetry lines ${\cal C}/{\cal L}_0\cong\mathbb Z_{12}$ are generated by the class of $(1,0)$, whose representatives have spin $1/24$ mod $1/12$. This is a $\mathbb Z_{12}$ symmetry with anomaly $6\in H^3(\mathbb Z_{12},U(1))=\mathbb Z_{12}$, the same as that of the chiral $\mathbb{Z}_{12}\subset U(1)$ symmetry of the compact boson at radius $R=2\sqrt{6}$. In terms of the two factors:
\begin{itemize}
\item ${\cal L}_0\cap{\cal C}_{\rm odd}=\langle m\rangle$, so the $\mathbb Z_3$ part of the symmetry is generated by the line of $e$ and is anomaly free.
\item ${\cal L}_0\cap{\cal C}_4=\{(3a,-3a)\}$, so the $\mathbb Z_4$ part is generated by the class of $(3,0)$, whose representatives have spin $1/8$ mod $1/4$. This is a $\mathbb Z_4$ symmetry with anomaly $2\in H^3(\mathbb Z_4,U(1))=\mathbb Z_4$. Since $(3,3)=2\cdot(3,0)$ mod ${\cal L}_0$ and $(6,6)\in{\cal L}_0$, the line of the condensed anyon $(3,3)$ acts on this boundary as the $\mathbb Z_2$ subgroup of the $\mathbb Z_4$. It is anomaly free, since $(3,3)$ is a boson.
\end{itemize}
This choice is essentially forced. The factor ${\cal C}_4$ has only two Lagrangian subgroups, $\{(3a,3a)\}$ and $\{(3a,-3a)\}$, and on the first one $(3,3)$ is condensed and does not act as a symmetry line. Hence the $\mathbb Z_4$ symmetry is necessarily anomalous.

\paragraph{Hilbert space and symmetry lines.} On every integer site $j$ of a periodic chain of $L$ unit cells, we place a qutrit with clock operators $X_j,Z_j$, $Z_jX_j=\omega X_jZ_j$, $\omega=e^{2\pi i/3}$. In addition, we place a four-state clock on every site $a\in\frac12\mathbb Z$, i.e., two per unit cell, with basis $|n_a\rangle$, $n_a\in\mathbb Z_4$, and operators ${\cal X}_a|n_a\rangle=|n_a+1\rangle$, ${\cal Z}_a|n_a\rangle=i^{n_a}|n_a\rangle$. Two clocks per unit cell are needed so that the clocks have a translation $T_{1/2}$ by half a unit cell: the non-invertible symmetry below acts on the clocks by $T_{1/2}$, because its square is the translation by one unit cell. For the $\mathbb Z_3$ toric code factor we take, in the notation of Section~\ref{sec:order4-chain},
\begin{equation}
M_j=Z_j^\dagger Z_{j+1}~,\qquad E_j=X_j~,\qquad \eta_e=\prod_j X_j~,
\end{equation}
which carry the anyon labels $m$ and $e$. For the factor ${\cal C}_4$, let $[k]_4\in\{0,1,2,3\}$ denote the residue of $k$ mod $4$, and let
\begin{equation}
W=\frac14\sum_a\,[n_{a+\frac12}-n_a]_4\ \in\mathbb Z
\end{equation}
be the winding number of a clock configuration. The $\mathbb Z_4$ symmetry is generated by
\begin{equation}\label{eq:Z12-U}
\zeta=(-1)^W\prod_a{\cal X}_a~,\qquad (-1)^W=\prod_a\exp\Big(\frac{i\pi}{4}\,[n_{a+\frac12}-n_a]_4\Big)~,
\end{equation}
which is a product of on-site shifts and commuting two-site gates, but is not on-site. It obeys
\begin{equation}
\zeta^4=1~,\qquad \zeta^2=\prod_a{\cal X}_a^2\equiv\eta~.
\end{equation}
The $\mathbb Z_2$ subgroup generated by $\eta$ is on-site: it is the symmetry line of $(3,3)$. The anomaly of $\zeta$ can be seen as follows. The shift $\prod_a{\cal X}_a$ and the winding symmetry $e^{2\pi iW/4}$ are the $\mathbb Z_4$ analogues of the momentum and winding symmetries of the compact boson, and they have the standard mixed anomaly: in the sector twisted by the shift, $n_{a+L}=n_a+1$, the winding number is fractional, $W\in\mathbb Z+\frac14$. Since $\zeta$ is the product of the shift with the square of the winding symmetry, its anomaly is $2$ mod $4$. The full $\mathbb Z_{12}$ symmetry is generated by $\eta_e\zeta$.

Local operators that commute with $\zeta$ include
\begin{equation}\label{eq:Z12-local-ops}
B_a={\cal Z}_a^\dagger{\cal Z}_{a+\frac12}~,\qquad K_a={\cal X}_a\,\frac{1+\Omega_a}{2}~,\qquad O_a={\cal Z}_a^2\,{\cal X}_a\,\frac{1-\Omega_a}{2}~,\qquad \Omega_a\equiv{\cal X}_a^\dagger(-1)^W{\cal X}_a(-1)^W~.
\end{equation}
Here $\Omega_a=\pm1$ is a diagonal operator on the three clocks at $a-\frac12,a,a+\frac12$, equal to $-1$ on the configurations for which the shift ${\cal X}_a$ changes the winding number. Thus $K_a$ is a shift that preserves the winding number, and it commutes with the shift and the winding symmetry separately, as does $B_a$. The operator $O_a$ changes the winding number by one and is odd under both $\prod_a{\cal X}_a$ and $(-1)^W$, so it commutes only with their product $\zeta$. The same dressing applies to the double shift,
\begin{equation}\label{eq:Z12-local-ops-2}
K^{(2)}_a={\cal X}_a^2\,\frac{1+\Omega^{(2)}_a}{2}~,\qquad O^{(2)}_a={\cal Z}_a^2\,{\cal X}_a^2\,\frac{1-\Omega^{(2)}_a}{2}~,\qquad \Omega^{(2)}_a\equiv{\cal X}_a^{\dagger2}(-1)^W{\cal X}_a^2(-1)^W~,
\end{equation}
which are Hermitian and commute with $\zeta$.

\paragraph{Non-invertible symmetry.} With the notation $O\mapsto O'\Leftrightarrow\mathsf D_gO=O'\mathsf D_g$ of Section~\ref{sec:order4-chain}, the action of $\mathsf D_g$ is
\begin{equation}\label{eq:Z12-rules}
E_j\mapsto M_j^\dagger~,\qquad M_j\mapsto E_{j+1}^\dagger~,\qquad {\cal O}_a\mapsto{\cal O}_{a+\frac12}~,
\end{equation}
where ${\cal O}_a$ is any operator of the clocks. On the qutrits this is the $\mathbb Z_3$ Kramers-Wannier duality composed with charge conjugation, in agreement with $e\mapsto\bar m$, $m\mapsto\bar e$. On the clocks it is the translation $T_{1/2}$ by half a unit cell, so that $g$, which is $\mathsf D_g$ modulo translations, acts trivially on ${\cal C}_4$. Explicitly, $\mathsf D_g=\mathsf D_3\otimes T_{1/2}$ with
\begin{equation}
\langle\{n'_j\}|\,\mathsf D_3\,|\{n_j\}\rangle=3^{-L/2}\,\omega^{\sum_j n'_j(n_j-n_{j-1})}~,
\end{equation}
where $n_j,n'_j\in\mathbb Z_3$ label the eigenstates of $Z_j$. The half translation is what allows local couplings between the two factors: two applications of \eqref{eq:Z12-rules} translate the qutrit operators by one site, so a clock operator can multiply them in a local symmetric term only if it is translated as well. The fusion rules are
\begin{equation}\label{eq:Z12-fusion}
\mathsf D_g^\dagger\mathsf D_g=\mathsf D_g\mathsf D_g^\dagger=1+\eta_e+\eta_e^2~,\qquad \mathsf D_g^2=(1+\eta_e+\eta_e^2)\,T~,
\end{equation}
where $T$ is the translation by one unit cell, and $\mathsf D_g$ commutes with $\zeta$ and $\eta_e$. This agrees with Section~\ref{sec:fusion}: $g({\cal L}_0)=\{(5Q,-Q)\}$ intersects ${\cal L}_0$ in $\{(3a,-3a)\}$, and its remaining anyons give the three lines $1,\eta_e,\eta_e^2$. As for the Kramers-Wannier duality, and unlike for the order-four chain, $\mathsf D_g^2$ is already proportional to a translation.

\paragraph{Hamiltonian.} Summing over orbits of \eqref{eq:Z12-rules}, we consider
\ie\label{eq:Z12-H}
H_{\mathbb Z_{12}}=&-\sum_j\Big(\alpha\,E_j+\alpha\,M_j^\dagger+\text{h.c.}\Big)+\mu\sum_j\Big(\hat E_j\hat M_{j+1}+\hat M_j\hat E_{j+2}\Big)\\
&-\sum_a\Big[J\big(B_a+B_a^\dagger\big)+J'B_a^2+h\big(K_a+K_a^\dagger\big)+\kappa\big(O_a+O_a^\dagger\big)+h_2K^{(2)}_a+\kappa_2O^{(2)}_a\Big]\\
&-\sum_j\Big(\lambda\,E_j\,A_j+\lambda\,M_j^\dagger\,A_{j+\frac12}+\text{h.c.}\Big)~,
\fe
with $\hat E_j=E_j+E_j^\dagger$, $\hat M_j=M_j+M_j^\dagger$, $A_a=B_a+B_a^\dagger$, complex $\alpha,\lambda$ and real $\mu,J,J',h,\kappa,h_2,\kappa_2$. The three lines are, in turn, the qutrits, the clocks, and a coupling between them:
\begin{itemize}
\item The term with $\alpha$ is the $\mathbb Z_3$ chiral clock chain on its self-dual line, which for real $\alpha$ is the critical three-state Potts chain. The term with $\mu$ is the $\mathbb Z_3$ analogue of the self-dual deformation of the Ising chain in \cite{OBrien:2017wmx}. It drives the qutrits into a gapped phase.
\item The clock terms form a $\mathbb Z_4$ clock chain whose shift terms are dressed so that they commute with the anomalous symmetry \eqref{eq:Z12-U}. For $\kappa\neq0$ or $\kappa_2\neq0$ the shift and the winding symmetry are not preserved separately, only $\zeta$ is.
\item The term with $\lambda$ is the orbit of $E_jA_j$. It is symmetric only because $\mathsf D_g$ translates the clocks by half a unit cell.
\end{itemize}
The Hamiltonian \eqref{eq:Z12-H} commutes with $\mathsf D_g$, $\zeta$ and $\eta_e$, and further symmetric terms are obtained from the orbits of other products of the operators above. Like the order-four chain, it is not a sum of commuting projectors. We verified the symmetry relations of this subsection to machine precision for generic couplings: $\zeta^4=1$ and $[H_{\mathbb Z_{12}},\zeta]=0$ for $L\le3$, \eqref{eq:Z12-rules} and \eqref{eq:Z12-fusion} for $L\le6$, and $[H_{\mathbb Z_{12}},\mathsf D_g]=0$ with $\lambda\neq0$ for $L\le3$. Without the half translation, the coupling term does not commute with $\mathsf D_g$.

\paragraph{Dynamical consequence.} The anyon theory ${\cal C}$ has four Lagrangian subgroups, the products of $\langle e\rangle$ or $\langle m\rangle$ with $\{(3a,3a)\}$ or $\{(3a,-3a)\}$, and none of them is $g$-invariant. By Theorem~\ref{thm:Z12}, for any values of the couplings, and for any further deformation that commutes with $\mathsf D_g$ and the symmetry lines, the chain \eqref{eq:Z12-H} is gapless or spontaneously breaks $\mathsf D_g$. The symmetry TFT also predicts the gapped phases. They are labeled by the orbits $\{{\cal L},g({\cal L})\}$, and on a ring the number of ground states is $|{\cal L}_0\cap{\cal L}|+|{\cal L}_0\cap g({\cal L})|$, as for the order-four chain. There are two orbits:
\begin{itemize}
\item ${\cal L}\cap{\cal C}_4=\{(3a,-3a)\}$, with $12+4=16$ ground states. The clocks have four vacua with $\zeta=1,i,-1,-i$, i.e., $\zeta$ is completely broken.
\item ${\cal L}\cap{\cal C}_4=\{(3a,3a)\}$, with $6+2=8$ ground states. The clocks have two vacua with $\zeta=\pm1$, i.e., $\zeta$ is broken to $\eta$.
\end{itemize}
In both cases the qutrits have four vacua: three $\mathbb Z_3$-ordered ones, on which $m$ condenses, and a disordered one, on which $e$ condenses, with $\eta_e$ charges $0,1,2$ and $0$. They coexist as at a first-order transition, and $\mathsf D_g$ makes them degenerate: by \eqref{eq:Z12-rules} it exchanges $\langle E_j\rangle$ and $\langle M_j^\dagger\rangle$ and translates the clocks by half a unit cell. The two factors thus play different roles. The anomaly of $\zeta$ alone forbids a unique gapped ground state of the clocks, but it allows the two patterns above. It is the $\mathbb Z_3$ factor that excludes the gapped phases with $\mathsf D_g$ unbroken.

\begin{figure}[t]
\centering
\includegraphics[width=\linewidth]{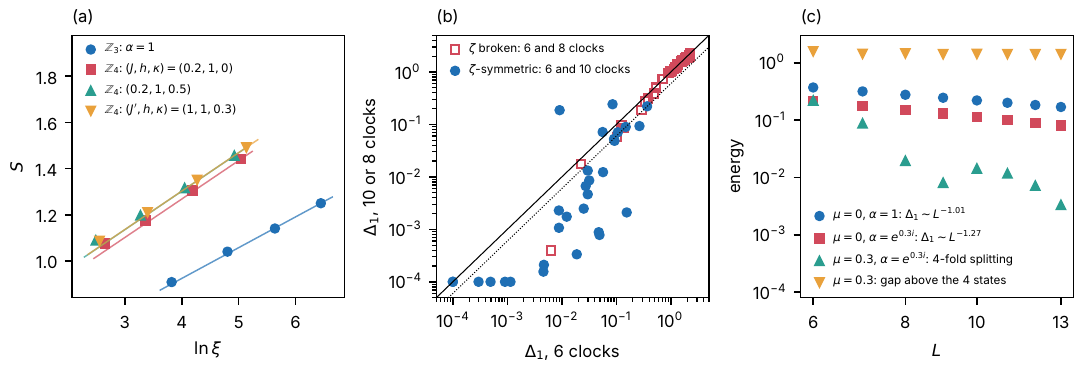}
\caption{Numerical tests of the chain \eqref{eq:Z12-H}. (a) Entanglement entropy versus the logarithm of the correlation length from iDMRG at $\chi=16,\dots,128$, for the qutrits and for the clocks at three points of the gapless regime. The lines have slope $c/6$ with $c=\frac45$ for the qutrits and $c=1$ for the clocks. (b) First gap of the clock Hamiltonian on rings, at $30$ random couplings. Circles: $\zeta$-symmetric couplings, $10$ versus $6$ clocks. Squares: the same couplings with the $\zeta$-breaking term $-\sum_a({\cal X}_a+\text{h.c.})$, $8$ versus $6$ clocks. Gaps below $10^{-4}$ are drawn at $10^{-4}$. The solid line is the diagonal, the dotted line is the ratio $0.6$ of a gap closing as the inverse length. (c) Rings of $L$ qutrits. On the self-dual line $\mu=0$ the first gap closes as a power of $L$. At $\mu=0.3$, $\alpha=e^{0.3i}$, the splitting of the four ground states decreases with $L$, while the gap above them stays at $1.4$.}
\label{fig:Z12-dynamics}
\end{figure}

\paragraph{Numerical checks.} We tested these predictions with exact diagonalization on rings of up to $13$ qutrits or $10$ clocks, and with iDMRG at bond dimension $\chi\le128$, with unit cells of two or six qutrits, of four clocks, or of two unit cells of the coupled chain. We found no gapped state with $\mathsf D_g$ unbroken, and no unique gapped ground state of the clocks. As for the order-four chain, the points we could resolve fall into the two allowed classes (Fig.~\ref{fig:Z12-dynamics} and Table~\ref{tab:Z12-vacua}).
\begin{itemize}
\item \emph{Gapless.} For the qutrits at $\alpha=1$, $\mu=0$, the entanglement entropy grows with the correlation length as $S=\frac c6\ln\xi$ with $c=0.81$ between $\chi=64$ and $128$, where $\xi$ reaches $630$ sites. This is consistent with the three-state Potts value $c=\frac45$, and $\langle E_j\rangle=0.610$ and $\langle M_j^\dagger\rangle=0.608$ approach each other, as they must if $\mathsf D_g$ is unbroken. At $\alpha=e^{0.3i}$, where the chain is chiral, iDMRG does not converge for $\chi\ge64$; on rings the gap closes as $L^{-1.27}$ for $9\le L\le13$, compared with $L^{-1.01}$ at $\alpha=1$. For the clocks at $(J,h,\kappa)=(0.2,1,0)$ and $(0.2,1,0.5)$, and at $(J',h,\kappa)=(1,1,0.3)$, we find $c=0.96$--$0.97$, with $\xi$ growing to $140$--$170$ sites and $\langle{\cal Z}_a\rangle=\langle{\cal Z}_a^2\rangle=0$. The clocks form a $c=1$ liquid, as expected for a lattice version of the compact boson, whose chiral symmetry has the anomaly of $\zeta$. With the coupling $\lambda=0.3\,e^{0.5i}$ between gapless qutrits ($\alpha=1$, $\mu=0$) and ordered clocks, $(J,h,\kappa)=(1,0.3,0.2)$, the correlation length keeps growing, from $18$ to $170$ unit cells between $\chi=16$ and $64$, and $\langle E_j\rangle=0.610$ and $\langle M_j^\dagger\rangle=0.605$ approach each other; at this bond dimension we cannot tell a critical state from a weakly first-order one, and both are allowed. With both factors gapless and coupled, iDMRG did not converge for $\chi\le48$, and we draw no conclusion there.
\item \emph{Gapped with $\mathsf D_g$ spontaneously broken.} For $0.2\le\mu\le0.7$ the qutrits are gapped, with a correlation length between one and four sites, while at $\mu=0.1$ they are still gapless. At $\mu=0.5,0.7$ for $\alpha=1$ and at $\mu=0.3,0.5,0.7$ for $\alpha=e^{0.3i}$, we seeded iDMRG with an ordered and with a disordered product state. This gives two vacua whose energy densities agree to $10^{-8}$, and whose values of $\langle E_j\rangle$ and $\langle M_j^\dagger\rangle$ are exchanged. On rings there are four low-lying states with $\eta_e$ charges $0,0,1,2$, as predicted; at $\alpha=e^{0.3i}$, $\mu=0.3$ and $L=13$ they lie within $0.004$ of each other, below a gap of $1.42$. For the clocks we find both predicted patterns. At $(J,h,\kappa)=(1,0.3,0.2)$ there are four ground states with $\zeta=1,i,-1,-i$ and $|\langle{\cal Z}_a\rangle|=0.995$. At $(J',J,h_2,\kappa_2,h,\kappa)=(2,0.2,1,1,0.3,0.2)$ there are two ground states with $\zeta=\pm1$, $\langle{\cal Z}_a\rangle=0$ and $\langle{\cal Z}_a^2\rangle=0.997$. On a ring of ten clocks they lie below gaps of $2.85$ and $1.22$, respectively. With the coupling $\lambda=0.3\,e^{0.5i}$ between the factors, the two qutrit vacua remain degenerate (Table~\ref{tab:Z12-vacua}). In the second clock phase the coupling dimerizes the clock bonds, and the dimerization pattern of the ordered vacuum is that of the disordered one translated by half a unit cell, as required by \eqref{eq:Z12-rules}.
\end{itemize}
As controls, we broke the symmetries explicitly, in three ways.
\begin{itemize}
\item The terms $-\delta\sum_j\hat E_j$ with $\delta=\pm0.2$, at $\alpha=e^{0.3i}$, $\mu=0.7$, and $-\lambda'\sum_j(E_jA_j+\text{h.c.})$ with $\lambda'=0.2$, at the first point of Table~\ref{tab:Z12-vacua}, preserve $\zeta$ and $\eta_e$ but break $\mathsf D_g$; the second one is the first half of the coupling orbit alone. Both seeds then converge to the same vacuum: the disordered one for $\delta>0$ and for $\lambda'>0$, and the ordered one for $\delta<0$.
\item The term $-\sum_a({\cal X}_a+\text{h.c.})$ breaks $\zeta$. At $(J,h,\kappa)=(0.2,1,0.5)$ it turns the $c=1$ liquid into a unique gapped state with $\xi\approx1.2$.
\item We drew $30$ random points on the unit sphere of the clock couplings $(J,J',h,\kappa,h_2,\kappa_2)$ (Fig.~\ref{fig:Z12-dynamics}(b)). At $27$ of them the first gap on a ring of $10$ clocks is below $0.7$ times its value for $6$ clocks, where a gap closing as the inverse length gives $0.6$, or it is below $10^{-3}$. At the other three it is not monotonic in the length, and there iDMRG gives a correlation length that keeps growing with $\chi$, to $27$--$113$ sites at $\chi=64$, with $c\approx1.0$--$1.2$ and no order parameter, i.e., the same $c=1$ liquid. With the $\zeta$-breaking term added to the same $30$ points, the gap exceeds $0.2$ and changes by less than $25\%$ between $6$ and $8$ clocks at $24$ of them.
\end{itemize}
Thus it is $\mathsf D_g$ that forbids the trivially gapped phase of the qutrits, and $\zeta$ that forbids a unique gapped ground state of the clocks.

\begin{table}[t]
\centering
\small
\renewcommand{\arraystretch}{1.2}
\begin{tabular}{@{}llccccc@{}}
\toprule
clocks & seed & energy per site & $\langle E_j\rangle$ & $\langle M_j^\dagger\rangle$ & $|\langle Z_j\rangle|$ & $\text{Re}\langle B_j\rangle$, $\text{Re}\langle B_{j+\frac12}\rangle$ \\
\midrule
$\zeta$ completely broken & ordered & $-2.36659684$ & $0.106-0.131i$ & $0.945-0.002i$ & $0.967$ & $0.994$, $0.994$\\
 & disordered & $-2.36659683$ & $0.945-0.002i$ & $0.106-0.131i$ & $0$ & $0.994$, $0.994$\\
$\zeta$ broken to $\eta$ & ordered & $-2.8555361$ & $-0.018-0.104i$ & $0.965$ & $0.981$ & $0.298$, $0.605$\\
 & disordered & $-2.8555357$ & $0.965$ & $-0.018-0.104i$ & $0$ & $0.605$, $0.298$\\
\bottomrule
\end{tabular}
\caption{Vacua of the coupled chain \eqref{eq:Z12-H} from iDMRG at $\chi=64$, at $\alpha=e^{0.3i}$, $\mu=0.3$, $\lambda=0.3\,e^{0.5i}$, with the clock couplings $(J,h,\kappa)=(1,0.3,0.2)$ (first two rows) and $(J',J,h_2,\kappa_2,h,\kappa)=(2,0.2,1,1,0.3,0.2)$ (last two rows). The energy is per site of the matrix product state, i.e., one third of the energy per unit cell. The two seeds give degenerate vacua related by \eqref{eq:Z12-rules}: $\langle E_j\rangle$ and $\langle M_j^\dagger\rangle$ are exchanged, and the clock bonds are translated by half a unit cell. In the last two rows the energies differ by $4\times10^{-7}$, which is the size of the change from $\chi=32$ to $\chi=64$.}
\label{tab:Z12-vacua}
\end{table}

\paragraph{Subsystem version.} Stack copies of the chain \eqref{eq:Z12-H} along the $y$ direction, labeled by $r$. The line of $(3,3)$ on the $r$-th chain is $\eta^{(r)}=\prod_a{\cal X}_{a,r}^2$, and we gauge the diagonal $\mathbb Z_2$ symmetry generated by $\prod_r\eta^{(r)}$, as in Section~\ref{sec:order4-chain}. Its charged local operators are ${\cal Z}_{a,r}$. The sites $(a,r)$ of the clocks form a rectangular lattice, and we introduce a qubit with Pauli operators $\hat X,\hat Z$ on every link of this lattice. The Gauss law and the flatness constraint are
\ie\label{eq:Z12-gauss}
{\cal X}_{a,r}^2\,\hat X_{a+\frac14,r}\hat X_{a-\frac14,r}\hat X_{a,r+\frac12}\hat X_{a,r-\frac12}=1~,\qquad
\hat Z_{a+\frac14,r}\hat Z_{a+\frac12,r+\frac12}\hat Z_{a+\frac14,r+1}\hat Z_{a,r+\frac12}=1~.
\fe
The qutrit operators $E_{j,r},M_{j,r}$ are neutral. The new feature, compared with Section~\ref{sec:order4-chain}, is that the symmetry $\zeta$ is not on-site, so the dressing in \eqref{eq:Z12-local-ops} has to be gauged as well. This is done by replacing the difference $n_{a+\frac12,r}-n_{a,r}$ everywhere by its covariant version: with $\hat Z=(-1)^{\hat a}$,
\ie\label{eq:Z12-min-coupling}
&B_{a,r}\ \to\ \tilde B_{a,r}={\cal Z}^\dagger_{a,r}\,\hat Z_{a+\frac14,r}\,{\cal Z}_{a+\frac12,r}~,\\
&(-1)^{W_r}\ \to\ \hat V_r=\prod_a\exp\Big(\frac{i\pi}{4}\,\big[n_{a+\frac12,r}-n_{a,r}+2\hat a_{a+\frac14,r}\big]_4\Big)~,
\fe
and the operators $\tilde K_{a,r}$, $\tilde O_{a,r}$, $\tilde K^{(2)}_{a,r}$, $\tilde O^{(2)}_{a,r}$ are defined as in \eqref{eq:Z12-local-ops} and \eqref{eq:Z12-local-ops-2} with $(-1)^W$ replaced by $\hat V_r$. The gauged Hamiltonian is
\ie\label{eq:Z12-H-sub}
H_\text{sub}=\sum_r H_{\mathbb Z_{12}}\big[E_{j,r},M_{j,r},\tilde B_{a,r},\tilde K_{a,r},\tilde O_{a,r},\tilde K^{(2)}_{a,r},\tilde O^{(2)}_{a,r}\big]~.
\fe
All its terms commute with the constraints \eqref{eq:Z12-gauss}, and on every chain they obey the same local algebra as before the gauging. Hence the rules \eqref{eq:Z12-rules}, with the half translation acting also on the link qubits, define the symmetry operator, and $H_\text{sub}$ commutes with it. The product of the Gauss law constraints over all sites gives the global relation $\prod_r\eta^{(r)}=1$ of the subsystem symmetry. The symmetry $\zeta$ of each chain becomes $\zeta_r=\hat V_r\prod_a{\cal X}_{a,r}$, which commutes with the constraints and with $H_\text{sub}$, and obeys $\zeta_r^2=\eta^{(r)}\prod_a\hat Z_{a+\frac14,r}$: its square is the line $\eta^{(r)}$ times the Wilson line of the gauge field along the chain. For two foliations, one proceeds as described at the end of Section~\ref{sec:order4-chain}.

Since the chains are coupled only through the constraints, the spectrum of $H_\text{sub}$ is the union, over the holonomies of the flat gauge field, of the spectra of the correspondingly twisted chains, restricted to $\prod_r\eta^{(r)}=1$. We checked this, together with the commutation relations above, on chains of up to five clocks with their link qubits, and for the clock part of $H_\text{sub}$ on a torus of $2\times2$ clocks with all eight link qubits. The dynamics of $H_\text{sub}$ is therefore that of the chains studied above. We have not studied deformations that couple different chains.

Since the condensed anyon $(3,3)$ is invariant under the permutation, $g(3,3)=(15,3)=(3,3)$, the permutation survives the gauging as an invertible symmetry of the symmetry TFT (Theorem~\ref{thm:1-fol-sym-preserve}). The model \eqref{eq:Z12-H-sub} therefore has an anyonic non-invertible subsystem symmetry, and by Theorem~\ref{thm:Z12} every phase of this model, and of any symmetric deformation of it, either spontaneously breaks the symmetry or is gapless, in agreement with the numerical results above. The same construction, with $\mathbb Z_{2m+1}$ clocks in place of the qutrits, applies to $(\mathbb Z_{8m+4})_{8m+4}$ with the anyon $(2m+1,2m+1)$ condensed.

\section{Summary and Outlook}
\label{sec:outlook}

We introduced anyonic non-invertible subsystem symmetries, described them with a symmetry TFT built from a stack of anyon theories, and derived conditions under which they forbid symmetric gapped phases. Throughout, we considered symmetries that do not permute the anyons of the boundary theories. For an internal symmetry, the condition concerns the junction of a single leaf and holds for every boundary anyon theory (Lemma~\ref{lem:abelian-criterion}). With lattice isometries, only the symmetry elements that map a leaf to itself can obstruct a symmetric gapped phase (Proposition~\ref{prop:free}), and for a rotation that exchanges the two sides of the leaf we obtained the condition for Abelian boundary theories (Lemma~\ref{lem:rotation}); rotations of higher order act through their powers that are $180^\circ$ rotations (Corollary~\ref{cor:rotations}).

We tested these constraints in explicit lattice models: the order-four chain, the $(\mathbb Z_{12})_{12}$ chain, and the 2+1d model with the crystalline order-four symmetry. In every case, the numerical results agree with the predictions of the symmetry TFT, and both alternatives left by an obstruction are realized: the chains have gapless regimes in which the non-invertible symmetry is unbroken, for the order-four chain with a central charge close to $c=1$, and gapped phases in which it is spontaneously broken. The most discriminating tests are not the failures to find a symmetric gapped state, but the action of the symmetry on the vacua of the gapped phases. Vacua obtained from different initial states are degenerate, their order parameters are related by the rules of the non-invertible symmetry operator (Tables~\ref{tab:order4-vacua} and~\ref{tab:Z12-vacua}), and in the partially broken clock phase the dimerization pattern is shifted by half a unit cell, as the symmetry requires. These tests do not depend on whether the points of the order-four chain with a broken symmetry and a growing correlation length are gapless, which our numerics leave open.

There are several future directions we would like to pursue:
\begin{itemize}
    \item Generalize the construction to higher dimensions.
    Given a TFT enriched with a symmetry (such as a symmetry of a $G$ gauge theory \cite{Barkeshli:2022edm}), one can stack copies of it and condense excitations neutral under the symmetry to construct the symmetry TFT for a non-invertible subsystem symmetry.

    For example, in 3+1d $G$ gauge theory, we can consider symmetries from automorphism of the gauge groups \cite{Hsin:2025zgn}. Then stacking the gauge theory and condensing excitations invariant under the automorphism gives rise to symmetry TFT for non-invertible subsystem symmetry in 3+1d.

    In higher dimensions, 4D toric code has $SL(2,\mathbb{Z}_2)$ loop-permutation symmetry (e.g. \cite{Gaiotto:2014kfa,Chen:2021xuc}), which can play a similar role as the anyon permutation symmetry here. They give rise to non-invertible subsystem symmetry in 4+1d.

    \item Generalize the symmetry to the case where the condensed anyons form a general condensable algebra that might involve non-Abelian anyons.
    This would go beyond $p$-string condensation.

    \item There are condensable algebras ${\cal A}=\oplus_i n_i a_i$ that share the same anyons $a_i$ and integer coefficients $n_i$, but different multiplication laws ${\cal A}\times {\cal A}\rightarrow {\cal A}$ \cite{Kobayashi:2025ykb,Kobayashi:2025pxs,Gai:2026hjk}. It can be interesting to explore how such difference in the condensable algebra affects the non-invertible subsystem symmetries and dynamical consequences.

    \item Understand better the general case when the permutation does not preserve the condensed anyons.
    \item Justify or relax the assumptions of Section~\ref{sec:dynwolatticesymmetry}, in particular that every gapped boundary of the stack is built from boundary anyon theories and junctions as in Figs.~\ref{fig:gappedboundary} and \ref{fig:gappedboundary2foliation}. It would also be interesting to study junctions with non-Abelian boundary theories that are invariant only when the permutation is combined with an action on the boundary anyons (footnote~\ref{fn:ising-junction}), and to extend Lemma~\ref{lem:rotation} to reflections and to non-Abelian boundary theories.
    \item Study the 2+1d models of the coupled-wire construction beyond the gauged stacks of Sections~\ref{sec:order4-chain} and~\ref{sec:U1_12example}, whose dynamics is that of the 1+1d chains. Couplings between the chains that preserve the subsystem symmetry would give gapless lattice models with anyonic non-invertible subsystem symmetries whose dynamics is not that of decoupled chains, and similarly in higher dimensions. The simplest candidate, the electric term of the gauge field, is not symmetric (Section~\ref{sec:order4-chain}), and whether the model deformed by it acquires a non-invertible subsystem symmetry of its own, as the plaquette Ising model does, is open.
    \item Identify the critical theory of the gapless, $\mathsf D_g$-symmetric regime of the order-four chain of Section~\ref{sec:order4-chain}, for which we find $c\approx1$ and a low-lying spectrum reminiscent of the Ashkin-Teller critical line, and determine the extent of this regime and the nature of its transitions into the phases where $\mathsf D_g$ is spontaneously broken. Relatedly, understand in general when the lattice relation $\mathsf D_g^4\propto T$ doubles the ground-state degeneracy predicted by the symmetry TFT, as happens at one of the two gapped points found there. Similarly, for the $(\mathbb Z_{12})_{12}$ chain of Section~\ref{sec:U1_12example}, identify the critical theory on the chiral self-dual line of the qutrits and the transition between the $c=1$ liquid of the clocks and their ordered phases, and determine the fate of the coupled chain when both factors are gapless, which our numerics did not resolve.
    \item Find a lattice realization of the crystalline symmetry $gR_{90^\circ}$ in which the fourth power of the symmetry operator is trivial or a lattice translation. In the model of Section~\ref{sec:order4-crystalline-lattice} it is not, and as a result the symmetry forbids any term that couples the two foliations directly.
    \item Understand the fusion algebra, such as the associators, of the anyonic non-invertible subsystem symmetries. For example, they should be understood from the counterparts in the 1+1d/2+1d story \cite{Zhang:2023wlu}.

\end{itemize}

\section*{Acknowledgments}

P.G. is supported by the Simons Collaboration on Global Categorical
Symmetries and the Perimeter Institute for Theoretical Physics. P.-S.H. is supported by the Department of Mathematics, King's College London. Research at Perimeter Institute is supported in part by the Government of Canada through the Department of Innovation, Science and Economic Development and by the Province of Ontario through the Ministry of Colleges and Universities.

We used Claude (Anthropic) and ChatGPT (OpenAI) to help edit the manuscript, draft parts of the text and figures, and perform numerical and symbolic checks. The authors reviewed all of the content and take full responsibility for it.

\appendix

\section{The Kramers-Wannier subsystem duality}
\label{app:KW}

The Kramers-Wannier subsystem duality symmetry of the plaquette Ising model \cite{Cao:2023doz,ParayilMana:2024txy,Spieler:2024fby} motivated this work, but it does not fit into the sandwich construction of the main text. Its symmetry TFT is a stack of toric codes with the diagonal $m$ condensed, and the electromagnetic duality, which gives rise to the Kramers-Wannier duality, does not preserve the condensed boson. As a result, the residual symmetry after condensation (Appendix~\ref{app:KW-residual}) is not of the form considered in Section~\ref{sec:anyonsymmetry}; for two foliations it requires in addition a half-translation of the lattice. We collect the related discussion in this appendix, both because it connects to the existing literature and because the lattice models of Appendix~\ref{sec:ex-symtft-em-TC} are also those of the order-four example in Sections~\ref{sec:order4-symtft} and \ref{sec:order4-chain}.

\subsection{The 1+1d Ising model, its symmetry TFT, and the subsystem version}
\label{app:ising}
\label{app:KW-symtft}

The simplest example of a 1+1d lattice model with non-invertible symmetry is the transverse field Ising model given by the Hamiltonian
\ie
H_\text{Is} = - \sum_i (J Z_i Z_{i+1} + h X_i)~,
\fe
where $i$ labels the sites of a 1d spatial periodic chain, and $Z_i,X_i$ are Pauli operators acting on the qubit at that site. This model is invariant under $\mathbb Z_2$ spin-flip symmetry generated by $\eta = \prod_i X_i$ and lattice translations (and also parity, but we ignore it). The phase diagram is well understood \cite{Pfeuty:1970qrn}:
when $J>h$, the $\mathbb Z_2$ symmetry is spontaneously broken leading to two ground states, whereas when $J<h$, there is a unique ground state preserving the symmetry. The two phases are separated by a second-order transition at $J=h$ described by the 2d Ising CFT with $c=1/2$.

When $J=h$, in addition to the above symmetries, this model enjoys a non-invertible Kramers-Wannier (KW) duality symmetry, generated by the non-invertible operator $\mathsf D$ that satisfies \cite{Seiberg:2023cdc,Seiberg:2024gek,Shao:2023gho}
\ie
&\mathsf D X_i = Z_i Z_{i+1} \mathsf D~,\qquad \mathsf D Z_i Z_{i+1} = X_{i+1} \mathsf D~,\\
&\mathsf D \eta = \eta \mathsf D = \mathsf D~,\qquad \mathsf D T = T \mathsf D~,\qquad \mathsf D^2 = T(1+\eta)~.
\fe
For an explicit representation of $\mathsf D$, we refer the reader to \cite{Seiberg:2024gek,Shao:2023gho}.

The symmetry TFT for the 1+1d Ising model is the 2+1d $\mathbb Z_2$ gauge theory \cite{Ji:2019jhk,Gaiotto:2020iye,Kaidi:2022cpf}, which describes the low energy phase of the toric code. The anyons of this theory are $\{1,e,m,f = em\}$, where $e$ and $m$, both bosons, braid nontrivially so that $f$ is a fermion. There are two (simple) gapped boundaries of this theory, one associated with condensing the $e$ anyon, and the other with condensing the $m$ anyon. In the former case, the $m$ anyon acts nontrivially on the boundary and generates a $\mathbb Z_2$ 0-form symmetry, associated with $\eta$ above. On the other hand, the $e$ anyon can end on the boundary, and the endpoint corresponds to the local operator charged under the $\mathbb Z_2$ symmetry, associated with $Z_i$ above. Their roles are exchanged for the $m$-condensing boundary.

Let us condense $e$ anyon on the topological boundary in the sandwich picture of the symmetry TFT. If we condense the $e$ anyon on the physical boundary too, the resulting model is the 1+1d $\mathbb Z_2$ gauge theory that describes the ferromagnetic phase ($J>h$)  of the 1+1d Ising model. On the other hand, if we condense the $m$ anyon on the physical boundary, the resulting model is the trivial theory that describes the paramagnetic phase ($J<h$) of the 1+1d Ising model. Alternatively, we can keep the physical boundary fixed, with the $e$ anyon condensed. Then, changing the topological boundary from $e$-condensing to $m$-condensing corresponds to gauging the $\mathbb Z_2$ 0-form symmetry of the 1+1d Ising model. Once again, under this operation, the phase changes from ferromagnetic to paramagnetic.

There is another way to think about changing the boundary. The toric code also has a 0-form symmetry, the electromagnetic duality symmetry, that exchanges the $e$ and $m$ anyons, leaving the $f$ anyon fixed. This is an example of an anyon permutation symmetry. Let us denote the corresponding defect as $\mathcal D$. Taking $\mathcal D$ to be parallel to the boundary and fusing it with the boundary changes an $e$-condensing boundary to an $m$-condensing and vice versa. In other words, fusing with $\mathcal D$ implements the gauging of $\mathbb Z_2$ 0-form symmetry of the 1+1d Ising model. More importantly, neither of the simple gapped boundaries is preserved under this operation.

Consider the junction of $\mathcal D$ with the boundary. In general, this corresponds to an interface in the boundary theory between two different 1+1d theories related by gauging a $\mathbb Z_2$ 0-form symmetry. For example, if the theory on one side corresponds to an $e$-condensing boundary, then the theory on the other side corresponds to an $m$-condensing boundary. However, if the boundary is invariant under $\mathcal D$, then the above junction realizes the KW duality defect.

Since neither (simple) boundary is preserved by $\mathcal D$, there is no $\mathcal D$-symmetry preserving gapped boundary of the toric code.\footnote{A direct sum of the $e$ and $m$ condensing boundaries is preserved by $\mathcal D$, but this corresponds to a spontaneously broken KW duality symmetry. Such a phase must have three-fold degeneracy \cite{Seiberg:2024gek}.
} In 1+1d, this corresponds to the statement that either the KW duality symmetry is spontaneously broken, or the model is gapless \cite{Zhang:2023wlu,Choi:2023xjw,Seiberg:2024gek}.

Similarly, the Kramers-Wannier duality subsystem symmetry \cite{Cao:2023doz,ParayilMana:2024txy} is described by a symmetry TFT in 3+1d: a stack of 2+1d toric codes enriched with the electromagnetic duality, in which we also gauge the 1-form symmetry generated by the surface operator made from the $m$ string operators of all the layers \cite{Cao:2023rrb,Vijay:2016phm}.

\subsection{Fusion rules}
\label{app:KW-fusion}

Consider the electromagnetic duality symmetry in the 2d toric code. The symmetry can be implemented by a constant depth circuit in 2d. On the boundary the electromagnetic duality symmetry gives rise to Kramers-Wannier duality. Now, let us take a stack of the whole 1d--2d setting, and condense the diagonal $m$ particle in the bulk. The 2d electromagnetic duality corresponds to 1d Kramers-Wannier duality, and the diagonal electromagnetic duality for all the 2d layers corresponds to the diagonal Kramers-Wannier duality for all 1d layers. Before condensing $m$, the symmetry has the fusion rule
\begin{equation}
    \Big(\prod_i \mathsf D_i \Big)\times \Big(\prod_i \mathsf D_i \Big)=\prod_i (1+\eta_i)T_i ~,
\end{equation}
where $i$ labels the layers, $\mathsf D_i$ is the Kramers-Wannier duality operator of the $i$-th chain (Appendix~\ref{app:ising}), and $T_i$ is the lattice translation of that chain.
After condensing the diagonal $m$ particle, the surface operator built from the $m$ string operators on all layers becomes trivial. On the reference boundary, where $e$ is condensed, the $m$ string operator on the $i$-th layer becomes the $\mathbb Z_2$ symmetry $\eta_i$ of the $i$-th chain, so the condensation imposes the global relation
\begin{equation}\label{eq:KW-global-relation}
    \prod_i \eta_i = 1 \quad\text{(one foliation)}~,\qquad
    \prod_i \eta^x_i = \prod_j \eta^y_j \quad\text{(two foliations)}~.
\end{equation}
The fusion rule of the Kramers-Wannier subsystem duality operator $\mathsf D_\text{sub}$ follows from the one above by imposing \eqref{eq:KW-global-relation}. Expanding $\prod_i(1+\eta_i)$ as a sum over subsets $I$ of layers of $\prod_{i\in I}\eta_i$, the relation identifies the term for $I$ with the term for its complement, so every distinct operator appears twice. Normalizing accordingly, we find
\begin{equation}\label{eq:KW-sub-fusion}
    \mathsf D_\text{sub}\times \mathsf D_\text{sub} = \frac12 \prod_i (1+\eta_i)\,T_i \quad\text{(one foliation)}~,\qquad
    \mathsf D_\text{sub}\times \mathsf D_\text{sub} = \frac12 \prod_i (1+\eta^x_i)\prod_j (1+\eta^y_j)\, \prod_k T_k \quad\text{(two foliations)}~,
\end{equation}
where in the second equation $k$ runs over the layers of both foliations. For two foliations, this reproduces the fusion rule \eqref{eq:Dsub-fusion} of the subsystem Kramers-Wannier duality of the plaquette Ising model discussed in Appendix~\ref{sec:plaquette-ising}, where the translations of the individual layers combine into the diagonal translation $T_{1,1}$.

\subsection{Residual symmetries after condensing \texorpdfstring{$m$}{m}}
\label{app:KW-residual}

The following two examples illustrate the case of Section~\ref{sec:1-fol-symtft} in which the permutation does not preserve ${\cal A}$, for one foliation.

\begin{figure}[t]
    \centering
    \includegraphics[width=\linewidth]{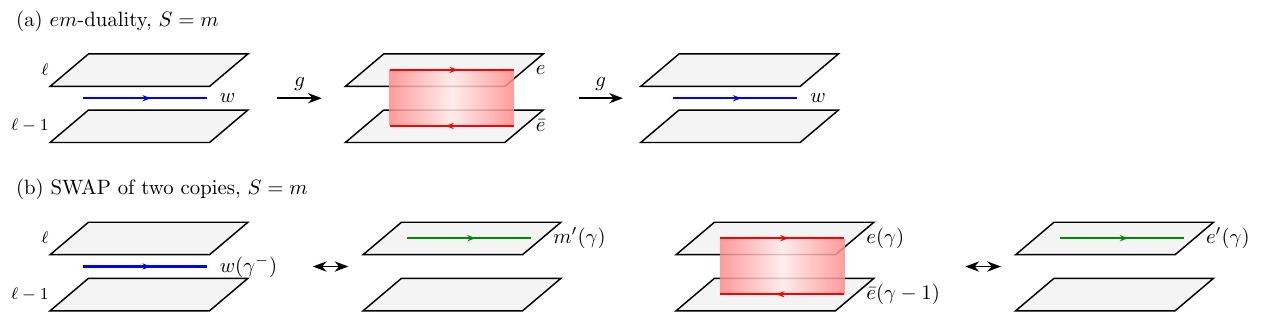}
    \caption{Residual anyon permutation symmetries after condensing $S=m$ in a one-foliated stack of $\mathbb Z_N$ toric codes; $\ell$ and $\ell-1$ label adjacent layers. (a) The electromagnetic duality, denoted by $g$ in the figure, exchanges the bulk line $w$ (blue) between the layers with the strip operator $e\cdots\bar e$ (red). (b) For two copies of the toric code per layer, the SWAP exchanges $w(\gamma^-)$ with the genuine line $m'(\gamma)$ (green), and the strip operator $e(\gamma)\cdots\bar e(\gamma-1)$ with $e'(\gamma)$.}
    \label{fig:em-swap}
\end{figure}

\begin{enumerate}
    \item Our first example is one where the anyon $S$ that generates the 1-form symmetry $\mathcal A$ is mapped to a charged anyon. Consider the $\mathbb Z_N$ toric code on each layer whose anyon content is $\{1,e,m,f=em\}$. The anyon we want to condense is $S=m$ and the permutation of interest is the electromagnetic duality $e\leftrightarrow m$, i.e., $(Q_e,Q_m)\mapsto(Q_m,Q_e)$. In this case, the operators after condensation are generated by the bulk line operator $w$ and the strip operator $e\cdots \bar e$. Every other operator can be written in terms of these operators. Moreover, the residual electromagnetic duality after condensation exchanges $w \leftrightarrow e\cdots \bar e$, where the bulk line $w$ is in between the two adjacent layers of the strip operator $e\cdots \bar e$; see Fig.~\ref{fig:em-swap}(a). This is consistent with the braiding: $w$ and the strip braid with phase $e^{2\pi i/N}$, which is symmetric under the exchange, whereas mapping the strip to $\bar w$ would reverse it. We will discuss this symmetry in more detail in Appendix~\ref{sec:plaquette-ising}.

    \item Our next example is one where the anyon $S$ is mapped to another uncharged anyon that is not part of $\mathcal A$. Consider two copies of $\mathbb Z_N$ toric code on each layer. We use prime to refer to the anyons of the second copy. The anyon we want to condense is still $S=m$, but the permutation of interest is the SWAP that swaps the two copies: $m \leftrightarrow m'$ and $e\leftrightarrow e'$. After condensation, the operators are generated by the bulk line $w$, the strip operator $e\cdots \bar e$, and the genuine line operators $e',m'$. Naively, it may not seem like there is an invertible SWAP symmetry after condensation, but the following works: $w (\gamma^-) \leftrightarrow m'(\gamma)$ and $e(\gamma)\cdots \bar e(\gamma-1) \leftrightarrow e'(\gamma)$, where $\gamma-1$ denotes the translate of the curve $\gamma$ to the adjacent layer below it; see Fig.~\ref{fig:em-swap}(b). A different residual SWAP symmetry results if a different boson, e.g., $S=mm'$, that is preserved by the SWAP is condensed; this is discussed in Section~\ref{sec:example-swap}.
\end{enumerate}

For two foliations, the second example does not have a counterpart due to Theorem~\ref{thm:2-fol-no-go}, but the first example extends as follows. After condensing the diagonal product of $m$ anyons in the two-foliated stack of $\mathbb Z_N$ toric codes, the operators are generated by the bulk line operator $w$ and by the composite line operator $e^x\bar e^y$ at the intersection of a layer of the $x$-foliation with a layer of the $y$-foliation; see \eqref{2-fol-lineon} and Appendix~\ref{sec:ex-symtft-em-TC}. Both describe lineons that move only in the $z$ direction. The residual electromagnetic duality exchanges $w\leftrightarrow e^x\bar e^y$. Since $w$ is located in the bulk between the layers, at the center of a plaquette of the square lattice that the layers form in the $xy$ plane, while $e^x\bar e^y$ is located at a vertex of this lattice, the exchange must be accompanied by a half-translation in the $(1,1,0)$ direction. This is an instance of case (ii) of Section~\ref{sec:2-fol-symtft}. On the boundary, the half-translation is reflected in the lattice translation $T_{1,1}$ that appears in the fusion rule \eqref{eq:Dsub-fusion} of the subsystem Kramers-Wannier duality; see Appendix~\ref{sec:plaquette-ising}.

\subsection{Lattice model for the symmetry TFT}\label{sec:ex-symtft-em-TC}

Here we gauge the diagonal 1-form symmetry generated by the diagonal product of the $m$ lines of all the layers in a 3+1d stack of 2+1d toric codes. This step depends only on the line that is gauged, and not on the anyon permutation. It therefore supplies the same bulk lattice model for the Kramers-Wannier duality of Appendix~\ref{app:KW}, where the permutation is the electromagnetic duality, and for the order-four example of Section~\ref{sec:order4-symtft}, where the gauged line belongs to the first copy of the toric code and the second copy is a spectator. This is a statement about the bulk model only. The relation between the gapped boundaries of the gauged and of the ungauged bulk, which the no-go arguments use, is discussed in Section~\ref{sec:gappedboundarysymtft}.

The lattice derivations below are for qubits, i.e., for the $\mathbb Z_2$ toric code. The foliated field theory paragraphs that follow each derivation are written for the $\mathbb Z_N$ toric code, and reduce to the lattice models for $N=2$.

\subsubsection{One foliation}

Our starting point is the 3+1d stack of 2+1d toric codes. Each layer is in the $yz$ plane and the layers are stacked in the $x$ direction. Each edge along the $yz$ plane has a qubit. The Hamiltonian is
\ie
H_\text{st-TC}^\text{1-fol} = -J \sum^{yz}_f \prod_{e \in f} Z^x_e - h \sum_{v} \prod^{yz}_{e \ni v} X^x_e~,
\fe
where $v,e,f$ denote vertices, edges, and faces, and the superscript $yz$ on summation/product indicates that the faces/edges belong to the $yz$ plane.

We now gauge the 1-form symmetry generated by the diagonal $m$ anyon as follows. To do this, we introduce a new set of qubits on \emph{all} faces. The Pauli operators of these qubits are denoted with a hat. We then minimally couple them to the original qubits:
\ie
H_\text{g-st-TC}^\text{1-fol} = -J \sum^{yz}_f \hat Z_f \prod_{e \in f} Z^x_e - h \sum_{v} \prod^{yz}_{e \ni v} X^x_e~.
\fe
And finally, we impose the Gauss law on \emph{all} edges and flatness (i.e., trivial magnetic flux) on \emph{all} cubes:
\ie
&\forall e~,\qquad G_e := X^x_e \prod_{f \ni e} \hat X_f = 1~,
\\
&\forall c~,\qquad \hat F_c := \prod_{f\in c} \hat Z_f = 1~,
\fe
where, in the Gauss law operator, $X^x_e$ appears only if $e$ is in the $yz$ plane. Due to the Gauss law constraint, the vertex terms in the Hamiltonian are trivial. To see this, multiply $G_e$ over all six edges that meet at a vertex $v$, including the two edges normal to the layer. Every face that contains $v$ contains exactly two of these edges, so every $\hat X_f$ appears twice and cancels, and what remains is the product of $X^x_e$ over the four edges in the layer, which is the vertex term. Hence the vertex term equals $+1$ on the states that obey the Gauss law. (The product over the four edges in the layer alone does not suffice, since the faces normal to the layer would then appear only once.) We take the lattice to be infinite or periodic, so that every vertex has six edges.

Since we are interested only in the ground states, we can simplify the Hamiltonian to a more recognizable form. First, we can impose the Gauss law and flatness energetically by adding $G_e$ and $\hat F_c$ to the Hamiltonian. Note that the resulting Hamiltonian is commuting projector and the ground states are eigenstates of all the local terms with eigenvalues $1$.

\begin{figure}[t]
    \centering
    \includegraphics[width=0.6\linewidth]{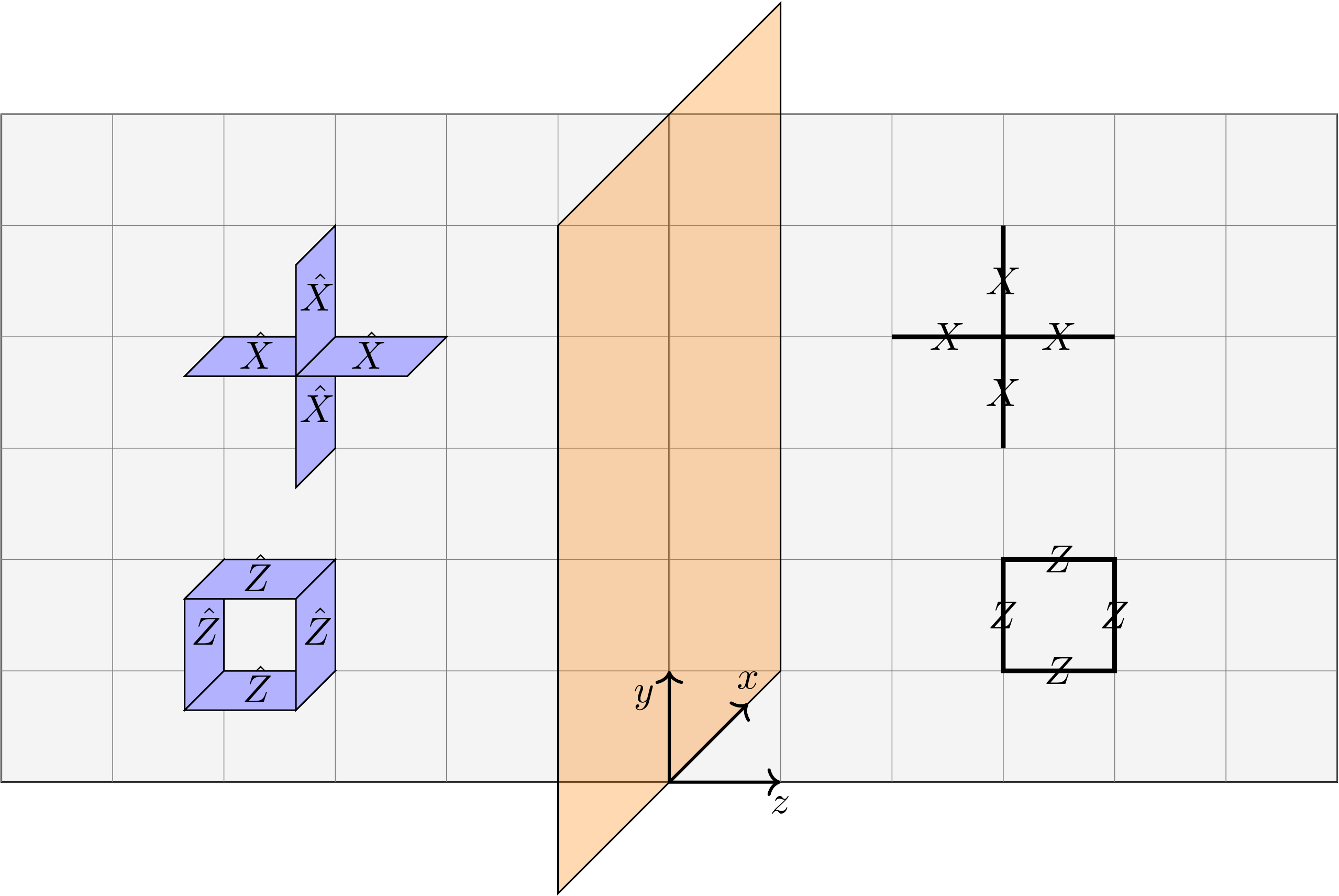}
    \caption{The local terms in the Hamiltonian before (right) and after (left) gauging the 1-form symmetry generated by the diagonal product of $m$ anyons from all layers. The orange surface represents the gauging interface and the gray surface is one of the layers. The hatted qubits on the blue plaquettes correspond to the 2-form gauge fields introduced while gauging.}
    \label{fig:1-fol-symtft}
\end{figure}

Next, for every $e$ along the $yz$ plane, we can write $X^x_e$ in terms of $\hat X_f$'s and gauge-fix $Z^x_e = 1$. Then, the minimally coupled face term gives $\hat Z_f = 1$ for all $f$ along the $yz$ plane. The only remaining terms in the Hamiltonian are the Gauss law terms $G_e$ where $e$ is orthogonal to the $yz$ plane and the magnetic flux term $\hat F_c$, which now involves only those faces that are orthogonal to the $yz$ planes. It is easy to see that this is precisely a 3+1d stack of 2+1d toric codes where the qubits live on the dual-edges along the $yz$ plane. The terms of the Hamiltonian before and after gauging are illustrated in Fig.~\ref{fig:1-fol-symtft}.

This result agrees with the continuum (foliated) field theory discussion, which we give for the $\mathbb Z_N$ toric code; the lattice derivation above is the case $N=2$. Consider the Lagrangian of the 1-foliated stack of toric codes:
\ie
\mathcal L_\text{st-TC}^\text{1-fol} = \frac{N}{2\pi} \hat A^x dA^x e^x~,
\fe
with gauge transformations
\begin{align}
    &A^x\sim A^x+\alpha^x+d\lambda^x,\quad
    \hat A^x\sim \hat A^x+ \hat\alpha^x+d\hat \lambda^x~,
\end{align}
where $\alpha^x e^x=\hat \alpha^x e^x=0$. Here, $A^x,\hat A^x$ are 1-form gauge fields on the layers. The gauge invariant operators in this theory are the Wilson lines of $A^x$ and $\hat A^x$ on the layers. They correspond to the anyons in the layers, which are planons because they are restricted to move within the layers.

The Lagrangian after coupling to a 2-form gauge field is
\ie
\mathcal L_\text{g-st-TC}^\text{1-fol} = \frac{N}{2\pi} \hat A^x (dA^x+b) e^x + \frac{N}{2\pi} a db~,
\fe
with gauge transformations
\begin{align}
    &A^x\sim A^x+\alpha^x+d\lambda^x-\lambda,\quad
    \hat A^x\sim \hat A^x+ \hat\alpha^x+d\hat \lambda^x\cr
    &b\sim b+d\lambda,\quad
    a\sim a+d\lambda'-\hat\lambda^x e^x~.
\end{align}
As discussed in Section~\ref{sec:1-fol-symtft}, the gauge invariant operators in this theory are the strip operators and the bulk line operators. (There are no genuine line operators that are not symmetry operators on the layers, and the symmetry operators decompose into two bulk line operators.) Mapping the strip operators to the $e$ anyons and the bulk line operators to the $m$ anyons of a toric code on the dual layer, i.e., between two adjacent layers, gives a one-to-one correspondence between the operators of the gauged theory and those of a stack of toric codes. The correspondence respects the braiding: the bulk line $w$ between two adjacent layers pierces the surface of $b$ of the strip operator of charge $q$ that connects these layers, which gives the phase $e^{2\pi iq/N}$ (see the proof of Theorem~\ref{thm:1-fol-sym-preserve}), the braiding of $m$ with $e^q$, while $w$ braids trivially with the strips between other pairs of layers and with the other bulk lines. A matching of operator labels alone would not show that the two theories are equivalent. The equivalence is established by the lattice reduction above, and we regard this dictionary as a consistency check on it.

\subsubsection{Two foliations}
Let us now consider the case of two foliations. Our starting point, once again, is the 3+1d stack of 2+1d toric codes, but now in two directions, $x$ and $y$. So each edge in the $yz$ plane has a qubit, denoted with the superscript $x$, and each edge in the $xz$ plane has a qubit, denoted with the superscript $y$. In particular, on edges along the $z$ direction, there are two qubits. The Hamiltonian is
\ie
H_\text{st-TC}^\text{2-fol} = -J \sum^{yz}_f \prod_{e\in f} Z^x_e - h \sum_v \prod^{yz}_{e \ni v} X^x_e -J \sum^{xz}_f \prod_{e\in f} Z^y_e - h \sum_v \prod^{xz}_{e \ni v} X^y_e~,
\fe
where the superscript on the summation/product indicates which planes the faces and edges belong to.

We now gauge the 1-form symmetry generated by the diagonal product of $m$ anyons from all layers. As for one foliation, we introduce qubits on \emph{all} plaquettes and denote their Pauli operators with hats. We then minimally couple them to the edge-qubits, ending up with the Hamiltonian
\ie
H_\text{g-st-TC}^\text{2-fol} = -J \sum^{yz}_f  \hat Z_f \prod_{e\in f} Z^x_e - h \sum_v \prod^{yz}_{e \ni v} X^x_e -J \sum^{xz}_f \hat Z_f \prod_{e\in f} Z^y_e - h \sum_v \prod^{xz}_{e \ni v} X^y_e~.
\fe
And finally, we impose the Gauss law on \emph{all} edges and flatness (i.e., trivial magnetic flux) on \emph{all} cubes:
\ie
&\forall e~,\qquad G_e := X^x_e X^y_e\prod_{f \ni e} \hat X_f = 1~,
\\
&\forall c~,\qquad \hat F_c := \prod_{f\in c} \hat Z_f = 1~,
\fe
where, in the Gauss law constraints, $X^x_e$ appears only if $e$ is along the $yz$ plane and $X^y_e$ appears only if $e$ is along the $xz$ plane (so, for instance, if $e$ is along the $z$ direction, both $X^x_e$ and $X^y_e$ appear).

\begin{figure}[t]
    \centering
    \includegraphics[width=0.86\linewidth]{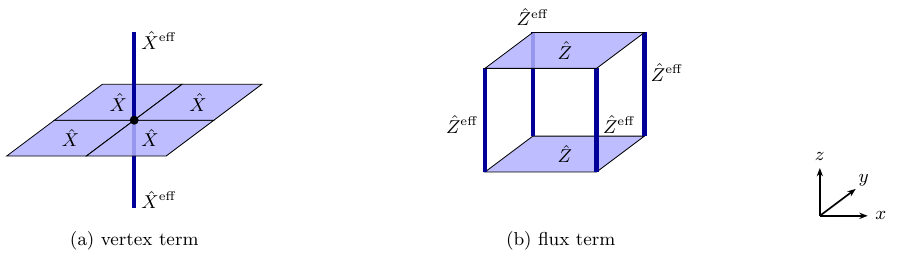}
    \caption{Local terms of the gauged two-foliated stack of toric codes, which is the anisotropic model of \cite{Shirley:2018nhn} (up to exchanging $X$ and $Z$). The qubits live on the $xy$-plaquettes (blue) and the $z$-edges (thick lines). (a) The vertex term $\prod^{xy}_{f\ni v}\hat X_f\prod^{z}_{e\ni v}\hat X^{\mathrm{eff}}_e$ acts on the four $xy$-plaquettes and two $z$-edges meeting at $v$. (b) The flux term $\prod^{xy}_{f\in c}\hat Z_f\prod^{z}_{e\in c}\hat Z^{\mathrm{eff}}_e$ acts on the two $xy$-plaquettes and four $z$-edges of the cube $c$.}
    \label{fig:anisotropic}
\end{figure}

We can equivalently add the Gauss law terms and the magnetic flux terms to the Hamiltonian without changing the ground state space. Within this subspace, we can gauge fix $Z^x_e = 1$ on $e$'s along the $yz$ plane and $Z^y_e=1$ on $e$'s along the $x$ direction. We are then left with $Z^y_e =: \hat Z^\text{eff}_e$ on $e$'s along the $z$ direction, where we defined a new effective Pauli $Z$ operator on the edges along the $z$ direction. The reason why one qubit survives on these edges is the following. An edge along $z$ carries two matter qubits, and its Gauss law operator $G_e$ flips both of them, so the relative operator $Z^x_eZ^y_e$ is gauge invariant while $Z^x_e$ and $Z^y_e$ separately are not. In the gauge $Z^x_e=1$ it is represented by $Z^y_e$. Relatedly, we can write $X^x_e$ for $e$ along the $yz$ plane and $X^y_e$ for $e$ along $x$ direction in terms of $\hat X_f$ and $X^y_e$ with $e$ along the $z$ direction. For $e$ along the $z$ direction, we define $\hat X^\text{eff}_e := X^y_e \prod_{f \ni e}^{xz} \hat X_f$, which anticommutes with $\hat Z^\text{eff}_e$ and commutes with all the minimally coupled face terms: $X^y_e$ alone anticommutes with the face terms of the two faces in the $xz$ plane that contain $e$, and the factors $\hat X_f$ on these two faces compensate for this. Then the vertex terms of the Hamiltonian reduce to
\ie
\prod^{xy}_{f \ni v} \hat X_f \prod^z_{e\ni v} \hat X^\text{eff}_e~.
\fe
On the other hand, the minimally coupled face terms along the $yz$ and $xz$ planes can be solved to write $\hat Z_f$ in terms of $\hat Z^\text{eff}_e$ alone. This results in a modified magnetic flux term
\ie
\prod^{xy}_{f \in c} \hat Z_f \prod^z_{e \in c} \hat Z^\text{eff}_e~.
\fe
In the end, we are left only with qubits on the $xy$-faces and the $z$-edges, and the resulting Hamiltonian is precisely that of the 3+1d anisotropic model of \cite[Sec.~5.7]{Shirley:2018nhn} (see also \cite{Yoshida:2013sqa}), where the anisotropic direction is the $z$ direction; its local terms are shown in Fig.~\ref{fig:anisotropic}. This model hosts two kinds of lineons that can move in the $z$ direction but not in the $xy$ direction, and pairs of adjacent lineons form planons \cite{Shirley:2018nhn}. The two lineons can be read off from the stabilizers of Fig.~\ref{fig:anisotropic}. The product of $\hat Z^\text{eff}_e$ over consecutive edges along a line in the $z$ direction commutes with the vertex terms at all the vertices in the interior of the line, which contain two of its edges, and anticommutes only with the vertex terms at its two ends. The product of $\hat X_f$ over a column of $xy$-faces stacked along the $z$ direction commutes with the flux terms of the cubes between two consecutive faces of the column, which contain two of them, and anticommutes only with the flux terms of the two cubes at its ends. Neither excitation can be moved within the $xy$ plane by a string operator: for example, $\hat Z_f$ on an $xy$-face violates the four vertex terms at its corners. The first lineon lives on the vertices of the square lattice that the layers form in the $xy$ plane, i.e., on the intersections of two orthogonal layers, and the second one at the centers of its plaquettes, i.e., in the bulk between the layers.

Let us re-derive this conclusion using continuum (foliated) field theory. Consider the Lagrangian of the 2-foliated stack of toric codes:
\ie
\mathcal L_\text{st-TC}^\text{2-fol} = \frac N{2\pi} \sum_{k=x,y}\hat A^k dA^k e^k~,
\fe
with gauge transformations
\ie
A^k \sim A^k + \alpha^k + d\lambda^k~,\quad \hat A^k \sim \hat A^k + \hat \alpha^k + d\hat \lambda^k~,
\fe
where $\alpha^k e^k = \hat \alpha^k e^k = 0$. Here, $A^k,\hat A^k$ are 1-form gauge fields on the layers orthogonal to the $k$ direction. The gauge invariant operators in this theory are the Wilson lines of $A^k$ and $\hat A^k$, i.e., the anyons in each layer, which are planons.

After coupling to the 2-form gauge field, the Lagrangian is
\ie
\mathcal L_\text{g-st-TC}^\text{2-fol} = \frac{N}{2\pi} \sum_{k=x,y} \hat A^k(dA^k+b)e^k + \frac{N}{2\pi} adb~,
\fe
with gauge transformations
\ie
&A^k \sim A^k + \alpha^k + d\lambda^k-\lambda~,\quad \hat A^k \sim \hat A^k + \hat \alpha^k + d\hat \lambda^k~,
\\
&b \sim b+d\lambda~,\quad a \sim a+ d\lambda' - \sum_{k=x,y} \hat \lambda^k e^k~.
\fe
As discussed in Section~\ref{sec:2-fol-symtft}, the gauge invariant operators in this theory are the composite line operators at the intersections of two orthogonal layers and the bulk line operators. (There are no genuine line operators that are not symmetry operators on the layers, and the symmetry operators decompose into two bulk line operators. Also, there are no strip operators that cannot be written as product of composite line operators from adjacent layers.) Both line operators correspond to lineons that can move only along the $z$ direction: the composite line operators at the intersections of the layers are the strings of $\hat Z^\text{eff}_e$ above, and the bulk line operators are the columns of $\hat X_f$. Moreover, there is a $\mathbb Z_2$ duality, the residual electromagnetic duality, that exchanges them. On the lattice (for $N=2$) it is the translation by $(\tfrac12,\tfrac12,\tfrac12)$, which maps the $xy$-faces to the edges along $z$ and vice versa, composed with the exchange of the Pauli $X$ and $Z$ operators of all the qubits. It maps the vertex term at $v$ to the flux term of the cube centered at $v+(\tfrac12,\tfrac12,\tfrac12)$. Hence it is an exact symmetry of the stabilizer Hamiltonian when the two kinds of terms have equal coefficients, and otherwise a duality that exchanges the two coefficients; in the space of ground states, where all the stabilizers equal $+1$, the coefficients do not matter. The component of this translation in the $xy$ plane is the half-translation in the $(1,1,0)$ direction of Appendix~\ref{app:KW-residual}.

\subsection{2+1d plaquette Ising model and its foliated symmetry TFT}
\label{sec:plaquette-ising}

In the same vein as the 1+1d Ising model, the 2+1d plaquette Ising model is a prototypical example with a subsystem non-invertible duality symmetry. Its Hamiltonian is given by \cite{Xu:2004cnx,Nussinov:2005pdf,Cao:2023doz}
\ie\label{eq:pIs-Ham}
H_\text{pIs} = - \sum_{i,j} (J Z_{i,j} Z_{i+1,j} Z_{i,j+1} Z_{i+1,j+1} + h X_{i,j})~,
\fe
where $(i,j)$ labels the sites of an $L_x \times L_y$ 2d periodic square lattice and $Z_{i,j},X_{i,j}$ are Pauli operators acting on the qubit at that site. It has a $\mathbb Z_2$ subsystem symmetry generated by the row and column operators $\eta^x_i = \prod_j X_{i,j}$ and $\eta^y_j = \prod_i X_{i,j}$. Note that these operators are not all independent; they satisfy $\prod_i \eta^x_i = \prod_j \eta^y_j$. This model is also invariant under lattice translations, rotations, and parity. There are two gapped phases: when $J>h$, the subsystem symmetry is spontaneously broken with $2^{L_x + L_y -1}$ ground states, whereas when $J<h$, there is a unique ground state that preserves the subsystem symmetry. Numerical studies of the dual quantum orbital compass model \cite{Nussinov:2005pdf,Orus:2009fod} suggest that the two phases are separated by a first-order transition at $J=h$.

In addition to the above symmetries, when $J=h$, the model enjoys a duality symmetry generated by the non-invertible operator $\mathsf D_\text{sub}$ that satisfies \cite{Cao:2023doz,ParayilMana:2024txy}
\ie\label{eq:Dsub-fusion}
&\mathsf D_\text{sub} X_{i,j} = Z_{i,j} Z_{i+1,j} Z_{i,j+1} Z_{i+1,j+1} \mathsf D_\text{sub}~,\qquad \mathsf D_\text{sub} Z_{i,j} Z_{i+1,j} Z_{i,j+1} Z_{i+1,j+1} = X_{i+1,j+1} \mathsf D_\text{sub}~,
\\
&\mathsf D_\text{sub} \eta^x_i = \eta^x_i \mathsf D_\text{sub} = \mathsf D_\text{sub} \eta^y_j = \eta^y_j \mathsf D_\text{sub} = \mathsf D_\text{sub}~,\qquad \mathsf D_\text{sub}^2 = \frac12\,T_{1,1}\,\prod_i (1+\eta^x_i) \prod_j (1+\eta^y_j)~,
\fe
where $T_{1,1}$ is the lattice translation by $(1,1)$. For an explicit realization of $\mathsf D_\text{sub}$, see \cite{Cao:2023doz}.

The 3+1d symmetry TFT of the $\mathbb Z_2$ subsystem symmetry has a foliated field theory description: take a stack of 2+1d toric codes in $x$ and $y$ directions and condense the diagonal product of $m$ anyons from all layers. Here, we take $z$ to be the bulk direction. As we discussed in Appendix~\ref{sec:ex-symtft-em-TC} (two foliations), the resulting theory has two kinds of operators: the bulk lineon operator $w$ and the composite lineon operator $e^x\bar e^y$ at the intersection of two layers. Moreover, there is a duality symmetry that exchanges the two kinds of lineons, up to a half-translation in the $(1,1,0)$ direction.

It was argued in \cite{Cao:2023doz} that the subsystem Kramers-Wannier duality symmetry is anomalous, in the sense that it is incompatible with a gapped phase with a unique ground state. This is consistent with the numerical evidence mentioned above that the transition of the 2+1d plaquette Ising model at $J=h$ is of first order: at such a transition, the non-invertible subsystem duality symmetry is spontaneously broken.

\subsubsection{2-foliated stack of 1+1d Ising models to the 2+1d plaquette Ising model}

Let us now relate the 2+1d plaquette Ising model to the stack of $L_x$ and $L_y$ copies of the 1+1d Ising model in the $x$ and $y$ directions. The model is defined on a 2d square lattice with two qubits at each site, where one is part of the $x$ foliation and the other is part of the $y$ foliation. We write $Z_{i,j}^x$ and $Z_{i,j}^y$ for Pauli-$Z$ operators acting on the two qubits, respectively, at the site $(i,j)$; we use similar notation for other operators. The Hamiltonian of this stack can be written as
\ie\label{eq:st-Is-Ham}
H_\text{st-Is} = -\sum_{i,j} \left( J Z_{i,j}^y Z_{i+1,j}^y + h X_{i,j}^y + J Z_{i,j}^x Z_{i,j+1}^x + h X_{i,j}^x\right)~.
\fe
Each layer has its own $\mathbb Z_2$ symmetry, generated by $\eta_i^x = \prod_j X^x_{i,j}$ or $\eta_j^y = \prod_i X^y_{i,j}$. These symmetries are independent of each other, so we refer to them as \emph{foliated $\mathbb Z_2$ 0-form symmetries}.

We now gauge the \emph{diagonal 0-form symmetry} generated by $\prod_i \eta^x_i \prod_j \eta^y_j$. This is indeed a 0-form symmetry because it is a surface operator and its charged objects are local operators $Z_{i,j}^x,Z_{i,j}^y$. The gauging is implemented by coupling to bulk $\mathbb Z_2$ gauge fields in two steps: (a) introduce qubits on the links/edges of the square lattices, denoted with hats, and minimally couple them to the qubits on the sites, and (b) impose the Gauss law constraint at all sites. The Hamiltonian after gauging is
\ie\label{eq:g-st-Is-Ham}
H_\text{g-st-Is} &= -\sum_{i,j} \left( J Z^y_{i,j} \hat Z_{i+\frac12,j} Z^y_{i+1,j} + h X^y_{i,j} + J Z^x_{i,j} \hat Z_{i,j+\frac12} Z^x_{i,j+1} + h X^x_{i,j} \right.
\\
&\qquad\qquad \left.+ \hat J \hat Z_{i+\frac12,j} \hat Z_{i+1,j+\frac12} \hat Z_{i+\frac12,j+1} \hat Z_{i,j+\frac12} \right)~,
\fe
where the second line is a magnetic flux (plaquette) term for the gauge field and $\hat J$ is its coupling constant. The Gauss law constraint at the site $(i,j)$ is
\ie
X^x_{i,j} X^y_{i,j} \cdot \hat X_{i+\frac12,j} \hat X_{i-\frac12,j} \hat X_{i,j+\frac12} \hat X_{i,j-\frac12} = 1~.
\fe
The gauged stack model \eqref{eq:g-st-Is-Ham} does not have a subsystem duality symmetry. Its two gapped phases are related by gauging a subsystem symmetry together with a 0-form or 1-form symmetry. While the former operation is self-dual in 2+1d, the latter is not. As we show below, one has to deform the model to obtain the plaquette Ising model, which is self-dual.

Recall that the 1+1d transverse-field Ising model has two gapped phases separated by a gapless point (a second-order transition). The same must be true for the stack model \eqref{eq:st-Is-Ham}, and since we gauged only a discrete global symmetry, the same must also be true for the gauged stack model \eqref{eq:g-st-Is-Ham}. However, we mentioned above that the transition in the plaquette Ising model seems to be first-order. So the gauged stack model is not the same as the plaquette Ising model.\footnote{In fact, while the ferromagnetic phases of the gauged stack model and the plaquette Ising model have the same ground state degeneracies, the other gapped phase of the gauged stack model has $\mathbb Z_2$ topological order, whereas it is trivial in the plaquette Ising model. This is another indication that the two models are not the same.}

Nonetheless, the two models are related by a deformation. In addition to the local operators appearing in the Hamiltonian, there is one that preserves the Gauss law constraint and commutes with the remaining $\mathbb Z_2$ subsystem symmetry: $\hat X_\ell$, where $\ell$ is a link in the lattice. Let us add $-\hat\lambda\sum_\ell\hat X_\ell$ to the Hamiltonian, and make $\hat\lambda$ very large. This is the electric term of the gauge field, whose transformation under the non-invertible symmetry of the gauged order-four stack is derived in Section~\ref{sec:order4-chain}. Under this deformation, $\hat X_\ell =1$ on all links at low energies. Since $\hat X_\ell$ creates a pair of $\mathbb Z_2$ flux excitations of the gauge field, i.e., violations of the plaquette term in \eqref{eq:g-st-Is-Ham}, on the two plaquettes adjacent to $\ell$, this deformation condenses the flux excitations. In this sense it is an anyon condensation: it confines the gauge charges and removes the $\mathbb Z_2$ topological order of the gauged stack model. The plaquette term and the minimally-coupled Ising terms are not compatible with this condition. Instead, the following is the leading combination of those terms that commutes with all $\hat X_\ell$:
\ie
(Z^y_{i,j} \hat Z_{i+\frac12,j} Z^y_{i+1,j})\times (Z^x_{i+1,j} \hat Z_{i+1,j+\frac12} Z^x_{i+1,j+1})&
\\
\times (Z^y_{i+1,j+1} \hat Z_{i+\frac12,j+1} Z^y_{i,j+1})\times (Z^x_{i,j+1} \hat Z_{i,j+\frac12} Z^x_{i,j})& \\
\times (\hat Z_{i+\frac12,j} \hat Z_{i+1,j+\frac12} \hat Z_{i+\frac12,j+1} \hat Z_{i,j+\frac12}) &= Z^\text{eff}_{i,j} Z^\text{eff}_{i+1,j} Z^\text{eff}_{i,j+1} Z^\text{eff}_{i+1,j+1}~,
\fe
where $Z^\text{eff}_{i,j} := Z^x_{i,j} Z^y_{i,j}$. Moreover, the Gauss law constraint simplifies to $X^x_{i,j} = X^y_{i,j} =: X^\text{eff}_{i,j}$, so the low-energy effective Hamiltonian is
\ie
H_\text{g-st-Is}^\text{eff} = - \sum_{i,j} (\tilde J Z^\text{eff}_{i,j} Z^\text{eff}_{i+1,j} Z^\text{eff}_{i,j+1} Z^\text{eff}_{i+1,j+1} + \tilde h X^\text{eff}_{i,j})~,
\fe
where $\tilde J,\tilde h$ are some effective couplings. This is precisely the Hamiltonian of the 2+1d plaquette Ising model \eqref{eq:pIs-Ham}.

\bibliographystyle{utphys}
\bibliography{ref}

\end{document}